\documentclass[11pt]{article}
\usepackage{mymacros}

\title{Cosmological Edge Modes and the Trace of Double-Scaled SYK}
\author[a]{Sergio E. Aguilar-Gutierrez\orcidlink{0000-0003-0308-0061}}
\affiliation[a]{Qubits and Spacetime Unit, Okinawa Institute of Science and Technology Graduate University,\footnote{\begin{CJK}{UTF8}{min}沖縄科学技術大学院大学\end{CJK}} 1919-1 Tancha, Onna, Okinawa 904 0495, Japan}
\emailAdd{sergio.ernesto.aguilar@gmail.com}
\abstract{We show that edge modes at the cosmological horizon of de Sitter (dS)$_3$ space are counted by the type II$_1$ trace of the double-scaled SYK (DSSYK) model. We derive this relation without assuming a duality, and identify its counterparts in sine dilaton gravity and complex Liouville string. Dividing a Cauchy slice at the horizon requires edge modes, namely the location and Lorentz frame of the entangling surface. The corner symmetry algebra of their zero modes is U$_q(\mathfrak{sl}_2)$ with $q=\rme^{-4\pi G_N}$, whose Casimir corresponds to the DSSYK Hamiltonian. Chord states are neutral under this algebra, unlike edge modes, whose density is fixed by cyclicity of the trace with matter. Positive masses at static-patch centers make boosts at the horizon discrete. This constrains states of a slice glued from two subregions, so the edge-mode entropy deviates from the Gibbons-Hawking value at order $1/G_N$. When matter separates two horizons, the semiclassical subregion entropy is the smaller of their edge-mode entropies. When matter excitations scatter, zero modes produce, at order $G_N$, anti-scrambling of operators dressed to a static-patch observer. Finally, we discuss the edge-mode entropy as entanglement entropy between two SYK models before ensemble averaging.}
\begin{document}
\addtocontents{toc}{\protect\enlargethispage{3\baselineskip}}

\maketitle
\setlength{\abovedisplayshortskip}{7pt plus 3pt}
\section{Introduction}\label{sec:intro}
The entanglement entropy between a region of space and its complement is usually defined with a tensor product structure of the Hilbert space, which corresponds to a division into subsystems. In quantum field theory without gravity, the split property \cite{Doplicher:1984zz} makes this division possible. Namely, if a small gap separates two regions, their states can be specified independently. Without the gap, however, the division requires a regulator, such as a lattice. In theories with local symmetries, even a regulator is not enough. The reason is that the physical states satisfy constraints that relate the fields on the two sides of the \emph{entangling surface}, the boundary between the two regions. These constraints are the Gauss law in gauge theories, and the Hamiltonian and momentum constraints in gravity. The Hilbert space of physical states is then not a product of the Hilbert spaces of the two sides. Moreover, in gravity the split property fails even with a gap, because the constraints allow the observables outside a bounded region to determine the state inside it. This was shown in flat and anti-de Sitter (AdS) space \cite{Raju:2021lwh}, and in de Sitter (dS) space for gauge-fixed observables \cite{Chakraborty:2023los}.\footnote{In perturbation theory, a weaker version of the split property holds at leading order \cite{Donnelly:2018nbv}.} In addition, a gauge transformation that does not vanish at the entangling surface is not a redundancy of one side alone. To restore the gauge invariance of each side, one includes new degrees of freedom at this surface, denoted \emph{edge modes}. For example, in a gauge theory with a compact group, the edge modes of each side transform in a representation $R$ of the gauge group at the entangling surface. This representation is the same for the two sides, and the entanglement entropy between them is \cite{Donnelly:2011hn,Donnelly:2014gva},\footnote{In more than two dimensions, $R$ stands for the representations at all the points of the surface, and $\dim R$ is the product of their dimensions. See \cite{Donnelly:2014fua,Donnelly:2015hxa} for the electromagnetic field case.}
\begin{equation}\label{eq:intro gauge}
    S=-\sum_Rp_R\log p_R+\sum_Rp_R\log\dim R+\sum_Rp_R\,S(\hrho_R)~.
\end{equation}
Here $p_R$ is the probability of finding the edge modes in the representation $R$ when the system is in a given state. The dimension $\dim R$ is the number of edge modes in this representation. The density matrix $\hrho_R$, with von Neumann entropy $S(\hrho_R)$, describes the remaining degrees of freedom of one side for a given $R$, which are the gauge and matter fields in its interior. The first term in \eqref{eq:intro gauge} is the classical Shannon entropy of the probabilities $p_R$. The second term is the entanglement entropy between the edge modes of the two sides, averaged over $R$. For each $R$, the edge modes associated with the two sides become maximally entangled, with entropy $\log\dim R$. Finally, the third term is the entanglement entropy between the fields in the interiors of the two sides, also averaged over $R$. In gravity, gauge transformations are instead diffeomorphisms. The corresponding edge modes are the location of the entangling surface and a local frame in the directions normal to it \cite{Donnelly:2016auv,Speranza:2017gxd}. They transform under the \emph{corner symmetry group}, which contains boosts in the normal plane, and whose representations are labeled by the area of the surface \cite{Donnelly:2016auv,Freidel:2020xyx,Ciambelli:2021vnn}. This suggests that the area term in the entropy of a horizon is the second term of \eqref{eq:intro gauge}, the logarithm of a number of edge modes. However, the representations of the corner symmetry group have infinite dimension, so the number $\dim R$ has to be replaced by a finite density of edge modes. The corner symmetry by itself does not determine this density, which depends on the specific quantum gravity theory.\footnote{The classical phase spaces of the corner symmetry are studied in \cite{Donnelly:2020xgu}, and the representations of the corresponding quantum algebra in \cite{Donnelly:2022kfs,Ciambelli:2024qgi,Ciambelli:2025ztm}.}

It is also known in gauge theories \cite{Gomes:2016mwl,Gomes:2018shn,Carrozza:2021gju,Araujo-Regado:2024dpr,Fewster:2025ijg} and in gravity \cite{Carrozza:2022xut,Kabel:2023jve,Giesel:2024xtb} that edge modes can be understood as \emph{quantum reference frames} (QRFs), quantum systems relative to which other systems are described \cite{Aharonov:1967zza,Aharonov:1984zz,Bartlett:2006tzx,Giacomini:2017zju,delaHamette:2021oex}. In particular, the fields of one side are gauge invariant when they are described relative to the QRF at the entangling surface.\footnote{A quantity that changes under gauge transformations, such as the phase of a charged field, is not observable for one system alone. However, it can be measured relative to a second system \cite{Rovelli:2013fga}.} The entanglement entropy of these fields then depends on the choice of the frame \cite{AliAhmad:2021adn,Hoehn:2023ehz}. Moreover, the QRF can be constructed from the fields of the other side \cite{Carrozza:2021gju}, so edge modes are not new degrees of freedom of the complete system. They nevertheless contribute to the entanglement entropy of one side.

Gravitational edge modes have long been proposed as the origin of black hole entropy \cite{Carlip:1994gy,Balachandran:1994up,Takayanagi:2019tvn}. Edge modes also contribute to the one-loop corrections to this entropy \cite{Donnelly:2014fua,Donnelly:2015hxa,Grewal:2022hlo,Ball:2024hqe,Ball:2024xhf}. To count them, one needs their density, which can be determined if the partition function of the black hole at the asymptotic boundary is known. The reason is that the trace over one side of the horizon, including its edge modes, has to reproduce this partition function (Sec.~\ref{ssec:map}). The density of edge modes is then the density of states of the black hole, whose logarithm is the Bekenstein-Hawking entropy in the semiclassical limit \cite{Lin:2017uzr,Lin:2021tlr,Lin:2018xkj}. This was shown for black holes in two-dimensional Jackiw-Teitelboim (JT) gravity \cite{Lin:2018xkj,Blommaert:2018iqz,Jafferis:2019wkd} and in three-dimensional AdS gravity, where the corner symmetry is a quantum group \cite{Mertens:2022ujr,Mertens:2025ydx}.\footnote{In spite of its name, a quantum group is not a group but an algebra. Like the Lie algebra that it deforms, it has representations, products of representations and a Casimir operator, which is what the counting of edge modes requires.} In these cases, edge modes thus account for the area term in the black hole entropy.

\paragraph{Cosmological horizons} A static patch of dS space also has a horizon, but no asymptotic boundary where such a partition function is defined. By analogy with black holes, Gibbons and Hawking (GH) conjectured that this horizon has an entropy proportional to its area at leading order \cite{Gibbons:1977mu}. The conjecture is based on the Euclidean gravitational path integral in the saddle-point approximation \cite{Gibbons:1976ue}. However, it is not known if this path integral can be interpreted as a partition function, which is necessary to define a thermodynamic entropy. The main difficulty is that a closed universe has no boundary where the temperature or the energy of the gravitational ensemble can be fixed \cite{Banihashemi:2022jys,Banihashemi:2024weu}. In addition, the one-loop contribution to this path integral has a phase, which obstructs its interpretation as a number of states \cite{Polchinski:1988ua,Maldacena:2024spf}. For these reasons, the ensemble was also defined with an artificial boundary \cite{Banihashemi:2022jys,Svesko:2022txo,Anninos:2024wpy}, for a region of fixed volume \cite{Jacobson:2022jir}, and with an observer \cite{Maldacena:2024spf}.

Several approaches reproduce the GH entropy. In three-dimensional dS space, it has been recovered from a Wess-Zumino-Witten model \cite{Carlip:1994gy} describing degrees of freedom either at the horizon \cite{Maldacena:1998ih} or around the worldline of an observer \cite{Banados:1998tb}. The GH entropy was also obtained from a deformed conformal field theory \cite{Coleman:2021nor}, from a sum over geometries in which different circles contract \cite{Chakravarty:2025sbg}, and from a replica argument that assumes a smooth horizon \cite{Krishnan:2026obs}. For approaches in higher dimensions, see \cite{Wang:2025jfd,deBoer:2025tmh}. To our knowledge, none of them derives the edge-mode entropy in dS space from the division of a slice into two parts, which is one of the contributions of this work.

A different approach is to consider the algebra of observables of a static patch. With an observer in the patch, this is a von Neumann algebra of type II$_1$ \cite{Chandrasekaran:2022cip}, and the clock of the observer is a QRF \cite{DeVuyst:2024pop,DeVuyst:2024uvd,Fewster:2024pur,AliAhmad:2024wja}. Such an algebra has a trace, which defines a von Neumann entropy for its states. This entropy is maximal for empty dS space, and it also contains a contribution of edge modes if all the symmetries of the horizon are imposed \cite{Klinger:2026tws}. However, the trace of a type II$_1$ algebra is not a sum over the states of a Hilbert space. It therefore does not show which degrees of freedom this entropy counts. The edge modes of the horizon are natural candidates for these degrees of freedom. Moreover, the entropy of edge modes is defined by a division of space into two parts, and does not require a gravitational ensemble. In more than three dimensions, the edge modes of the graviton are known. They are the Goldstone modes of the symmetries that are broken by the choice of an observer \cite{Bonifacio:2026jik}. However, these edge modes contribute to the GH entropy at one loop \cite{Anninos:2020hfj,Law:2025ktz,Law:2026tuk}, which is subleading in Newton's constant $G_N$. For dS$_3$ gravity, an edge theory was also proposed in \cite{Anninos:2021ihe}, but the origin of the leading term of the GH entropy was left open. It is therefore not known if the edge modes of a cosmological horizon account for the GH entropy at leading order, as edge modes do for the area term of black holes in JT gravity \cite{Lin:2018xkj,Blommaert:2018iqz,Jafferis:2019wkd} and in AdS$_3$ gravity \cite{Mertens:2022ujr,Mertens:2025ydx}.

\paragraph{Double-scaled SYK model} The trace of an algebra of type II$_1$ is known exactly in the double-scaled Sachdev-Ye-Kitaev (DSSYK) model \cite{Cotler:2016fpe,Erdos:2014zgc,Berkooz:2018jqr,Berkooz:2018qkz,Berkooz:2020fvm,Berkooz:2020uly,Berkooz:2020xne,Berkooz:2022fso,Berkooz:2022mfk,Berkooz:2024evs,Berkooz:2024ofm,Berkooz:2025ydg} (see \cite{Berkooz:2024lgq} for a review). This model is the limit of the SYK model \cite{Sachdev:1992fk,kitaevTalks1,kitaevTalks2,kitaevTalks3} in which the number $N$ of fermions and the number $p$ of fermions in each interaction diverge at fixed $\lambda=2p^2/N$. In this limit, the averages over the couplings become sums over chord diagrams, which we review in App.~\ref{app:chords}. These sums can be written as expectation values in a \emph{chord Hilbert space} \cite{Berkooz:2018jqr,Lin:2022rbf,Lin:2023trc}. On this space, the Hamiltonian and matter operators generate two algebras of type II$_1$, which commute with each other \cite{Lin:2022rbf,Xu:2024hoc}. The trace of each algebra is the expectation value in the \emph{tracial state} $\ket{\Omega}$, which is the state without chords.

In the bulk, chord states are the gauge-invariant states of sine dilaton gravity \cite{Blommaert:2023opb,Blommaert:2024whf,Blommaert:2024ymv,Blommaert:2025avl,Blommaert:2025eps,Blommaert:2025rgw,Cui:2025sgy,Bossi:2024ffa,Heller:2024ldz,Heller:2025ddj}, where the number of chords determines the length of a geodesic between the two boundaries. Sine dilaton gravity is in turn related to complex Liouville string \cite{Collier:2024kmo,Collier:2024kwt,Collier:2024lys,Collier:2024mlg}, and there are important connections to dS$_3$ gravity \cite{Narovlansky:2023lfz,Verlinde:2024znh,Verlinde:2024zrh,Collier:2025lux,Blommaert:2025eps,Blommaert:2026oqd,Marini:2026zjk}.\footnote{Other approaches to the relation between the DSSYK model and dS space include \cite{Narovlansky:2025tpb,Aguilar-Gutierrez:2024nau,Milekhin:2023bjv,Okuyama:2025hsd,Yuan:2024utc,Gaiotto:2024kze,Tietto:2025oxn,Ahn:2025exp,Aguilar-Gutierrez:2025hty,Aguilar-Gutierrez:2024oea} and those based on the stretched horizon \cite{Susskind:2021esx,Susskind:2022bia,Susskind:2023hnj,Lin:2022nss,Rahman:2022jsf,Rahman:2023pgt,Rahman:2024iiu,Rahman:2024vyg,Sekino:2025bsc,Miyashita:2025rpt}.} However, the proposals for these connections differ in the value of $\lambda$ in units of $G_N$, and in the state that corresponds to empty dS$_3$ space (App.~\ref{app:proposals}). To decide between them, one needs to know which quantities in dS$_3$ gravity correspond to the trace of the DSSYK model and to its tracial state $\ket{\Omega}$. Finding this correspondence is one of the goals of this work.

\paragraph{Main problems addressed in this work} The two algebras of the DSSYK model act on chord states, which are associated with a spacelike geodesic connecting the boundaries of the bulk dual geometry \cite{Lin:2022rbf}. The trace of each algebra then defines an entropy for these states, the \emph{algebraic entanglement entropy} \cite{Aguilar-Gutierrez:2025otq,Aguilar-Gutierrez:2026ogo}.\footnote{For states with a fixed number of chords, this entropy was computed in \cite{Tang:2024xgg}.} In the limits that describe JT gravity and dS JT gravity, this entropy reproduces the Ryu-Takayanagi formula \cite{Ryu:2006bv,Ryu:2006ef}. However, the bulk interpretation of the algebraic entropy remains unclear in general. To clarify it, we address three problems.

First, we aim to find the explicit bulk states counted by the trace of the DSSYK model. In general, the chord Hilbert space does not factorize into a tensor product of the Hilbert spaces associated with each side of the geodesic slice \cite{Lin:2022rbf}. Moreover, chord states are gauge invariant \cite{Aguilar-Gutierrez:2025hty,Aguilar-Gutierrez:2025sqh}, and therefore do not contain edge modes. Nevertheless, each algebra of the DSSYK model acts on only one end of the slice \cite{Lin:2022rbf,Xu:2024hoc}. We therefore expect its trace to count states of one side of the slice, including edge modes, as in JT gravity \cite{Lin:2018xkj,Jafferis:2019wkd}.

Second, we wish to explain, in terms of subsystems, why the algebraic entropy of the DSSYK model differs from the GH entropy. The trace of the DSSYK model is an integral over the label $\theta$ of energy eigenstates, weighted with the density of states $\mu(\theta)$. In the bulk, $\theta$ labels a horizon of length $2\theta$ \cite{Blommaert:2025eps,Marini:2026zjk}, but $\log\mu(\theta)$ differs from the GH entropy of this horizon at leading order in $G_N$. Previous derivations of this difference \cite{Blommaert:2024whf,Marini:2026zjk} consider the thermodynamic entropy of the horizon,\footnote{In another dictionary between the DSSYK model and dS$_3$ space, the difference between $\log\mu(\theta)$ and the GH entropy was related to the entropy of the observer \cite{Tietto:2025oxn}.} whereas the algebraic entropy is the entropy of a subsystem. This suggests that the algebraic entropy should be associated with the edge-mode entropy.

Third, we wish to relate the algebraic entropy of the DSSYK model to the states of a microscopic system. The DSSYK model only describes averages over the couplings of the SYK model. For fixed couplings, in contrast, the SYK model has a finite-dimensional Hilbert space. Two entangled copies of this system reproduce features of the bulk \cite{Narovlansky:2023lfz}, and so does the entanglement entropy between them \cite{Goel:2023svz,Dong:2026ewd}. However, the precise connection between this entanglement entropy and the algebraic entropy remains open.

In short, all three problems concern the same question, namely, which subsystems the algebraic entropy refers to, in the bulk and in the SYK model.

\paragraph{Main results in this study} We solve the first two problems in dS$_3$ gravity, without assuming that it is dual to the DSSYK model. To this end, we quantize a slice between the centers of two opposite static patches, and divide it at the horizon. We then derive the trace over the edge modes of one of its parts.

First, we find that the edge-mode trace in the bulk corresponds to the trace of the DSSYK model with $\lambda=4\pi G_N$ in units of the dS radius, see \eqref{eq:intro trace} below for details. Under this correspondence, the trace of the DSSYK model counts gravitational edge modes, which are absent from the chord Hilbert space, and $\mu(\theta)$ is their density for a cosmological horizon of length $2\theta$. This interpretation of the parameter $\theta$ agrees with the identification in \cite{Blommaert:2025eps,Marini:2026zjk}, which we do not assume.

Second, we find that the edge-mode entropy differs from the GH entropy at leading order, as shown explicitly in \eqref{eq:intro dS} below. The reason is that the GH entropy is that of a horizon where the circle of Euclidean time contracts smoothly to a point. As we show, however, a slice with such a horizon cannot be divided into two parts. Both results extend to states with matter. A matter particle then separates two horizons, and the slice can be divided at either of them. In the semiclassical limit, the algebraic entropy of each side is the smaller of the two edge-mode entropies (see \eqref{eq:intro heavy} below). Moreover, matter excitations can scatter close to a horizon. Each of them displaces the horizon relative to the center of the static patch, and the displacement gives the scattering phase of the other one. The average of this displacement along the horizon belongs to the edge modes that the trace counts. At first order in $G_N$, it produces \emph{anti-scrambling}, an initial growth of the out-of-time-ordered correlators (OTOCs) of operators that are dressed to an observer in a static patch (see \eqref{eq:intro scattering} below).

Third, the algebraic entropy in the DSSYK model corresponds to the double-scaling limit of the entanglement entropy between two identical SYK models, up to a constant. In the SYK models, energy eigenstates are thus associated with edge modes in the bulk, as displayed in \eqref{eq:intro counting} below.

All in all, the area term $\frac{A}{4G_N}$ of a cosmological horizon is not the logarithm of its number of edge modes, unlike for the black holes of JT gravity and AdS$_3$ gravity. In the rest of this section we explain these results in more detail.

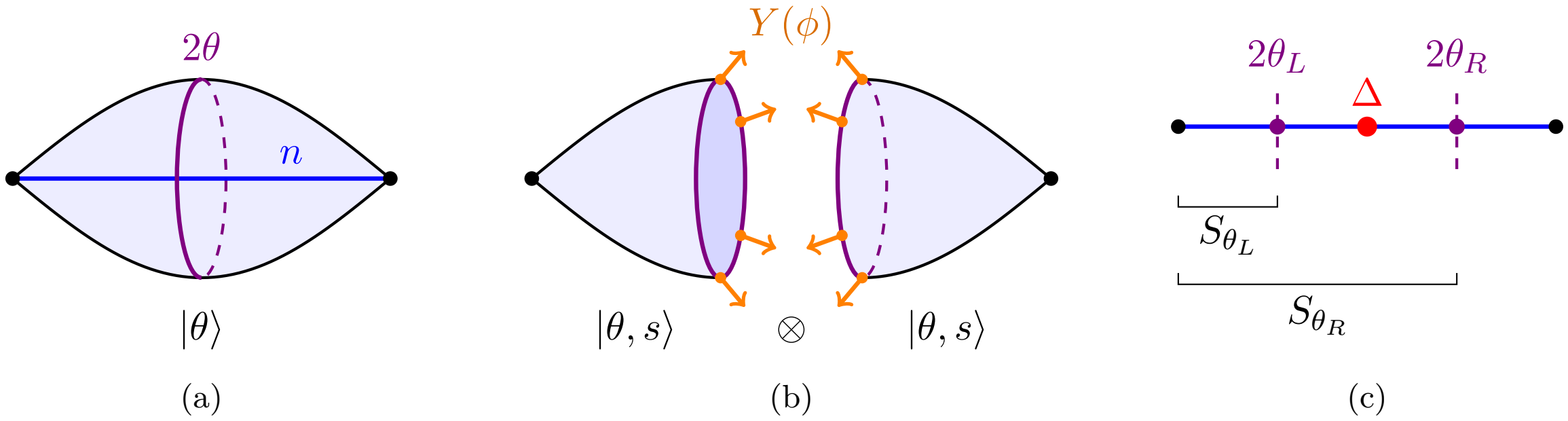
\begin{figure}[t]
    \centering
    \subfloat[]{\begin{tikzpicture}[scale=0.92]
    \useasboundingbox (-2.35,-1.95) rectangle (2.35,1.75);
    \fill[blue!7] plot[domain=0:180,samples=61,variable=\t] ({-2.0+\t/45},{1.05*sin(\t)}) -- plot[domain=180:0,samples=61,variable=\t] ({-2.0+\t/45},{-1.05*sin(\t)}) -- cycle;
    \draw[thick] plot[domain=0:180,samples=61,variable=\t] ({-2.0+\t/45},{1.05*sin(\t)});
    \draw[thick] plot[domain=0:180,samples=61,variable=\t] ({-2.0+\t/45},{-1.05*sin(\t)});
    \draw[violet,thick,dashed] (0,1.05) arc (90:-90:0.26 and 1.05);
    \draw[blue,very thick] (-2.0,0)--(2.0,0); \node[blue] at (0.95,0.25) {$n$};
    \draw[violet,very thick] (0,1.05) arc (90:270:0.26 and 1.05);
    \fill (-2.0,0) circle (2.2pt); \fill (2.0,0) circle (2.2pt);
    \node[violet] at (0,1.4) {$2\theta$}; \node at (0,-1.6) {$\ket{\theta}$};
    \end{tikzpicture}}\hfill
    \subfloat[]{\begin{tikzpicture}[scale=0.92]
    \useasboundingbox (-2.95,-1.95) rectangle (2.95,1.75);
    \fill[blue!7] plot[domain=0:90,samples=41,variable=\t] ({-2.75+\t/45},{1.05*sin(\t)}) arc (90:-90:0.26 and 1.05) -- plot[domain=90:0,samples=41,variable=\t] ({-2.75+\t/45},{-1.05*sin(\t)}) -- cycle;
    \draw[thick] plot[domain=0:90,samples=41,variable=\t] ({-2.75+\t/45},{1.05*sin(\t)});
    \draw[thick] plot[domain=0:90,samples=41,variable=\t] ({-2.75+\t/45},{-1.05*sin(\t)});
    \filldraw[violet,very thick,fill=blue!16] (-0.75,0) ellipse (0.26 and 1.05);
    \fill[blue!7] plot[domain=90:180,samples=41,variable=\t] ({-1.25+\t/45},{1.05*sin(\t)}) -- plot[domain=180:90,samples=41,variable=\t] ({-1.25+\t/45},{-1.05*sin(\t)}) arc (270:90:0.26 and 1.05) -- cycle;
    \draw[thick] plot[domain=90:180,samples=41,variable=\t] ({-1.25+\t/45},{1.05*sin(\t)});
    \draw[thick] plot[domain=90:180,samples=41,variable=\t] ({-1.25+\t/45},{-1.05*sin(\t)});
    \draw[violet,thick,dashed] (0.75,1.05) arc (90:-90:0.26 and 1.05);
    \draw[violet,very thick] (0.75,1.05) arc (90:270:0.26 and 1.05);
    \foreach \a/\b in {90/50,35/20,-35/-20,-90/-50} {\fill[orange] ({-0.75+0.26*cos(\a)},{1.05*sin(\a)}) circle (1.7pt); \draw[orange,very thick,->] ({-0.75+0.26*cos(\a)},{1.05*sin(\a)}) -- ++(\b:0.4);}
    \foreach \a/\b in {90/130,145/160,215/200,270/230} {\fill[orange] ({0.75+0.26*cos(\a)},{1.05*sin(\a)}) circle (1.7pt); \draw[orange,very thick,->] ({0.75+0.26*cos(\a)},{1.05*sin(\a)}) -- ++(\b:0.4);}
    \fill (-2.75,0) circle (2.2pt); \fill (2.75,0) circle (2.2pt);
    \node[orange!85!black] at (0,1.62) {$Y(\phi)$};
    \node at (-1.65,-1.6) {$\ket{\theta,s}$}; \node at (0,-1.6) {$\otimes$}; \node at (1.65,-1.6) {$\ket{\theta,s}$};
    \end{tikzpicture}}\hfill
    \subfloat[]{\begin{tikzpicture}[scale=0.92]
    \useasboundingbox (-2.2,-1.95) rectangle (2.2,1.75);
    \draw[blue,very thick] (-2.0,0.55)--(2.0,0.55);
    \fill (-2.0,0.55) circle (2.2pt); \fill (2.0,0.55) circle (2.2pt);
    \draw[thick,dashed,violet] (-0.95,0.1)--(-0.95,1.0); \draw[thick,dashed,violet] (0.95,0.1)--(0.95,1.0);
    \fill[violet] (-0.95,0.55) circle (2.4pt); \fill[violet] (0.95,0.55) circle (2.4pt);
    \fill[red] (0,0.55) circle (3pt); \node[red] at (0,0.92) {$\Delta$};
    \node[violet] at (-0.95,1.3) {$2\theta_L$}; \node[violet] at (0.95,1.3) {$2\theta_R$};
    \draw (-2.0,-0.18)--(-2.0,-0.3)--(-0.95,-0.3)--(-0.95,-0.18); \node at (-1.47,-0.6) {$S_{\theta_L}$};
    \draw (-2.0,-1.0)--(-2.0,-1.12)--(0.95,-1.12)--(0.95,-1.0); \node at (-0.52,-1.45) {$S_{\theta_R}$};
    \end{tikzpicture}}
    \caption{(a) Slice of dS$_3$ space without matter. It connects the two podes (black dots), the centers of opposite static patches, with a point mass at each of them. The horizon is a circle of length $2\theta$ (violet). The regularized length $\ell$ of the slice (blue), \eqref{eq:intro length}, is quantized in units of $4\pi G_N$, and the integer $n$ is dual to the number of chords in the DSSYK model \cite{Verlinde:2024znh}. (b) Bipartition of the slice at the horizon. Each part carries a field $Y(\phi)$, a location and a local Lorentz frame for each point of the horizon (orange). The states $\ket{\theta,s}$ of one part are maximally entangled with those of the other part. (c) A matter particle (red) of weight $\Delta$ separates two horizons (violet), represented by points on the slice. The slice can be divided at either of them, with edge-mode entropies $S_{\theta_L}$ and $S_{\theta_R}$.}
    \label{fig:setup}
\end{figure}

\paragraph{Summary of our approach} Fig.~\ref{fig:setup} shows the geometry that we consider. The centers of two opposite static patches of dS$_3$ space are called the pode and the antipode \cite{Susskind:2021dfc,Shaghoulian:2022fop}. For simplicity, we refer to them as the left and the right pode, and place a point mass $m_{\rm o}$ at each of them. These masses do not have spin, so the horizon does not rotate. We then consider a slice that connects the two podes. The horizon, a circle of length $2\theta=2\pi-8\pi G_N\,m_{\rm o}$, divides the slice into two halves, one in each static patch. The masses at the podes are positive for $0<\theta<\pi$.

The point masses backreact on the geometry, because they produce a conical deficit that shortens the horizon. Our results include this backreaction, since they hold for any $\theta$ in this range. The backreaction is only negligible if $m_{\rm o}$ stays finite in the limit $G_N\to0$, where $\theta\to\pi$. Each point mass then describes an observer in a static patch of empty dS$_3$ space. We therefore refer to it as an ``observer'' only in the limit without backreaction.

The length of the horizon is conjugate to the rapidity $\eta$ between the two halves of the slice, with the symplectic form $\frac{1}{8\pi G_N}\,\delta(2\theta)\wedge\delta\eta$. This rapidity is the sum of the proper times of the two podes, which are measured by clocks that the point masses carry. The distance between the podes, in contrast, does not depend on $\theta$ and $\eta$. We therefore describe the slice by the regularized length $\ell$ of a geodesic from past to future infinity. The ends of this geodesic are determined by the proper times of the podes (Sec.~\ref{ssec:phase space}). In the quantum theory, the length $\ell$ is discrete (Sec.~\ref{ssec:length}),
\begin{equation}\label{eq:intro length}
    \rme^{-\ell}=\frac{\sin^2\theta}{\cosh^2(\eta/2)}\qquad\Longrightarrow\qquad\ell=4\pi G_N\,n~,\qquad n=0,1,2,\dots~,
\end{equation}
because it generates a periodic motion in the phase space with $0<\theta<\pi$. The restriction to positive masses is not an additional assumption. Indeed, in the Chern-Simons formulation of dS$_3$ gravity \cite{Witten:1988hc}, a value $\theta>\pi$ is gauge equivalent to a value $\theta<\pi$ (Sec.~\ref{ssec:dS3}).

The quantum states $\ket{n}$ of the slice are thus dual to chord states without matter, and the integer $n$ is dual to the number of chords. Moreover, the energies of the DSSYK model are proportional to $-\cos\theta$ \cite{Berkooz:2018jqr}, so its Hamiltonian is a function of the length of the horizon. Without matter, the DSSYK model thus describes the complete slice between the podes.

When the slice is divided at the horizon, each part is only gauge invariant if the horizon carries a field
\begin{equation}\label{eq:intro edge field}
    Y(\phi)\in{\rm SL}(2,\mathbb{C})~,\qquad X(\phi)=Y(\phi)\,\sigma_2\,Y(\phi)^\dagger~.
\end{equation}
Here $\phi$ is the angle along the horizon and $\sigma_2$ is a Pauli matrix. The Hermitian matrix $X(\phi)$ has determinant $-1$, and is therefore a point of dS$_3$ space. The field $Y(\phi)$ thus contains the location of each point of the horizon and a local Lorentz frame there. These are the edge modes of \cite{Donnelly:2016auv} for dS$_3$ gravity. Moreover, the location and the frame are canonically conjugate, like the area and the boost angle of a surface in higher dimensions \cite{Carlip:1993sa,Donnelly:2016auv}. In sine dilaton gravity, which is two-dimensional, edge modes are instead the location of a point on the slice and a local frame there. The DSSYK model, in turn, does not contain an entangling surface. Instead, the division of the slice in the bulk is dual to a division of the $n$ chords into two groups. The label $s$ of the states in Fig.~\ref{fig:setup}(b), which is their charge under boosts, is then conjugate to the number of chords in one of the groups. 

The field $Y$ is also a QRF for gauge transformations at the horizon. For this reason, it drops out when the two parts are glued, and only the relative orientation of the local frames at the two podes remains. In the quantum theory, this orientation is given by the length of the slice (Sec.~\ref{ssec:relational}). The length is thus a property of the complete slice, whereas the charge $s$ only exists for one of its parts.

\paragraph{Corner symmetry group} The corner symmetry of the horizon consists of the transformations $Y\to h\,Y$, with $h(\phi)\in{\rm SL}(2,\mathbb{C})$. They change the location and the frame of the horizon, and commute with gauge transformations. Their charges form a current algebra, which is the symmetry of the edge theory proposed in \cite{Anninos:2021ihe}. Here we only quantize zero modes, which are the edge fields that do not depend on the angle along the horizon. The other modes add a tower of states to each edge mode. They do not change our results for two reasons (Sec.~\ref{ssec:map}). First, the Hamiltonian and the amplitude of a particle that crosses the slice only depend on zero modes. Second, the number of states in the tower does not depend on $\theta$. The other modes therefore add the same constant, which is divergent, to all the edge-mode entropies.

For zero modes, the entangling surface is a circle, and the charges are the length of this circle and its derivatives in the two null directions. The length of the circle generates boosts in the plane normal to it, while the derivatives of the length generate the displacements of the circle. Together, these charges form the algebra of SL$(2,\mathbb{R})$, whose Casimir is the square of the length of the horizon, in units of $8\pi G_N$. In the quantum theory, edge modes are then the states $\ket{\theta,s}$, with boost charge $\frac{s}{4\pi G_N}$. Since the length of the slice is discrete, the boosts that act on them have rapidities that are multiples of $4\pi G_N$. As a result, the smallest boost $\hat K$ and the charges $\hat L_\pm$ of the displacements obey
\begin{equation}\label{eq:intro corner}
\begin{aligned}
    &\hat K\hat L_\pm=q^{\mp1}\hat L_\pm\hat K~,\qquad [\hat L_+,\hat L_-]=(q^{-1}-1)\qty(\hat K-\hat K^{-1})~,\\
    &q^{\frac12}\qty(\hat L_+\hat L_-+\hat K)+q^{-\frac12}\hat K^{-1}=2\cos\theta~,\qquad q=\rme^{-4\pi G_N}~.
\end{aligned}
\end{equation}
These are the relations of the quantum group U$_q(\mathfrak{sl}_2)$, which becomes the Lie algebra of SL$(2,\mathbb{R})$ for small $G_N$, $\theta$ and $s$. Its Casimir, in the second line, is equal to $2\cos\theta$. Since the energies of the DSSYK model are proportional to $-\cos\theta$, its Hamiltonian corresponds to this Casimir, up to a constant factor. The same relation was found within the DSSYK model, from its quantum group \cite{Blommaert:2023opb,Schouten:2025tvn}.

The states of the complete slice are the singlets of the corner symmetry. In contrast, edge modes $\ket{\theta,s}$ are not singlets, and only exist when the slice is divided into two parts (Secs.~\ref{ssec:dS3} and \ref{ssec:splitting}). For this reason they are absent from the chord Hilbert space. To count them with a trace, one also needs their density, which we address next.

\paragraph{Density of edge modes} There are infinitely many edge modes for each $\theta$, because $s$ is continuous. A trace over them is therefore only defined up to a weight that depends on $\theta$. However, if a particle crosses the slice, the trace also has to be cyclic in the operators that emit and absorb it. This condition fixes the weight, and determines how the two parts are glued (Sec.~\ref{ssec:map}),
\begin{equation}\label{eq:intro trace}
\begin{aligned}
    \ket{\theta}\;&\longmapsto\;\frac{1}{\mu(\theta)}\int_{-\pi}^\pi\rmd s\,\ket{\theta,s}\otimes\ket{\theta,s}~,\\
    \mu(\theta)&=\frac{1}{2\pi}\prod_{k=0}^\infty\qty(1-q^{k+1})\qty(1-2q^k\cos2\theta+q^{2k})~,\qquad q=\rme^{-4\pi G_N}~,\\
    \Tr_{\mathcal{H}_{\rm h}}F(\hH_{\rm bulk})&=\int_0^\pi\rmd\theta\,\mu(\theta)\,F(E(\theta))=\bra{\Omega}F(\hH)\ket{\Omega}~.
\end{aligned}
\end{equation}
The last line is the correspondence between the two theories. It states that the trace over the Hilbert space $\mathcal{H}_{\rm h}$ of one side of the Cauchy slice has the same form as the trace $\bra{\Omega}F(\hH)\ket{\Omega}$ of the DSSYK model, for an arbitrary function $F$. The operator $\hH_{\rm bulk}$ is a function of the length of the horizon in dS$_3$ gravity, and thus translates the proper times of the podes. In contrast, $\hH$ is the Hamiltonian of the DSSYK model, which acts on the chord Hilbert space. We choose the clock in the bulk such that both operators have the same eigenvalues $E(\theta)\propto-\cos\theta$, as in \cite{Verlinde:2024znh}. The trace over edge modes does not depend on this choice, because $F$ is arbitrary (Sec.~\ref{ssec:length}). The density $\mu(\theta)$ is equal to the density of states of the DSSYK model \cite{Berkooz:2018jqr}, but here it follows from dS$_3$ gravity with matter. In the first line, a state of the complete slice becomes a maximally entangled state of the edge modes on its two sides. This \emph{factorization map} has the same form in JT gravity \cite{Jafferis:2019wkd}, where the density of edge modes follows from the partition function instead of matter.

\begin{figure}[t]
    \centering
    \subfloat[]{\begin{tikzpicture}[scale=0.95]
    \useasboundingbox (-2.9,-2.35) rectangle (2.9,1.95);
    \fill[blue!7] (112:1.6) arc (112:248:1.6) -- (292:1.6) arc (292:428:1.6) -- cycle;
    \draw[blue,very thick] (112:1.6) arc (112:248:1.6); \draw[blue,very thick] (292:1.6) arc (292:428:1.6);
    \draw[orange,very thick,dashed] (68:1.6) arc (68:112:1.6); \draw[orange,very thick,dashed] (248:1.6) arc (248:292:1.6);
    \draw[green!45!black,very thick] (68:1.6)--(112:1.6); \draw[green!45!black,very thick] (248:1.6)--(292:1.6);
    \draw[thin,dotted] (0,0)--(68:1.6); \draw[thin,dotted] (0,0)--(112:1.6); \draw[thin,dotted] (0,0)--(248:1.6); \draw[thin,dotted] (0,0)--(292:1.6);
    \fill[violet] (0,0) circle (2.6pt); \node[violet] at (0.8,0) {\small horizon};
    \node at (0,1.05) {$2\theta$}; \node at (0,-1.05) {$2\theta$};
    \node[blue] at (-2.25,0) {$\pi-2\theta$}; \node[blue] at (2.25,0) {$\pi-2\theta$};
    \node[green!45!black] at (1.32,1.72) {$\ell=0$}; \node[green!45!black] at (1.32,-1.72) {$\ell=0$};
    \end{tikzpicture}}\hspace{0.8cm}
    \subfloat[]{\begin{tikzpicture}[scale=0.95]
    \useasboundingbox (-0.4,-0.95) rectangle (6.4,3.35);
    \draw[->] (0,0)--(5.1,0) node[right] {$2\theta$}; \draw[->] (0,0)--(0,3.0);
    \draw[orange,very thick,dashed] (0,0)--(4.4,2.7);
    \draw[blue,very thick] plot[domain=0:4.4,samples=61,variable=\x] ({\x},{2.7*(\x/4.4)*(1-\x/4.4)});
    \draw[thin,dotted] (2.2,0)--(2.2,0.675);
    \draw (2.2,0.06)--(2.2,-0.06) node[below] {$\pi$}; \draw (4.4,0.06)--(4.4,-0.06) node[below] {$2\pi$};
    \node[orange!85!black] at (2.15,2.15) {$S_{\rm GH}$};
    \node[blue] at (3.95,0.95) {$\log\mu(\theta)+\frac{\pi}{8G_N}$};
    \fill[blue] (2.2,0.675) circle (2.2pt);
    \end{tikzpicture}}
    \caption{(a) Euclidean geometry around the horizon (violet), where the time is an angle. The shortest slice, with $\ell=0$, appears twice (green), as the initial state $\ket{\Omega}$ and as the final state $\bra{\Omega}$. Its ends are separated by an angle $2\theta$. The regions beyond these two slices (orange, dashed) would contain slices with negative length, and are absent. The angle that remains (blue) is $2\pi-4\theta$. (b) Entropies for small $G_N$. The GH entropy $S_{\rm GH}$, for which the complete circle contributes, grows up to empty dS$_3$ space, with $2\theta=2\pi$. The edge-mode entropy, the logarithm of the density of edge modes, is maximal at $2\theta=\pi$ (dot). It vanishes, up to the constant, for empty dS$_3$ space.}
    \label{fig:intro entropy}
\end{figure}
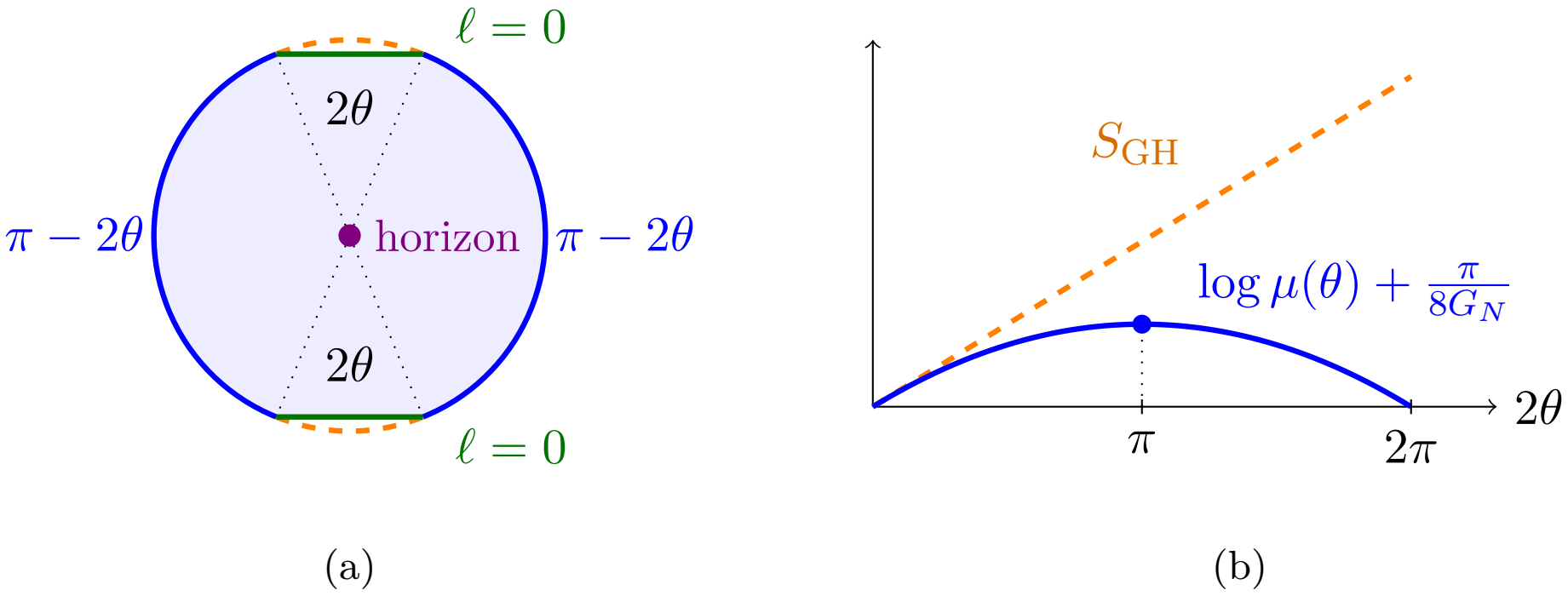

For small $G_N$, the density of edge modes is (Sec.~\ref{ssec:framing})
\begin{equation}\label{eq:intro dS}
    \log\mu(\theta)\simeq\underbrace{\frac{2\theta}{4G_N}}_{\text{GH entropy}}\;\underbrace{-\,\frac{\theta^2}{2\pi G_N}}_{\text{minimal length}}\;-\,\frac{\pi}{8G_N}~.
\end{equation}
The second term is the difference from the GH entropy, up to a constant. It is a consequence of the minimal length of the slice. To see this, note that by \eqref{eq:intro trace} $\mu(\theta)$ is the probability density of $\theta$ in the state $\ket{\Omega}$ of the shortest slice, with $\ell=0$. In the Euclidean geometry around the horizon, the ends of this slice are separated by an angle $2\theta$, and there are no slices with closer ends. The slice appears twice in the probability density, as $\ket{\Omega}$ and as $\bra{\Omega}$. The slices between the two therefore only cover the angle $2\pi-4\theta$ around the horizon, instead of the angle $2\pi$ around a smooth horizon (Fig.~\ref{fig:intro entropy}).\footnote{The GH entropy follows instead if one quantizes a length without a minimal value, and imposes the positive masses afterwards (Sec.~\ref{ssec:framing}). The angle around the horizon is then $2\pi$ for every $\theta$. However, such a length changes under the gauge transformation that shifts $\theta$ by $2\pi$, so gauge-equivalent values of $\theta$ are counted as different states. The two quantizations also differ in the behavior of matter at short distances.}

By \eqref{eq:intro dS}, the density of edge modes is largest for a horizon of length $\pi$. This maximum is larger by a factor of about $\rme^{\pi/(8G_N)}$ than the density for a horizon that is almost as long as that of empty dS$_3$ space.

In general, however, the length of the horizon is not fixed. A pure state of the complete slice without matter, such as the Hartle-Hawking state $\rme^{-\beta\hH_{\rm bulk}/2}\ket{\Omega}$ with inverse temperature $\beta$, is a superposition of horizons with different lengths. Let $p(\theta)$ be the probability distribution of $\theta$ in such a state. The edge-mode entropy of the state is the entanglement entropy between the two sides of its horizon. At leading order in $1/G_N$, it is the average of $\log\mu(\theta)$ over $p(\theta)$ (Sec.~\ref{ssec:map}),
\begin{equation}\label{eq:intro deficit}
    S\simeq\int_0^\pi\rmd\theta\,p(\theta)\log\mu(\theta)\simeq-\frac{\langle(2\theta-\pi)^2\rangle}{8\pi G_N}~.
\end{equation}
This entropy is quadratic in the length of the horizon, whereas the GH entropy is linear. Up to a constant, the two entropies thus only agree if the horizon is much shorter than that of empty dS$_3$ space, for which they differ most.

The entropy $S$ is maximal for the state $\ket{\Omega}$, for which $p(\theta)=\mu(\theta)$. The length of its horizon has mean $\pi$ and variance $4\pi G_N$. Since the trace of the identity is normalized to one, this maximal entropy is zero, and all the other entropies are negative, as in \cite{Chandrasekaran:2022cip}. A negative entropy thus does not correspond to a number of states smaller than one. Instead, it is the deficit with respect to the maximal entropy, which is $\frac N2\log2$ for the two SYK models of Sec.~\ref{ssec:EE Physical}.

The difference from the GH entropy also follows from an argument that does not use the length of the slice (Sec.~\ref{ssec:closing}). Namely, if a slice consists of two parts, its wavefunctions are sums over products of the amplitudes of the parts. Since the rapidities at the horizon are discrete, the density of edge modes is then symmetric under $\theta\to\pi-\theta$. For a smooth horizon, in contrast, this density would have to grow with $\theta$, like the area. A slice with such a horizon therefore cannot be divided into two parts. The same argument also determines the regularized length in \eqref{eq:intro length}. However, the argument assumes that the slice ends at the podes, where each part has a definite rapidity. For a slice between the podes, the difference from the GH entropy is thus a consequence of the division into subsystems. It does not depend on the way in which the length is defined.

\paragraph{Matter and anti-scrambling} The previous results extend to states with matter. If the slice contains a matter particle, the masses at the two podes can be different. The slice then crosses two horizons, one for each pode, with lengths $2\theta_L$ and $2\theta_R$ (Fig.~\ref{fig:setup}(c)). The edge-mode entropies $S_{\theta_L}$ and $S_{\theta_R}$ of the bipartitions at these horizons are upper bounds for the algebraic entropy, for any $G_N$ (Sec.~\ref{ssec:matter cuts}). Moreover, at leading order in $G_N$ the algebraic entropy saturates the smaller of the two bounds if the weight $\Delta$ of the particle satisfies $\Delta\gg\log\frac1\lambda$ (Sec.~\ref{ssec:semiclassical matter}),
\begin{equation}\label{eq:intro heavy}
    S(\hrho_L)\simeq\min\qty{S_{\theta_L}\,,~S_{\theta_R}}~.
\end{equation}
Here $\hrho_L$ is the density matrix of the left side, and $S(\hrho_L)$ is its algebraic entropy, defined with the trace of the DSSYK model. This result includes the case in which the particle backreacts on both horizons. In particular, if $S_{\theta_R}<S_{\theta_L}$, the entangling surface is the horizon on the right of the particle, so the entanglement wedge of the left side contains the particle. The transition between the two entangling surfaces at $S_{\theta_L}=S_{\theta_R}$ was found before in \cite{Dong:2026ewd} with the replica trick, which our derivation does not use.\footnote{Similarly, a minimum over entangling surfaces gives the entanglement entropy in a model of AdS$_3$ gravity with random matter \cite{Balasubramanian:2026vlr}.} The algebraic entropy with matter thus follows a Ryu-Takayanagi formula, in which the edge-mode entropy takes the place of the area. If matter instead crosses a horizon, it changes the location of the horizon relative to the pode, which is part of its edge modes. To describe this change, let $x^\pm(\phi)$ be the displacements of the horizon in the two null directions, at the angle $\phi$ along it. The symplectic form of the edge field then implies (Sec.~\ref{ssec:scattering})
\begin{equation}\label{eq:intro scattering}
    \qty[\hat x^-(\phi),\hat x^+(\phi')]=\frac{2\pi\rmi\,G_N}{\sin\theta}\,\cos\qty(\abs{\phi-\phi'}-\theta)~.
\end{equation}
This commutator reproduces the shock waves that particles produce in dS$_3$ gravity with a point mass at the pode \cite{Chen:2026boh}. Moreover, its average over the horizon is the contribution of zero modes, which are the edge modes that the trace of the DSSYK model counts. A particle that crosses the horizon changes the average displacement by an amount proportional to its momentum and to $G_N/\theta$. A second particle, which moves in the opposite null direction, then acquires a scattering phase, whose average over the angle is proportional to this change. This phase is responsible for the anti-scrambling of operators that are dressed to an observer \cite{Chen:2026boh,Harlow:2026antiscrambling,Cui:2026antiscrambling,Milekhin:2026otoc,Kim:2026dwc}. Indeed, the growth of their OTOCs is due to the time advance that a particle with positive energy produces at a cosmological horizon. We show that for $0<\theta<\pi$ only the zero mode of the displacement $x^+$ is a time advance (Sec.~\ref{ssec:anti scrambling}). All its other modes along the horizon are instead time delays, as at a black hole horizon. At first order in $G_N$, the growth of the OTOC therefore only depends on the edge modes that the trace counts, and is inversely proportional to the GH entropy of the horizon. The edge modes that determine the entropy of the horizon are thus also responsible for anti-scrambling.

\paragraph{A microscopic perspective} The trace of the DSSYK model only determines ratios between numbers of edge modes. If the trace of the identity is normalized to one, the fraction of edge modes between $\theta$ and $\theta+\rmd\theta$ is
\begin{equation}\label{eq:intro counting}
    \mu(\theta)\,\rmd\theta=\lim_{\rm DS}\,2^{-N/2}\,\#\qty{E_n~:~\theta<\theta(E_n)<\theta+\rmd\theta}~.
\end{equation}
The right-hand side is the fraction of the $2^{N/2}$ energy eigenstates of the SYK model in the same interval, in the double-scaling limit. Here $\theta(E_n)$ is the label of the eigenstate with energy $E_n$. More generally, we show that the algebraic entropy of the DSSYK model is the double-scaling limit of the entanglement entropy between two decoupled copies of the SYK model, up to the constant $\frac N2\log2$ (Sec.~\ref{ssec:EE Physical}). The state of these copies is determined by the operator that prepares the chord state, through the Choi-Jamio{\l}kowski isomorphism \cite{Choi:1975nug,Jamiolkowski:1972pzh}. In this state, the energy eigenstates of one copy take the place of edge modes, and the constant $\frac N2\log2$ is the logarithm of the number of eigenstates. For fixed couplings, half-wormholes were proposed as part of the bulk dual of the SYK model \cite{Saad:2021rcu,Mukhametzhanov:2021nea,Garcia-Garcia:2021squ,Goto:2021mbt}, recently also in the double-scaling limit \cite{Bettaque:2026wormhole}. Similarly, a single member of the ensemble that is dual to JT gravity was described with additional branes in the bulk \cite{Blommaert:2019wfy,Saad:2021uzi,Blommaert:2021fob}. However, to our knowledge, the entanglement entropy between the two copies has not been derived from such a bulk description. In the double-scaling limit, such a derivation has to reproduce the edge-mode entropy, up to a constant.

\paragraph{Relation to previous works} At leading order in $G_N$, the logarithm of the density of edge modes that we derive, \eqref{eq:intro dS}, agrees up to a constant with the horizon entropy found in \cite{Marini:2026zjk}. Moreover, the edge states of the DSSYK model were found in \cite{Belaey:2025ijg} from its quantum algebra. The new element of our derivation is the division of the slice at the horizon of Schwarzschild-dS$_3$ space. This division shows that these edge states are the edge modes of a cosmological horizon. Together with the cyclicity of the trace over edge modes, it also determines their density for any $G_N$. In App.~\ref{app:proposals} we compare our derivation with the previous proposals for the relation between the DSSYK model and dS$_3$ gravity, and with other works on edge modes.

An extension of our results that includes rotation, particles with flavors, end-of-the-world branes, electric flux and supersymmetry will appear elsewhere.

\paragraph{Outline} In Sec.~\ref{sec:Doubled SYKs} we review the chord Hilbert space, the double-scaled algebras and the algebraic entanglement entropy. In Sec.~\ref{sec:edge dS} we find the edge modes of the cosmological horizon in dS$_3$ gravity, and derive their corner symmetry and their density. In Sec.~\ref{sec:horizon entropy} we compare the edge-mode entropy with the GH entropy. We then include matter, which can separate two horizons or cross the horizon. In the second case, we derive the high-energy scattering phase of the particles, and show that its zero mode leads to the anti-scrambling of operators dressed to an observer. We also describe edge modes as QRFs. In Sec.~\ref{sec:edge} we find the corresponding edge modes in sine dilaton gravity and in complex Liouville string. In Sec.~\ref{ssec:EE Physical} we relate the algebraic entropy of the DSSYK model, which is associated with gravitational edge modes, to the entanglement entropy between two SYK models. Finally, Sec.~\ref{sec:disc} contains a summary and future directions. App.~\ref{app:notation} collects the notation, App.~\ref{app:chords} reviews chord diagrams, and App.~\ref{app:proposals} compares our derivation with previous works.

\section{Algebraic entropy in double-scaled SYK}\label{sec:Doubled SYKs}
In this section we review the Hilbert space of the DSSYK model, its trace and the algebraic entanglement entropy, and fix our notation. The section does not contain new results, but the rest of the paper refers to it for different reasons. In Sec.~\ref{sec:edge dS} we derive the trace over edge modes in dS$_3$ gravity, and find that it has the same form as the trace of the DSSYK model. That derivation does not use the DSSYK model, so we introduce the model here separately, in order to compare the two theories. Also, the algebraic entropy of states with matter is the quantity that we relate to the edge-mode entropies in Sec.~\ref{sec:horizon entropy}. Lastly, in Sec.~\ref{ssec:EE Physical} we show that the algebraic entropy is a limit of the entanglement entropy between two SYK models.

We first introduce the chord Hilbert space and the Hamiltonians and matter operators that act on it (Sec.~\ref{ssec:rev chord space}). We then define the double-scaled algebras, their trace and the algebraic entropy (Sec.~\ref{ssec:VNE}). For further details, see \cite{Berkooz:2024lgq} for a review of the DSSYK model, \cite{Lin:2022rbf,Lin:2023trc} for the chord Hilbert space with matter, \cite{Lin:2022rbf,Xu:2024hoc} for the double-scaled algebras, and \cite{Aguilar-Gutierrez:2025otq} for the algebraic entropy. Reviews of von Neumann algebras and their use in quantum field theory are \cite{Witten:2018zxz,Sorce:2023fdx}. The rules for chord diagrams are summarized in App.~\ref{app:chords}.

\subsection{Chord Hilbert space and double-scaled algebras}\label{ssec:rev chord space}
The SYK model is a system of $N$ Majorana fermions $\qty{\psi_i,\psi_j}=2\delta_{ij}$ with $p$-body all-to-all interactions,
\begin{equation}\label{eq:SYK Hamiltonian}
\hH_{\rm SYK}=\rmi^{p/2}\sum_IJ_I\psi_I~,\qquad \hmO_{\rm SYK}=\rmi^{p'/2}\sum_{I'} M_{I'}\psi_{I'}~.
\end{equation}
Here $I=(i_1<\dots<i_p)$ and $I'=(i_1<\dots<i_{p'})$ are collective indices, $\psi_I=\psi_{i_1}\cdots\psi_{i_p}$, and $\hmO_{\rm SYK}$ is a matter operator. The couplings are independent and Gaussian, with
\begin{equation}\label{eq:couplings}
\begin{aligned}
    \overline{J_I}&=0~,&\qquad \overline{J_{I_1}J_{I_2}}&=\binom{N}{p}^{-1} \frac{NJ^2}{2p^2}\,\delta_{{I_1}{I_2}}~,\\
    \overline{M_{I'}}&=0~,&\qquad \overline{M_{I'_1}M_{I'_2}}&=\binom{N}{p'}^{-1}\delta_{{I'_1}{I'_2}}~.
\end{aligned}
\end{equation}
We denote by $\tr$ the trace over the Hilbert space of one SYK model normalized to $\tr\mathbb{1}=1$, and by $\overline{(\cdots)}$ the ensemble average. The double-scaling limit is
\begin{equation}\label{eq:double scale}
\begin{aligned}
    &N,~p\rightarrow\infty~,\qquad \lambda\equiv\frac{2p^2}{N}~\text{fixed}~,\qquad \Delta\equiv \frac{p'}{p}~\text{fixed}~,\\
    &q\equiv\rme^{-\lambda}\in[0,1)~.
\end{aligned}
\end{equation}
In this limit, the averaged trace of any word $F$ in $\hH_{\rm SYK}$ and $\hmO_{\rm SYK}$ becomes a sum over chord diagrams with a weight for each crossing (App.~\ref{app:chords}). This sum can in turn be written as an expectation value in an auxiliary Hilbert space \cite{Berkooz:2018jqr,Berkooz:2018qkz,Lin:2022rbf},
\begin{equation}\label{eq:relation physical chord}
\lim_{\rm DS}\overline{\tr[F(\hH_{\rm SYK},\hmO_{\rm SYK})]}=\bra{\Omega}F(\hH,\hmO_\Delta)\ket{\Omega}~.
\end{equation}
Here $\ket{\Omega}$ is the state without chords, and the chord operators $\hH$ and $\hmO_\Delta$ are defined below. With matter, they stand for the operators $\hH_L$ and $\hmO_\Delta^L$.

\paragraph{States without matter} The chord Hilbert space is
\begin{equation}\label{eq:H chord zero}
    \mH_{0}={\rm span}\qty{\ket{n}~|~n\in\mathbb{Z}_{\geq0}}~,\qquad \bra{n}\ket{m}=\delta_{nm}~,
\end{equation}
with $n$ the number of Hamiltonian chords, and the Hamiltonian is
\begin{equation}\label{eq:H zero particle}
\begin{aligned}
    \hH&=-\frac{J}{\sqrt{\lambda}}\qty(\ha+\ha^\dagger)~,&\qquad \hn\ket{n}&=n\ket{n}~,\\
    \ha^\dagger\ket{n}&=\sqrt{[n+1]_q}\ket{n+1}~,&\qquad \ha\ket{n}&=\sqrt{[n]_q}\ket{n-1}~,
\end{aligned}
\end{equation}
with $[n]_q=(1-q^n)/(1-q)$. In this basis $\hH$ is tridiagonal,
\begin{equation}\label{eq:lanczos DSSYK}
    b_n=J\sqrt{\frac{[n]_q}{\lambda}}~,\qquad \hH\ket{n}=-b_{n+1}\ket{n+1}-b_n\ket{n-1}~,
\end{equation}
so $\ket{n}$ is the Krylov basis generated by $\hH$ from $\ket{\Omega}\equiv\ket{0}$ \cite{Rabinovici:2023yex}. The spectrum of $\hH$ is
\begin{align}
    \hH\ket{\theta}=E(\theta)\ket{\theta}~,\qquad E(\theta)=-\frac{2J\cos\theta}{\sqrt{\lambda(1-q)}}~,\qquad \theta\in[0,\pi]~,\label{eq:energy}
\end{align}
with resolution of the identity and overlaps
\begin{subequations}
\begin{align}
    \mathbb{1}&=\int_{0}^{\pi}\rmd\theta~\mu(\theta)\ket{\theta}\bra{\theta}~,&\mu(\theta)&\equiv \frac{1}{2\pi}(q,~\rme^{\pm 2 \rmi \theta};q)_\infty~,\label{eq:norm theta}\\
    \bra{\theta}\ket{n}&=\frac{H_n(\cos\theta|q)}{\sqrt{(q;q)_n}}~,&H_n(\cos\theta|q)&\equiv \sum_{k=0}^n\frac{(q;q)_{n}\,\rme^{\rmi(n-2k)\theta}}{(q;q)_{n-k}(q;q)_{k}}~,\label{eq:H_n def}
\end{align}
\end{subequations}
in terms of continuous q-Hermite polynomials, with $(a;q)_n\equiv\prod_{k=0}^{n-1}(1-aq^k)$, $(a_1,\dots,a_m;q)_n\equiv\prod_i(a_i;q)_n$ and $(\rme^{\pm2\rmi\theta};q)_\infty\equiv(\rme^{2\rmi\theta};q)_\infty\,(\rme^{-2\rmi\theta};q)_\infty$. In terms of $\hH$, the Hartle-Hawking (HH) state and the partition function are
\begin{equation}\label{eq:HH state}
\begin{aligned}
    \ket{\Psi(\tau)}&=\rme^{-\tau\hH}\ket{\Omega}~,\qquad \tau=\frac{\beta}{2}+\rmi t~,\\
    Z(\beta)&=\bra{\Psi(\tau)}\ket{\Psi(\tau)}=\bra{\Omega}\rme^{-\beta\hH}\ket{\Omega}~.
\end{aligned}
\end{equation}

\paragraph{Matter} Consider now $m$ matter chords of weights $\Delta_1,\dots,\Delta_m$. The states with these chords are labeled by the numbers of Hamiltonian chords in the $m+1$ intervals between them \cite{Lin:2022rbf},
\begin{equation}\label{eq:states notation matter}
\mathcal{H}_m\equiv{\rm span}\qty{\ket{\Delta_1,\dots,\Delta_m;n_0,n_1,\dots,n_m}}~,\qquad \mathcal{H}_{\rm chord}=\bigoplus_{m=0}^\infty\mathcal{H}_m~.
\end{equation}
Their inner product was found in \cite{Lin:2023trc,Xu:2024hoc}. The left and right Hamiltonians add a chord at the far left or at the far right of the diagram, or remove one of the chords \cite{Lin:2022rbf},
\begin{subequations}\label{eq:two_sided_DSSYK_H}
    \begin{align}
\hH_L&=-\frac{J}{\sqrt{\lambda}}\qty(\hat{a}^\dagger_0+\sum_{i=0}^m\hat{\alpha}_i\sqrt{[\hat{n}_i]_q}q^{\hat{n}_i^<})~,\quad\hat{n}_i^<=\sum_{j=0}^{i-1}\qty(\hat{n}_j+\Delta_{j+1})~,\label{eq:HLmultiple}\\
\hH_R&=-\frac{J}{\sqrt{\lambda}}\qty(\hat{a}^\dagger_m+\sum_{i=0}^m\hat{\alpha}_i\sqrt{[\hat{n}_i]_q}q^{\hat{n}_i^>})~,\quad\hat{n}_i^>=\sum_{j={i+1}}^{m}\qty(\hat{n}_j+\Delta_{j})~,\label{eq:HRmultiple}
\end{align}
\end{subequations}
where $\hat{a}^\dagger_{i}\ket{\dots n_i\dots}=\sqrt{[n_i+1]_q}\ket{\dots n_i+1\dots}$ and $\hat{\alpha}_{i}\ket{\dots n_i\dots}=\ket{\dots n_i-1\dots}$. Similarly, the operators $\hmO_\Delta^{L/R}$ insert a matter chord at the far left or at the far right, and on $\ket{\Omega}$ both give $\ket{\Delta;0,0}$. With these operators, the one-particle HH state and its norm are
\begin{equation}\label{eq:one particle HH state}
\begin{aligned}
    \ket{\Psi_{{\Delta}}(\tau_L,\tau_R)}&=\rme^{-\tau_L\hH_L-\tau_R\hH_R}\ket{\Delta;0,0}~,\\
    Z_\Delta(\beta_L,\beta_R)&=\bra{\Omega}\rme^{-\beta_L\hH}q^{\Delta\hat{n}}\rme^{-\beta_R\hH}\ket{\Omega}~,
\end{aligned}
\end{equation}
with $\tau_{L/R}=\beta_{L/R}/2+\rmi t_{L/R}$. Finally, the one-particle energy basis $\ket{\Delta;\theta_L,\theta_R}$ diagonalizes $\hH_{L/R}$ with eigenvalues $E(\theta_{L/R})$ and resolves the identity as \cite{Xu:2024gfm}
\begin{equation}\label{eq:norm theta 1p}
\begin{aligned}
    \mathbb{1}_{\mathcal{H}_1}&=\int\rmd\theta_L\rmd\theta_R~\mu(\theta_L)\mu(\theta_R)\,\hat{\mathcal{F}}_\Delta^\dagger\qty(\ket{\theta_L}\otimes\ket{\theta_R})\qty(\bra{\theta_L}\otimes\bra{\theta_R})\hat{\mathcal{F}}_\Delta~,\\ \hat{\mathcal{F}}_\Delta\ket{\Delta;\theta_L,\theta_R}&=\sqrt{\bra{\theta_L}q^{\Delta\hat{n}}\ket{\theta_R}}\ket{\theta_L}\otimes\ket{\theta_R}~,
\end{aligned}
\end{equation}
where $\hat{\mathcal{F}}_\Delta:\mathcal{H}_1\to\mathcal{H}_0\otimes\mathcal{H}_0$ is the isometry of \cite{Xu:2024hoc,Xu:2024gfm,Okuyama:2024yya,Okuyama:2024gsn}.

\subsection{Algebraic entanglement entropy}\label{ssec:VNE}
The two-sided Hamiltonians and matter operators generate the \emph{double-scaled algebras} \cite{Lin:2022rbf,Xu:2024hoc}
\begin{equation}\label{eq:double scaled algebra}
    \mathcal{A}_{L/R}=\qty{\hH_{L/R},~\hmO_\Delta^{L/R}}~,
\end{equation}
which are type II$_1$ factors and commutants of each other. The state $\ket{\Omega}$ is cyclic and separating. It is also the tracial state of both algebras, that is, it defines their trace, which is unique up to normalization,
\begin{equation}\label{eq:algebra trace}
    \Tr[\hat{w}]=\bra{\Omega}\hat{w}\ket{\Omega}~,\qquad \Tr[\hat{w}_1\hat{w}_2]=\Tr[\hat{w}_2\hat{w}_1]~,\qquad \hat{w},\hat{w}_{1,2}\in\mathcal{A}_{L}~.
\end{equation}
Every vector in $\mathcal{H}_{\rm chord}$ is a limit of vectors of the form
\begin{equation}\label{eq:state from f}
    \ket{\Psi}=f\ket{\Omega}~,\qquad f=f(\hH_{L},\hmO^{L}_\Delta)\in\mathcal{A}_L~,
\end{equation}
and is represented on $\mathcal{A}_L$ by a density matrix $\hrho_L\in\mathcal{A}_L$ \cite{Aguilar-Gutierrez:2025otq},
\begin{equation}\label{eq:rho from state definition}
    \bra{\Psi}\hat{w}\ket{\Psi}=\Tr[\hrho_L\hat{w}]\quad\forall\,\hat{w}\in\mathcal{A}_{L}~,\qquad \hrho_L=ff^\dagger~,
\end{equation}
because $\bra{\Omega}f^\dagger\hat wf\ket{\Omega}=\Tr[ff^\dagger\hat w]$. The same vector also defines $\hrho_R\in\mathcal{A}_R$. The algebraic entanglement entropy is the von Neumann entropy of these density matrices with respect to the trace \eqref{eq:algebra trace},
\begin{equation}\label{eq:algebraic entropy}
    S(\hrho)\equiv\log\Tr\hrho-\frac{\Tr(\hrho\log\hrho)}{\Tr\hrho}=\log\bra{\Omega}\hrho\ket{\Omega}-\frac{\bra{\Omega}\hrho\log\hrho\ket{\Omega}}{\bra{\Omega}\hrho\ket{\Omega}}~.
\end{equation}
Its R\'enyi version is
\begin{equation}\label{eq:algebra Renyi entropy}
    S_\alpha(\hrho)\equiv\frac{1}{1-\alpha}\log\frac{\Tr\hrho^\alpha}{(\Tr\hrho)^\alpha}~.
\end{equation}
The two sides have the same algebraic entropy, $S(\hrho_L)=S(\hrho_R)$, because $\ket{\Psi}$ is pure and $\mathcal{A}_R=\mathcal{A}_L'$. This entropy is never positive, since $-S(\hrho)$ is the relative entropy between the state and the tracial state.

For a state without matter, $f=f_e(\hH)$ with $f_e$ real, and $\hrho=f_e(\hH)^2$. By \eqref{eq:norm theta}, the entropy \eqref{eq:algebraic entropy} is then a functional of the energy distribution $p(\theta)$ of the state,
\begin{equation}\label{eq:entropy probability dist}
\begin{aligned}
    S&=-\int_0^\pi\rmd\theta~p(\theta)\log\frac{p(\theta)}{\mu(\theta)}~,\\
    p(\theta)&\equiv \frac{\mu(\theta)f_e(E(\theta))^2}{\bra{\Psi}\ket{\Psi}}~,\qquad \int_0^\pi\rmd\theta~ p(\theta)=1~.
\end{aligned}
\end{equation}
Examples of these entropies are given in \cite{Aguilar-Gutierrez:2025otq}.

\section{Edge modes of the cosmological horizon}\label{sec:edge dS}
In this section we find the edge modes of the cosmological horizon in dS$_3$ gravity, and derive their density. The derivation uses neither the DSSYK model nor a proposal for its gravitational dual. Its result is a trace over the edge modes on one side of the horizon, for any function of the length $2\theta$ of the horizon. We then compare this trace with that of the DSSYK model, and find that both have the same form. This gives a dictionary between the two theories, in which $\theta$ labels the energy eigenstates of the DSSYK model, and $\lambda=4\pi G_N$. The dictionary also relates their Hamiltonians, once we choose a suitable clock at the podes (Sec.~\ref{ssec:length}).

To derive the trace over edge modes, we quantize a Cauchy slice between the two podes, and divide the slice at the horizon. We first find the phase space of the slice (Sec.~\ref{ssec:phase space}), and obtain its quantum states by canonical quantization (Sec.~\ref{ssec:length}). We then obtain the edge fields of the horizon and their corner symmetry (Sec.~\ref{ssec:dS3}), and express the wavefunctions of the slice in terms of the edge modes of its two parts (Sec.~\ref{ssec:splitting}). Finally, we obtain the trace over one of the two parts by requiring that it is cyclic in the presence of a particle (Sec.~\ref{ssec:map}).

\subsection{Slice between the podes}\label{ssec:phase space}
We work in units of the de Sitter radius. Consider two opposite static patches, with the metric
\begin{equation}\label{eq:dS3}
    \rmd s^2=-(1-r^2)\,\rmd t^2+\frac{\rmd r^2}{1-r^2}+r^2\,\rmd\phi^2~,\qquad \phi\sim\phi+2\theta~.
\end{equation}
The horizon at $r=1$, which the two patches share, is a circle of length $2\theta$. The center $r=0$ of each patch is its pode, and $t$ is the proper time there. A point mass without spin is located at each pode. Its rest mass $m_{\rm o}$ produces a deficit angle $8\pi G_N\,m_{\rm o}$ \cite{Deser:1983nh}, so that
\begin{equation}\label{eq:deficit}
    \theta=\pi-4\pi G_N\,m_{\rm o}~,\qquad 0<\theta<\pi~.
\end{equation}
The two masses are equal, because the patches share the horizon. They are positive for $\theta<\pi$, and the limit $\theta\to\pi$ is empty dS$_3$ space.

If $m_{\rm o}$ stays finite when $G_N\to0$, the deficit angle vanishes, and the point mass does not backreact on the geometry. As in Sec.~\ref{sec:intro}, we refer to the point mass as an observer only in this limit. If $m_{\rm o}$ is instead of order $1/G_N$, the backreaction shortens the horizon at leading order. The equations below hold in both cases. Moreover, as for the observer of \cite{Chandrasekaran:2022cip}, the mass is not a fixed parameter but a variable, conjugate to the proper time of the pode. The point mass thus carries a clock, whose reading is $t$.

\begin{figure}[t]
    \centering
    \subfloat[]{\begin{tikzpicture}[scale=1.02]
    \useasboundingbox (-2.75,-2.6) rectangle (2.75,2.6);
    \fill[blue!7] (-2,-2)--(0,0)--(-2,2)--cycle; \fill[blue!7] (2,-2)--(0,0)--(2,2)--cycle;
    \draw[thick] (-2,-2)--(-2,2); \draw[thick] (2,-2)--(2,2);
    \draw[thick,double] (-2,2)--(2,2); \draw[thick,double] (-2,-2)--(2,-2);
    \draw[violet,thin,dashed] (-2,-2)--(2,2); \draw[violet,thin,dashed] (-2,2)--(2,-2);
    \draw[blue,very thick] plot[domain=0:90,samples=31,variable=\s] ({2-\s/45},{asin(0.679*cos(\s))/45}); \draw[blue,very thick] plot[domain=90:180,samples=31,variable=\s] ({2-\s/45},{asin(0.2714*cos(\s))/45});
    \draw[green!45!black,very thick] plot[domain=-5:5,samples=81,variable=\s] ({2-atan2(exp(\s)*0.7341+exp(-\s)*0.9625,exp(\s)*0.679-exp(-\s)*0.2714)/45},{atan((exp(\s)-exp(-\s))/1.7449)/45});
    \draw[red,thick,->] (2,0.95)--(1.02,1.93); \draw[red,thick,->] (-0.42,-1.93)--(-1.95,-0.4);
    \fill[violet] (0,0) circle (2.6pt); \fill (2,0.95) circle (2.2pt); \fill (-2,-0.35) circle (2.2pt);
    \fill[green!45!black] (0.95,2) circle (2.2pt); \fill[green!45!black] (-0.35,-2) circle (2.2pt);
    \node[right] at (2,0.95) {$t_R$}; \node[left] at (-2,-0.35) {$t_L$};
    \node[violet] at (-0.56,0.2) {$2\theta$}; \node[green!45!black] at (0.44,1.22) {$\ell$};
    \node at (0,2.32) {$r=\infty$}; \node at (0,-2.32) {$r=\infty$};
    \node[rotate=90] at (-2.3,1.1) {$r=0$}; \node[rotate=90] at (2.3,-1.1) {$r=0$};
    \end{tikzpicture}}\hspace{1.2cm}
    \subfloat[]{\begin{tikzpicture}[scale=1.02]
    \useasboundingbox (-2.75,-2.6) rectangle (2.75,2.6);
    \draw[thick,fill=blue!7] (0,0) circle (2);
    \foreach \r in {0.938,1.252,1.450,1.587,1.687} \draw[green!45!black,thick] (0,0) circle (\r);
    \fill[green!45!black] (0,0) circle (2pt);
    \draw[violet,very thick,dashed] (1.05,-1.70)--(1.05,1.70);
    \node[violet] at (1.62,-1.95) {$2\theta$ fixed};
    \draw[->] (-2.5,0)--(2.6,0); \draw[->] (0,-2.4)--(0,2.45);
    \node at (2.62,-0.3) {${\rm Re}\,z$}; \node at (0.47,2.4) {${\rm Im}\,z$};
    \draw[violet] (0,0)--(1.05,1.702); \draw[violet] (0:0.5) arc (0:58.3:0.5);
    \fill[violet] (1.05,1.702) circle (1.6pt);
    \node[violet] at (29:0.72) {$\theta$}; \node[violet] at (1.42,1.95) {$\rme^{\rmi\theta}$};
    \draw[green!45!black,->] (150:0.62) arc (150:240:0.62);
    \node[green!45!black] at (-1.6,2.25) {$n=0,1,2,\dots$};
    \end{tikzpicture}}
    \caption{(a) Conformal diagram of dS$_3$ space with a point mass at each pode, $r=0$ (black lines). The slice (blue) connects the podes at their proper times $t_L$ and $t_R$. It is divided at the horizon, a circle of length $2\theta$ (violet dot). Light rays (red) reach or leave the podes at these times. They lead to the ends of a geodesic from past to future infinity (green). The length $\ell$ of the geodesic measures the rapidity $\eta=t_L+t_R$ at the horizon. (b) Phase space of the slice, the disc $\abs{z}<1$ of \eqref{eq:disc}. In the quantum theory, the length is a multiple of $4\pi G_N$ (green point and circles). The arrow is the rotation generated by the length, which changes the phase of $z$. Since ${\rm Re}\,z=\cos\theta$, the slices with a horizon of fixed length $2\theta$ are on a vertical line (violet, dashed). It ends at the points $z=\rme^{\pm\rmi\theta}$ of the boundary, where $\eta\to\pm\infty$.}
    \label{fig:slice}
\end{figure}
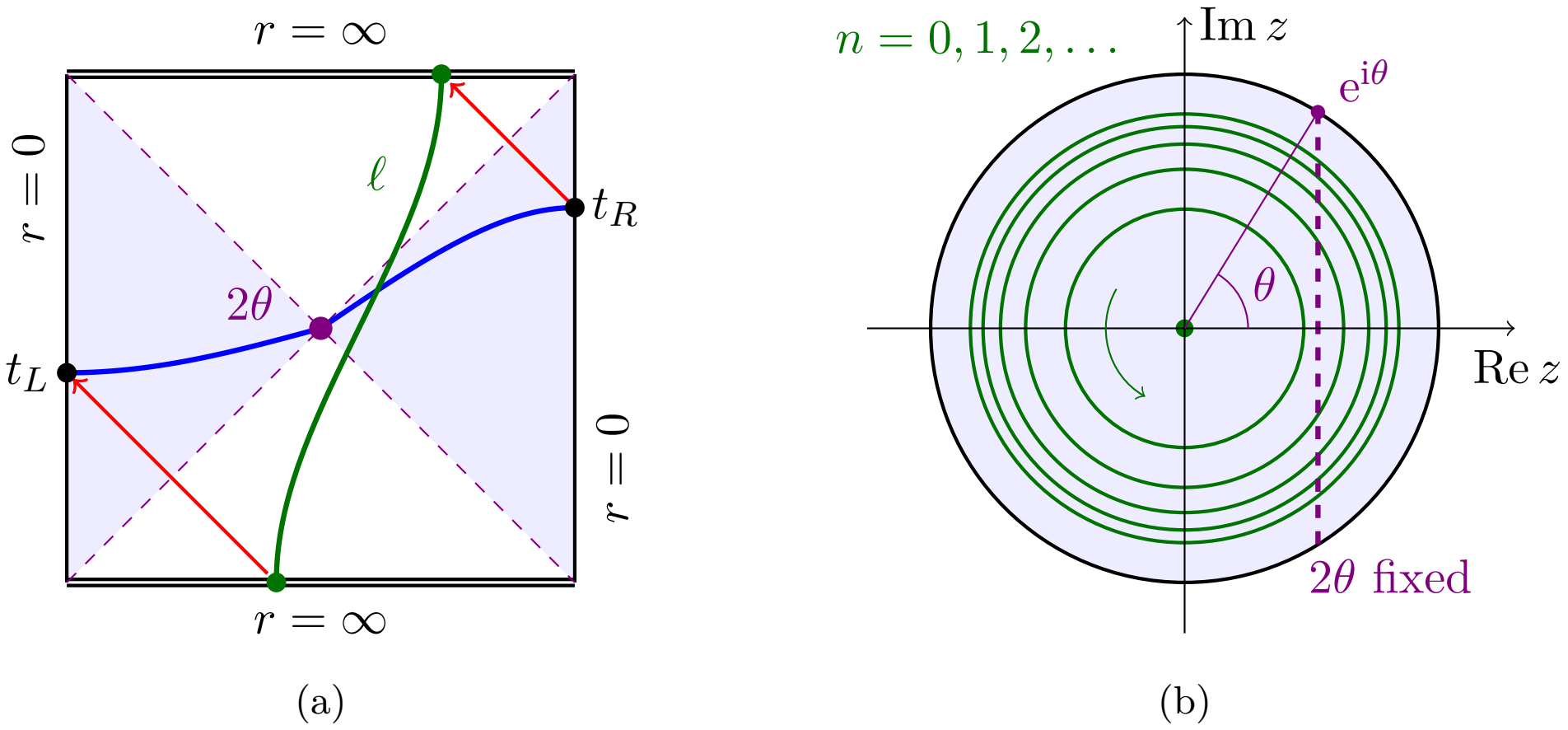

\paragraph{Phase space} Consider a slice that connects the two podes of dS$_3$ space. It ends at the left pode at the proper time $t_L$, and at the right pode at the proper time $t_R$. The horizon divides the slice into two halves, one in each static patch. We choose each half to be a surface of constant $t$ in its patch. At the horizon, one of the surfaces is boosted relative to the other with the rapidity
\begin{equation}\label{eq:rapidity}
    \eta\equiv t_L+t_R~,\qquad -\infty<\eta<\infty~.
\end{equation}
The coordinate $t$ of \eqref{eq:dS3} grows towards the future in one patch and towards the past in the other (Fig.~\ref{fig:slice}(a)). For this reason the rapidity is the sum of the two times. Up to gauge transformations, the slice and the fields on it are determined by $\theta$ and $\eta$. Since the mass at a pode is conjugate to its proper time, the symplectic form of these variables is
\begin{equation}\label{eq:slice symplectic}
    \boldsymbol{\Omega}=-\delta m_{\rm o}\wedge\delta\eta=\frac{1}{8\pi G_N}\,\delta(2\theta)\wedge\delta\eta=\frac1\lambda\,\delta\theta\wedge\delta\eta~,\qquad \lambda\equiv4\pi G_N~,
\end{equation}
with $\delta$ the exterior derivative in the space of solutions. In Sec.~\ref{ssec:dS3} we introduce the Chern-Simons formulation of dS$_3$ gravity, where each of the two connections of the theory contributes one half of this symplectic form. The length of the horizon divided by $8\pi G_N$ is thus conjugate to the rapidity, as for black holes \cite{Carlip:1993sa} and for a general entangling surface \cite{Donnelly:2016auv}.

\paragraph{Length of the slice} The distance between the podes along the slice is $\pi$ for every $\theta$, so it does not distinguish the solutions. However, the surfaces of constant $t$ that contain its two halves continue beyond the horizon, to the regions with $r>1$. There they are timelike, and end at past and future infinity. The proper times of the podes therefore also label points at infinity. Namely, a light ray that leaves a pode at the time $t$ arrives at future infinity at the point with the same coordinate $t$. Similarly, a light ray that reaches the pode at the time $t$ comes from the point at past infinity with this coordinate. We can then describe the slice by a timelike geodesic from past to future infinity (green line in Fig.~\ref{fig:slice}(a)), whose ends have the same angle $\phi$. It starts at the point that corresponds to the time $t_L$ of the left pode, and ends at the point that corresponds to the time $t_R$ of the right pode. Let $X_1$ and $X_2$ be its ends, as unit vectors in four-dimensional Minkowski space, and $X_1'$ and $X_2'$ their images under $\phi\to\phi+2\theta$. The proper time along the geodesic diverges when the ends approach infinity. The combination
\begin{equation}\label{eq:length}
\begin{aligned}
    \rme^{-2\ell}&\equiv\frac{(X_1\cdot X_1')\,(X_2\cdot X_2')}{(X_1\cdot X_2)\,(X_1'\cdot X_2')}~,\\
    \rme^{-\ell}&=\frac{\sin^2\theta}{\cosh^2(\eta/2)}
\end{aligned}
\end{equation}
is however finite, and does not depend on how each of the ends approaches infinity. We call $\ell\geq0$ the length of the slice. In Sec.~\ref{ssec:closing} we show that no other regularization of the length is compatible with a bipartition of the slice. For two ends at the same radius $r\gg1$, close to past and future infinity, the proper time between them is $\ell+2\log(2r\sin\theta)$, up to corrections of order $1/r^2$. The shortest slice, with $\ell=0$, has $\eta=0$ and a horizon of length $\pi$. Meanwhile, in Sec.~\ref{ssec:framing} we discuss the interpretation of the minimal length.

\paragraph{Phase space as a disc} In terms of the complex variable
\begin{equation}\label{eq:disc}
\begin{aligned}
    z&\equiv\cos\theta+\rmi\,\sin\theta\,\tanh\frac\eta2~,\qquad z+z^*=2\cos\theta~,\qquad 1-\abs{z}^2=\rme^{-\ell}~,\\
    \boldsymbol{\Omega}&=\frac{\rmi}{\lambda}\,\frac{\delta z^*\wedge\delta z}{1-\abs{z}^2}~,\qquad \qty{z,z^*}=-\rmi\lambda\qty(1-\abs{z}^2)~,
\end{aligned}
\end{equation}
the phase space is the disc $\abs{z}<1$, which the map $(\theta,\eta)\to z$ covers once (Fig.~\ref{fig:slice}(b)).\footnote{This phase space was obtained before in \cite{Marini:2026zjk} and, in different variables, in \cite{Verlinde:2024znh,Blommaert:2024ymv}. We compare the derivations in App.~\ref{app:proposals}.} Since $\ell$ only depends on $\abs{z}$, the slices of equal length form circles around the center of the disc. The length therefore generates the rotations of the disc,
\begin{equation}\label{eq:rotations}
    \qty{\frac\ell\lambda\,,\,z}=\rmi z~,
\end{equation}
which have period $2\pi$. These rotations stay inside the disc, so they do not change the sign of the masses at the podes. In Sec.~\ref{ssec:dS3} we show that the condition $0<\theta<\pi$ is a consequence of gauge invariance.

\subsection{Quantization of the length}\label{ssec:length}
We now apply canonical quantization to the phase space of Sec.~\ref{ssec:phase space}. The resulting Hilbert space was first found in \cite{Verlinde:2024znh}, from the Wilson lines of one of the two Chern-Simons connections and with a different value of $\lambda$ in units of $G_N$ (App.~\ref{app:proposals}). The phase-space variables $\theta$ and $\eta$ label the solutions of dS$_3$ gravity up to gauge transformations, so the constraints are already solved. It remains to promote the variables to operators, and their Poisson brackets to commutators, $\qty{\cdot\,,\cdot}\to-\rmi\,[\,\cdot\,,\cdot\,]$. For $\theta$ and $\eta$, the symplectic form \eqref{eq:slice symplectic} gives
\begin{equation}\label{eq:canonical pair}
    \qty{\theta,\eta}=-\lambda\qquad\longrightarrow\qquad [\hat\theta,\hat\eta]=-\rmi\lambda~.
\end{equation}
However, a self-adjoint operator $\hat\eta$ would generate translations of $\theta$ by any amount, which leave the range $0<\theta<\pi$. We therefore quantize the variable $z$ and the length $\ell$, which generates rotations that stay inside the phase space. The Poisson bracket \eqref{eq:rotations} becomes
\begin{equation}\label{eq:length commutator}
    [\hat\ell,\hat z]=-\lambda\,\hat z~,\qquad [\hat\ell,\hat z^\dagger]=\lambda\,\hat z^\dagger~.
\end{equation}
The operator $\hat z^\dagger$ thus increases the length by $\lambda$, and $\hat z$ decreases it. To write the relation $\rme^{-\ell}=1-\abs{z}^2$ between operators, we have to choose the order of $\hat z$ and $\hat z^\dagger$. With $\hat z^\dagger$ on the left, \eqref{eq:length commutator} implies
\begin{equation}\label{eq:quantum disc}
    \qty[\hat z,\hat z^\dagger]=(1-q)\qty(1-\hat z^\dagger\hat z)~,\qquad \rme^{-\hat\ell}\equiv1-\hat z^\dagger\hat z~,\qquad q\equiv\rme^{-\lambda}=\rme^{-4\pi G_N}~.
\end{equation}
For small $\lambda$, this commutator reproduces the Poisson bracket of $z$ and $z^*$ in \eqref{eq:disc}. The algebra \eqref{eq:quantum disc} is known as the quantum disc \cite{Klimek:1993uu}. Since the length is not negative, there is a state $\ket{0}$ with $\hat z\ket{0}=0$. This state is the shortest slice, with $\ell=0$, and the other states follow from it,
\begin{equation}\label{eq:quantized length}
    {~\begin{aligned}
    \hat\ell\ket{n}&=4\pi G_N\,n\ket{n}~,\qquad n=0,1,2,\dots~,\\
    \hat z\ket{n}&=\sqrt{1-q^n}\,\ket{n-1}~,\qquad 2\cos\hat\theta=\hat z+\hat z^\dagger~.
    \end{aligned}~}
\end{equation}
The length of the slice is thus discrete, because it generates a periodic motion in the phase space. However, canonical quantization does not determine the order of the operators in \eqref{eq:quantum disc}, which matters at subleading orders in $G_N$. For this reason, we use the order of the Wilson lines in the Chern-Simons formulation. There, the variable $z$ is the ratio between two Wilson lines that connect the ends of the slice. The first one winds once around the horizon, and the second one does not wind. The relations between their quantum operators are known for one connection \cite{Verlinde:2024znh}. The spacing $4\pi G_N$ of the length, in contrast, does not depend on this order, because it follows from the period of the classical motion.

\paragraph{Chord Hilbert space} The states in \eqref{eq:quantized length} are states of the slice in dS$_3$ space. However, they form the same Hilbert space as the chord states \eqref{eq:H chord zero} of the DSSYK model. To compare the two theories, we also need a notion of time for the slice. In a closed universe, the total Hamiltonian vanishes by the constraints, so the evolution is relative to the clocks at the podes. By \eqref{eq:deficit} and \eqref{eq:slice symplectic}, the rapidity $\eta=t_L+t_R$ is translated by
\begin{equation}\label{eq:horizon charge}
    \frac{\theta}{\lambda}=\frac{2\theta}{8\pi G_N}=\frac{1}{4G_N}-m_{\rm o}~,\qquad \qty{\eta\,,\frac\theta\lambda}=1~.
\end{equation}
This is the Noether charge of the boost $\partial_t$ at the horizon \cite{Wald:1993nt,Carlip:1993sa}. A function $E(\theta)$ of this charge also translates $\eta$, at the rate $\lambda\,\partial_\theta E(\theta)$, which depends on the length of the horizon. The choice of this function is a choice of clock. We follow \cite{Verlinde:2024znh}, where the Hamiltonian is proportional to the trace $2\cos\theta$ of the holonomy along the horizon,
\begin{equation}\label{eq:chord from gravity}
    \hH_{\rm bulk}\equiv-\frac{2J}{\sqrt{\lambda(1-q)}}\,\cos\hat\theta~,\qquad \lambda=4\pi G_N~,
\end{equation}
which corresponds to the Hamiltonian $\hH$ of the DSSYK model \eqref{eq:H zero particle} if $\hat z$ is identified with $\sqrt{1-q}\,\ha$. Both operators then have the eigenvalues $E(\theta)$ in \eqref{eq:energy}, and the length of the slice in units of $4\pi G_N$ corresponds to the number of chords. In particular, the shortest slice corresponds to the state $\ket{\Omega}$ without chords, and the slice with a horizon of length $2\theta$ to the energy eigenstate $\ket{\theta}$. With the normalization $\bra{0}\ket{\theta}=1$, its wavefunction $\bra{n}\ket{\theta}$ is the q-Hermite polynomial \eqref{eq:H_n def}. 

The choice \eqref{eq:chord from gravity} is motivated by the DSSYK model, and does not follow from dS$_3$ gravity. For small $\lambda$, a time $t$ then changes the rapidity by $2Jt\sin\theta$. However, the states $\ket{n}$ and $\ket{\theta}$ \emph{do not depend on this choice}. The same holds for the trace \eqref{eq:main trace} that we derive in Sec.~\ref{ssec:map}, because it applies to any function of $\hat\theta$. The choice \eqref{eq:chord from gravity} only determines how the times and temperatures of the two theories are related.

\paragraph{Long slices} For a long slice (i.e.~$|\eta|\gg1$), \eqref{eq:length} gives $\ell\simeq\abs{\eta}-2\log(2\sin\theta)$, so the length is the rapidity up to a function of $\theta$. In this limit $q^n\ll1$, so the factors $\sqrt{1-q^n}$ in \eqref{eq:quantized length} are close to one, and $\hat z$ and $\hat z^\dagger$ only shift $n$ by one unit. The wavefunctions then become plane waves with momentum $\pm\theta$, and
\begin{equation}\label{eq:torus algebra}
    \rme^{\rmi\hat\theta}\,\rme^{-\frac{\lambda\hn}{2}}=q^{\frac12}\,\rme^{-\frac{\lambda\hn}{2}}\,\rme^{\rmi\hat\theta}~,
\end{equation}
as follows from \eqref{eq:slice symplectic} for a rapidity $\lambda n$. For a long slice, the integer $n$ is therefore the rapidity between its two halves, in units of $4\pi G_N$. This unit does not depend on the definition \eqref{eq:length} of the length. Accordingly, the number of states with a rapidity $\abs{\eta}<\eta_0$ is, for $\eta_0\gg1$, the volume of this region of the phase space,
\begin{equation}\label{eq:state counting}
    \int_0^\pi\rmd\theta\int_{-\eta_0}^{\eta_0}\frac{\rmd\eta}{2\pi\lambda}=\frac{\eta_0}{4\pi G_N}~.
\end{equation}
This number is finite because the masses at the podes are bounded, $0<m_{\rm o}<\frac{1}{4G_N}$.

\subsection{Edge fields and corner symmetry}\label{ssec:dS3}
We remark that the slice between the two podes is gauge invariant as a whole, but each of its parts is not. We now find the edge modes that one part requires, from the phase space of the Chern-Simons formulation.

\paragraph{Edge fields} In dS$_3$ gravity, the spin connection $\omega$ and the dreibein $e$ combine into a flat SL$(2,\mathbb{C})$ connection $A=\omega+\rmi e$ and its complex conjugate $\bar A$. The action of dS$_3$ gravity is then the sum of a Chern-Simons action for $A$ and of its complex conjugate (c.c.) \cite{Witten:1988hc},
\begin{equation}\label{eq:level}
    \frac{\kappa}{4\pi}\int\Tr_{2\times2}\qty(A\wedge\rmd A+\tfrac23A\wedge A\wedge A)+{\rm c.c.}~,\qquad \kappa=-\frac{\rmi}{4G_N}~,
\end{equation}
where $\kappa$ is the level. To find the edge fields, we follow \cite{Donnelly:2016auv}, which uses the metric variables, and the extensions to Chern-Simons theory \cite{Geiller:2017xad} and to first-order variables \cite{Geiller:2017whh}. Let $\Sigma$ be the part of the slice between one pode and the horizon $\partial\Sigma$. The symplectic form of this part, and its contraction with a gauge transformation $\delta_\varepsilon A=D_A\varepsilon\equiv\rmd\varepsilon+[A,\varepsilon]$, are
\begin{equation}\label{eq:symplectic bulk}
\begin{aligned}
    \boldsymbol{\Omega}_\Sigma&=-\frac{\kappa}{4\pi}\int_\Sigma\Tr_{2\times2}\qty(\delta A\wedge\delta A)+{\rm c.c.}~,\\
    \boldsymbol{\Omega}_\Sigma(\delta_\varepsilon A,\delta A)&=-\frac{\kappa}{2\pi}\oint_{\partial\Sigma}\Tr_{2\times2}\qty(\varepsilon\,\delta A)+{\rm c.c.}~,
\end{aligned}
\end{equation}
on the solutions of the constraint $\rmd A+A\wedge A=0$. For the complete slice, the contributions of the two parts to the second line cancel. For one part alone, in contrast, the contribution remains, so a gauge transformation that acts at the horizon is not a redundancy. To restore the gauge invariance, one includes a field $Y(\phi)\in{\rm SL}(2,\mathbb{C})$ at the horizon, which transforms as $Y\to Y\Lambda$ when $A\to\Lambda^{-1}A\Lambda+\Lambda^{-1}\rmd\Lambda$. The connection $A^Y$ in the frame of $Y$ is then invariant, and the symplectic form evaluated on it is
\begin{equation}\label{eq:extended symplectic}
    {~\begin{aligned}
    \boldsymbol{\Omega}_{\rm h}&=\boldsymbol{\Omega}_\Sigma+\frac{\kappa}{2\pi}\oint_{\partial\Sigma}\Tr_{2\times2}\qty[\mathsf{y}\wedge\qty(\delta A-\tfrac12D_A\mathsf{y})]+{\rm c.c.}~,\\
    \mathsf{y}&\equiv Y^{-1}\delta Y~,\qquad A^Y\equiv YAY^{-1}-\rmd Y\,Y^{-1}~,
    \end{aligned}~}
\end{equation}
since $\delta A^Y=Y(\delta A-D_A\mathsf{y})Y^{-1}$. The contraction of this symplectic form with any gauge transformation vanishes. The pairs $(A,Y)$ thus form the extended phase space of \cite{Donnelly:2016auv,Geiller:2017xad} for one part of the slice.

The edge field $Y$ contains the location of the horizon. To see this, note that the spin connection and the dreibein take values in the algebra of SL$(2,\mathbb{R})$, the group of local Lorentz transformations. The matrix
\begin{equation}\label{eq:horizon location}
    X(\phi)\equiv Y\,\sigma_2\,Y^\dagger~,\qquad X^\dagger=X~,\qquad \det X=-1~,
\end{equation}
is invariant under these transformations, because $\Lambda\,\sigma_2\Lambda^T=\sigma_2$ for $\Lambda\in{\rm SL}(2,\mathbb{R})$. Moreover, it is Hermitian and has determinant $-1$. Such matrices form the hyperboloid of unit vectors in four-dimensional Minkowski space, that is, dS$_3$ space. The field $Y$ therefore contains the location of each point of the horizon in dS$_3$ space and a local Lorentz frame there. These are the embedding fields and the normal frame of \cite{Donnelly:2016auv}.

To find the symplectic form on the solutions, we solve the constraint $\rmd A+A\wedge A=0$ with
\begin{equation}\label{eq:flat connection}
    A=U^{-1}\qty(\rmi\theta\sigma_3\,\rmd\bar\phi)\,U+U^{-1}\rmd U~,\qquad \bar\phi\equiv\frac{\phi}{2\theta}\sim\bar\phi+1~,
\end{equation}
with $\sigma_3$ a Pauli matrix, $U\in{\rm SL}(2,\mathbb{C})$, and $U=\mathbb{1}$ at the pode. The holonomy of this connection along the horizon is $\rme^{\rmi\theta\sigma_3}$, up to conjugation. On these solutions, the symplectic form \eqref{eq:extended symplectic} is an integral over the horizon,
\begin{equation}\label{eq:horizon symplectic}
\begin{aligned}
    \boldsymbol{\Omega}_{\rm h}&=\frac{1}{8\pi G_N}\int_0^1\rmd\bar\phi\;\delta\qty[\theta\,\Tr_{2\times2}\qty(\sigma_3\,\delta g\,g^{-1})]\\
    &\qquad-\frac{\kappa}{4\pi}\oint_{\partial\Sigma}\Tr_{2\times2}\qty[\delta g\,g^{-1}\wedge\rmd\qty(\delta g\,g^{-1})]+{\rm c.c.}~,\\
    g(\bar\phi)&\equiv U\big|_{\partial\Sigma}\,Y^{-1}~,\qquad \frac{\rmi\kappa}{2\pi}=\frac{1}{8\pi G_N}~.
\end{aligned}
\end{equation}
The phase space of one part of the slice thus consists of the length of the horizon and of the gauge-invariant field $g(\bar\phi)$. This field contains the location and the frame of the horizon relative to the pode.

\paragraph{Gauge invariance and positive mass} The observables of the complete slice depend on the holonomy $\rme^{\rmi\theta\sigma_3}$ and on the parallel transport $\rme^{\frac\eta2\sigma_3}$ between the podes. However, two transformations act on $\theta$ and $\eta$ but not on these observables. The first one is the gauge transformation $\rme^{2\pi\rmi\bar\phi\,\sigma_3}$, which winds around the horizon and shifts $\theta$ by $2\pi$. The second one is a rotation of the local frames by the angle $\pi$. This rotation reverses the directions along the slice and along the horizon, and changes the signs of $\theta$ and $\eta$. Hence
\begin{equation}\label{eq:gauge images}
    (\theta\,,\eta)\;\sim\;(\theta+2\pi\,,\eta)\;\sim\;(-\theta\,,-\eta)~.
\end{equation}
The variable $z$ in \eqref{eq:disc} and the length \eqref{eq:length} are invariant under both transformations.\footnote{The holonomies are elements of SL$(2,\mathbb{C})$, which also acts on spinors. If elements that differ by a sign were identified, $\theta$ would be equivalent to $\theta+\pi$, and therefore to $\pi-\theta$. The horizons of length $2\theta$ and $2\pi-2\theta$ could then not be distinguished, although the masses at their podes are different and positive.} The disc $\abs{z}<1$ is thus the space of all the real values of $\theta$ and $\eta$ with this identification, and the points with $\sin\theta=0$ are at its boundary. In particular, the interval $0<\theta<\pi$ contains one representative of each orbit. A horizon that is longer than that of empty dS$_3$ space is therefore not a new state. Namely, for $\pi<\theta<2\pi$ it has the same observables as a horizon of length $2(2\pi-\theta)$, with positive masses at the podes. The positive mass in \eqref{eq:deficit} is thus not an additional condition in the Chern-Simons formulation. In the metric formulation, in contrast, the two geometries are different, and the positive mass is a property of the point masses at the podes. The phase space is nevertheless the same in both formulations.

The discrete length of the slice also follows from the identification \eqref{eq:gauge images}. In the quantum theory the wavefunctions are periodic in $\theta$, so the rapidity is a multiple of $\lambda$. Moreover, the rapidities $\lambda n$ and $-\lambda n$ are equivalent. This leaves the values $n=0,1,2,\dots$ of the length in \eqref{eq:quantized length}.

\paragraph{Corner symmetry} The reorientations $Y\to h\,Y$ of the edge field, with $h(\phi)\in{\rm SL}(2,\mathbb{C})$ and $A$ fixed, commute with gauge transformations, and act as $g\to g\,h^{-1}$. For $h=\rme^{\varepsilon}$, they are generated by the components of $A^Y$,
\begin{equation}\label{eq:corner algebra}
\begin{aligned}
    \mathcal{J}[\varepsilon]&=-\frac{\kappa}{2\pi}\oint_{\partial\Sigma}\Tr_{2\times2}\qty(\varepsilon\,A^Y)~,\\
    \qty{\mathcal{J}[\varepsilon_1],\mathcal{J}[\varepsilon_2]}&=\mathcal{J}\big[[\varepsilon_1,\varepsilon_2]\big]+\frac{\kappa}{2\pi}\oint_{\partial\Sigma}\Tr_{2\times2}\qty(\varepsilon_1\,\rmd\varepsilon_2)~.
\end{aligned}
\end{equation}
These charges form an SL$(2,\mathbb{C})$ current algebra of level $\kappa$. This is also the symmetry of the complexified Wess-Zumino-Witten model that was proposed in \cite{Anninos:2021ihe} as the edge theory of dS$_3$ gravity. With the contribution of $\bar A$, the real charges are the components of the dreibein and of the spin connection in the frame of $Y$. They generate the local Lorentz transformations ($\varepsilon$ real) and the translations of the horizon ($\varepsilon$ imaginary),
\begin{equation}\label{eq:JP}
\begin{aligned}
    \mathsf{J}_a&=\frac{e_{a\phi}}{8\pi G_N}~,\qquad \mathsf{P}_a=\frac{\omega_{a\phi}}{8\pi G_N}~,\qquad \mathsf{J}_a\mathsf{J}^a=\frac{g_{\phi\phi}}{(8\pi G_N)^2}~,\\
    \qty{\mathsf{J}_a(\phi),\mathsf{J}_b(\phi')}&=\epsilon_{ab}{}^c\,\mathsf{J}_c\,\delta(\phi-\phi')~,\\
    \qty{\mathsf{P}_a(\phi),\mathsf{P}_b(\phi')}&=-\epsilon_{ab}{}^c\,\mathsf{J}_c\,\delta(\phi-\phi')~,\\
    \qty{\mathsf{J}_a(\phi),\mathsf{P}_b(\phi')}&=\epsilon_{ab}{}^c\,\mathsf{P}_c\,\delta(\phi-\phi')+\frac{\eta_{ab}}{8\pi G_N}\,\partial_\phi\delta(\phi-\phi')~.
\end{aligned}
\end{equation}
The local Lorentz transformations close without a central term. Their Casimir is the square of the length density of the entangling surface, as for the metric variables in any dimension \cite{Donnelly:2016auv}. The translations, in turn, move $X(\phi)$, and the commutator of two of them is a Lorentz transformation, as for the isometries of dS$_3$ space. Finally, the product $\mathsf{J}_a\mathsf{P}^a$ generates the diffeomorphisms along the horizon. The surface symmetries Diff$(\partial\Sigma)\ltimes{\rm SL}(2,\mathbb{R})^{\partial\Sigma}$ of \cite{Donnelly:2016auv,Geiller:2017whh} are thus those generated by $\mathsf{J}_a$ and $\mathsf{J}_a\mathsf{P}^a$.\footnote{See \cite{Neri:2026vak} for the representations of the corner symmetries of a circle.} The trace $2\cos\theta$ of the holonomy along the horizon is invariant under all these transformations, and therefore labels the representations of the complete algebra.

\paragraph{Zero modes} We now restrict to zero modes, the edge fields that are invariant under translations along the horizon. The entangling surface is then a circle around the pode, at the radius $r_{\rm c}$, and $g$ does not depend on $\bar\phi$. The field $g$ thus contains the position of this circle in the two directions normal to it, and the rapidity of a local frame whose third axis is tangent to it. Such fields take values in a subgroup SL$(2,\mathbb{R})$ of SL$(2,\mathbb{C})$, generated by $\sigma_3$ and by $\rmi\sigma_\pm$, with $\sigma_\pm=\frac12(\sigma_1\pm\rmi\sigma_2)$. The matrix $\sigma_3$ generates boosts in the plane normal to the circle, and $\rmi\sigma_\pm$ generate its displacements in the two null directions of this plane. For $g$ in this subgroup $\Tr_{2\times2}(\sigma_3\,\delta g\,g^{-1})$ is real, so $A$ and $\bar A$ contribute equally to \eqref{eq:horizon symplectic}. Their sum is the symplectic form of the action
\begin{equation}\label{eq:zero mode action}
    \frac{1}{\lambda}\int\rmd t\;\theta\,\Tr_{2\times2}\qty(\sigma_3\,\partial_tg\,g^{-1})~,\qquad \lambda=4\pi G_N~.
\end{equation}
For a boost $g=\rme^{\frac\eta2\sigma_3}$ this action is $\frac1\lambda\int\rmd t\,\theta\,\partial_t\eta$, in agreement with \eqref{eq:slice symplectic}. The corner symmetry that remains consists of the transformations $g\to g\,h^{-1}$ with $h$ a constant element of the same subgroup. By \eqref{eq:JP}, their charges are the length $2\theta r_{\rm c}$ of the circle and its derivatives in the two null directions,
\begin{equation}\label{eq:cut charges}
    {~\begin{aligned}
    \mathsf{J}&=\frac{2\theta\,r_{\rm c}}{8\pi G_N}~,\qquad \mathsf{P}_\pm=\frac{2\theta\,\nabla_\pm r_{\rm c}}{8\pi G_N}~,\\
    \mathsf{J}^2+\mathsf{P}_+\mathsf{P}_-&=\qty(\frac{2\theta}{8\pi G_N})^2=\frac{\theta^2}{\lambda^2}~,\\
    \qty{\mathsf{J},\mathsf{P}_\pm}&=\mp\mathsf{P}_\pm~,\qquad \qty{\mathsf{P}_+,\mathsf{P}_-}=-2\,\mathsf{J}~.
    \end{aligned}~}
\end{equation}
These charges form the Lie algebra of SL$(2,\mathbb{R})$. In particular, the length of the circle generates boosts, and the Casimir is the square of the length of the horizon, both in units of $8\pi G_N$. Unlike the length of the circle, the Casimir does not depend on where the slice is divided. The length of the horizon thus labels the representations of the corner symmetry.

\subsection{Dividing the slice at the horizon}\label{ssec:splitting}
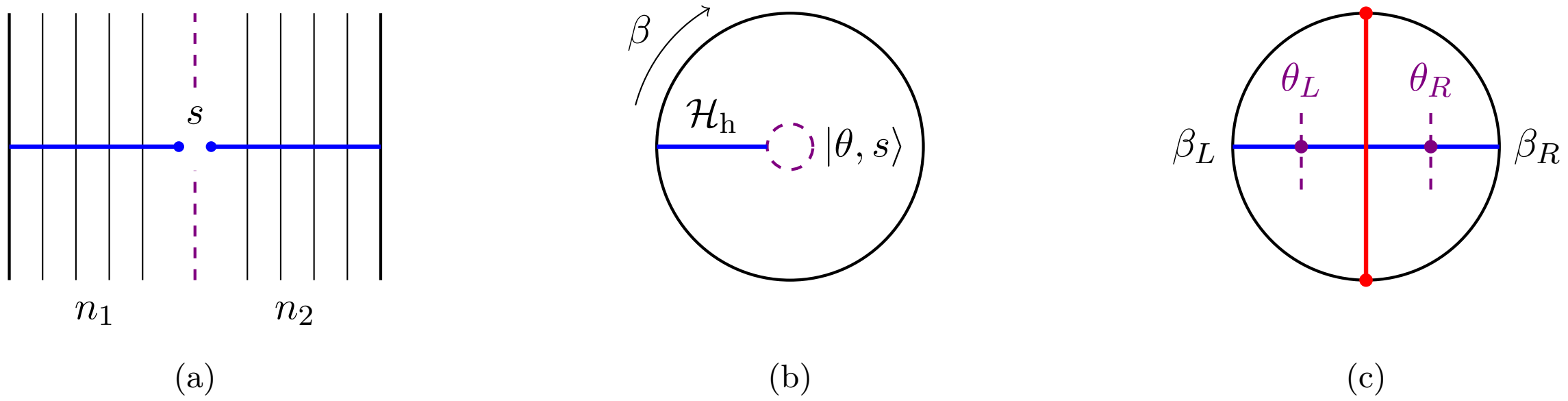
\begin{figure}
    \centering
    \subfloat[]{\begin{tikzpicture}[scale=0.92]
    \useasboundingbox (-0.45,-2.05) rectangle (4.35,1.75);
    \draw[thick] (0,-1.4)--(0,1.4); \draw[thick] (3.9,-1.4)--(3.9,1.4);
    \foreach \x in {0.35,0.7,1.05,1.4,2.5,2.85,3.2,3.55} \draw (\x,-1.4)--(\x,1.4);
    \draw[blue,very thick] (0,0)--(1.78,0); \draw[blue,very thick] (2.12,0)--(3.9,0);
    \fill[blue] (1.78,0) circle (1.6pt); \fill[blue] (2.12,0) circle (1.6pt);
    \draw[violet,thick,dashed] (1.95,-1.4)--(1.95,-0.25); \draw[violet,thick,dashed] (1.95,0.62)--(1.95,1.4); \node at (1.95,0.33) {$s$};
    \node at (0.9,-1.75) {$n_1$}; \node at (3.0,-1.75) {$n_2$};
    \end{tikzpicture}}\hfill
    \subfloat[]{\begin{tikzpicture}[scale=0.92]
    \useasboundingbox (-2.1,-2.05) rectangle (2.1,1.75);
    \draw[thick] (0,0) circle (1.4); \draw[violet,thick,dashed] (0,0) circle (0.24);
    \draw[blue,very thick] (-1.4,0)--(-0.24,0);
    \node[above] at (-0.82,0) {$\mathcal{H}_{\rm h}$}; \node[right] at (0.2,0) {$\ket{\theta,s}$};
    \draw[->] (165:1.68) arc (165:120:1.68); \node at (143:1.98) {$\beta$};
    \end{tikzpicture}}\hfill
    \subfloat[]{\begin{tikzpicture}[scale=0.92]
    \useasboundingbox (-2.2,-2.05) rectangle (2.2,1.75);
    \draw[thick] (0,0) circle (1.4);
    \draw[blue,very thick] (-1.4,0)--(1.4,0);
    \draw[red,very thick] (0,1.4)--(0,-1.4); \fill[red] (0,1.4) circle (2pt); \fill[red] (0,-1.4) circle (2pt);
    \fill[violet] (-0.68,0) circle (2pt); \fill[violet] (0.68,0) circle (2pt);
    \draw[violet,thick,dashed] (-0.68,-0.45)--(-0.68,0.45); \draw[violet,thick,dashed] (0.68,-0.45)--(0.68,0.45);
    \node[violet] at (-0.68,0.7) {$\theta_L$}; \node[violet] at (0.68,0.7) {$\theta_R$};
    \node at (-1.8,0) {$\beta_L$}; \node at (1.8,0) {$\beta_R$};
    \end{tikzpicture}}
    \caption{(a) Slice (blue) of length $4\pi G_N\,n$ between its two ends (thick lines). Each unit $4\pi G_N$ of the length is dual to a Hamiltonian chord of the DSSYK model (thin lines). The entangling surface (violet, dashed) divides the slice into two parts, with $n_1$ and $n_2$ units of length. These parts carry opposite charges $s$ under displacements of the entangling surface. (b) Representation of $Z(\beta)$ with a small disk around the horizon removed (violet, dashed). The path integral over this geometry is a trace over the Hilbert space $\mathcal{H}_{\rm h}$ of the part of the slice between one of its ends and the hole. (c) Representation of $Z_\Delta(\beta_L,\beta_R)$ with a particle worldline (red). The slice can be divided at the horizon (violet) on either side of the particle.}
    \label{fig:factorization}
\end{figure}

We now divide the slice at the horizon, and express the wavefunctions of Sec.~\ref{ssec:length} in terms of its two parts. These wavefunctions are continuous q-Hermite polynomials, whose generating function is a product of two factors, each of which depends on one sign of $\theta$,
\begin{equation}\label{eq:generating}
    \sum_{n=0}^\infty\frac{H_n(\cos\theta|q)}{(q;q)_n}\,x^n=\frac{1}{(x\,\rme^{\rmi\theta};q)_\infty\,(x\,\rme^{-\rmi\theta};q)_\infty}~,\qquad\abs{x}<1~.
\end{equation}
We evaluate this product on the circle $x=\sqrt q\,\rme^{\rmi s}$. Its Fourier coefficients then give the energy eigenfunctions \eqref{eq:H_n def} as an overlap of two wavefunctions \cite{Belaey:2025ijg},
\begin{equation}\label{eq:edge modes}
\begin{aligned}
    \bra{n}\ket{\theta}&=\sqrt{\frac{(q;q)_n}{q^n}}\int_{-\pi}^{\pi}\rmd s\,u_{\theta}(n_1,s)\,u_{-\theta}(n_2,s)~,\\
    u_\theta(n,s)&\equiv\frac{\rme^{-\rmi sn}}{\sqrt{2\pi}\,(\sqrt{q}\,\rme^{\rmi(s+\theta)};q)_\infty}~,
\end{aligned}
\end{equation}
for any $n_1$ and $n_2$ with $n_1+n_2=n$. The slice consists of $n$ units of length $4\pi G_N$. We can therefore read \eqref{eq:edge modes} as a bipartition of these units, with $n_1$ on the left and $n_2$ on the right of the entangling surface. This is dual to a bipartition of the $n$ chords in the DSSYK model (Fig.~\ref{fig:factorization}(a)). Only $n$ is an observable of the slice, so a displacement of the entangling surface by $m$ units is a gauge transformation. This displacement acts on the two parts as
\begin{equation}\label{eq:displacement}
\begin{aligned}
    u_{\theta}(n_1,s)\quad&\longrightarrow\quad u_{\theta}(n_1+m,s)=\rme^{-\rmi ms}\,u_{\theta}(n_1,s)~,\\
    u_{-\theta}(n_2,s)\quad&\longrightarrow\quad u_{-\theta}(n_2-m,s)=\rme^{+\rmi ms}\,u_{-\theta}(n_2,s)~.
\end{aligned}
\end{equation}
The product of the two wavefunctions in \eqref{eq:edge modes} is neutral, and the integral adds the contributions of all the charges $s$. Moreover, only $n_1+n_2$ has to be non-negative, since $n_1$ and $n_2$ are the positions of the entangling surface relative to the two ends.

The displacement \eqref{eq:displacement} is a boost with rapidity $\lambda m$ of one part relative to the other. By the phase $\rme^{-\rmi ms}$ in \eqref{eq:displacement}, the first part has the boost charge $\varsigma=s/\lambda$. Edge modes are therefore the states
\begin{equation}\label{eq:dS edge modes}
    \ket{\theta,s}~:\qquad 2\theta=\text{length of the horizon}~,\qquad \frac{s}{4\pi G_N}=\text{boost charge}~.
\end{equation}
Since $m$ is an integer, this phase does not change if $s$ is shifted by $2\pi$. Hence $s$ is an angle, and the smallest boost has rapidity $4\pi G_N$. On shell, the two labels $\theta$ and $s$ are related. Indeed, at large $n$ the integral in \eqref{eq:edge modes} is dominated by its poles, which are at $s=\mp\theta-\frac{\rmi\lambda}{2}$, so that
\begin{equation}\label{eq:boost charge}
    \abs{\varsigma}\eqlambda\frac{\theta}{\lambda}=\frac{2\theta}{8\pi G_N}~.
\end{equation}
This is the value \eqref{eq:cut charges} of the boost charge $\mathsf{J}$ at the horizon, where $r_{\rm c}=1$ and $\mathsf{P}_\pm=0$. In contrast to $\theta$, however, the charge $s$ is not an observable of the complete slice. Namely, an operator $\hat w$ that commutes with all the observables of the two sides cannot depend on $s$,
\begin{equation}\label{eq:no edge}
\begin{aligned}
    \text{on }\mathcal{H}_0:&\qquad [\hat w,\hH]=0\quad\Longrightarrow\quad \hat w=\hat w(\hH)~,\\
    \text{on }\mathcal{H}_{\rm chord}:&\qquad \hat w\in\mathcal{A}_L'\cap\mathcal{A}_R'\quad\Longrightarrow\quad \hat w\propto\mathbb{1}~.
\end{aligned}
\end{equation}
The reason is that the spectrum of $\hH$ is non-degenerate, and that $\mathcal{A}_L$ and $\mathcal{A}_R$ are factors and commutants of each other. Edge modes thus belong to an extended Hilbert space, where the displacement \eqref{eq:displacement} acts on each part separately.

For a horizon with a length of order $G_N$, these edge modes become those of JT gravity. To see this, let $\theta=\lambda k$ and $s=\lambda\varsigma$, and take the limit $\lambda\to0$ at a fixed renormalized length $\ell_{\rm JT}\equiv\lambda n+2\log\lambda$. The q-Pochhammer symbols in \eqref{eq:edge modes} then become Gamma functions,
\begin{equation}\label{eq:JT edge}
\begin{aligned}
    \bra{n}\ket{\theta}&\propto\rme^{\ell_{\rm JT}/2}\int_{-\infty}^\infty\rmd\varsigma\,\rme^{-\rmi\varsigma\ell_{\rm JT}}\,\Gamma\qty(\tfrac12-\rmi\varsigma-\rmi k)\,\Gamma\qty(\tfrac12-\rmi\varsigma+\rmi k)\\
    &=4\pi K_{2\rmi k}\qty(2\rme^{-\ell_{\rm JT}/2})~,
\end{aligned}
\end{equation}
up to a factor that does not depend on $\ell_{\rm JT}$. One thus recovers the wavefunctions of JT gravity as an integral over the edge modes of SL$(2,\mathbb{R})$ \cite{Jafferis:2019wkd,Blommaert:2018iqz}.

\paragraph{Hilbert space of one part} The length of each part follows by expanding the denominator in \eqref{eq:edge modes},
\begin{equation}\label{eq:edge chords}
\begin{aligned}
    u_\theta(n,s)&=\frac{\rme^{-\rmi sn}}{\sqrt{2\pi}}\sum_{m=0}^\infty\rme^{\rmi sm}\,\mathsf{W}_\theta(m)~,\qquad \mathsf{W}_\theta(m)\equiv\frac{q^{m/2}\,\rme^{\rmi m\theta}}{(q;q)_m}~,\\
    \bra{n}\ket{\theta}&=\sqrt{\frac{(q;q)_n}{q^n}}\sum_{m_1+m_2=n}\mathsf{W}_\theta(m_1)\,\mathsf{W}_{-\theta}(m_2)~,
\end{aligned}
\end{equation}
with $m_1,m_2\geq0$ the lengths of the two parts in units of $4\pi G_N$. Let $\mathcal{H}_{\rm h}$ be the Hilbert space of the part of the slice between one of its ends and the horizon. Its states $\ket{\theta,m}$ are labeled by the length of the horizon and by the length of this part, $4\pi G_N\,m$. The edge states are their Fourier transform,
\begin{equation}\label{eq:edge basis}
\begin{aligned}
    \ket{\theta,s}&\equiv\frac{1}{\sqrt{2\pi}}\sum_{m\in\mathbb{Z}}\rme^{-\rmi sm}\ket{\theta,m}~,\qquad \bra{\theta,m}\ket{\theta',m'}=\delta(\theta-\theta')\,\delta_{mm'}~,\\
    \bra{\theta,s}\ket{\theta',s'}&=\delta(\theta-\theta')\,\delta(s-s')~,\qquad \hH_{\rm bulk}\ket{\theta,s}=E(\theta)\ket{\theta,s}~,
\end{aligned}
\end{equation}
and $u_\theta(n,s)$ is the overlap of $\ket{\theta,s}$ with the vector of components $\mathsf{W}_\theta(m)$, displaced by $n$ units of length. This vector vanishes for $m<0$. However, the Hilbert space $\mathcal{H}_{\rm h}$ contains all the values $m\in\mathbb{Z}$, because the entangling surface can be displaced by any number of units. For each horizon, the edge states thus form a representation of these displacements, with a positive inner product.

\paragraph{Quantum algebra of the corner charges} For fixed $\theta$, the action \eqref{eq:zero mode action} is the geometric action on a coadjoint orbit of SL$(2,\mathbb{R})$. Its quantization gives the principal series representation with Casimir $\frac14+\frac{\theta^2}{\lambda^2}$, on functions of a real variable $x$. In this representation, a boost at the horizon rescales $x$, and its eigenfunctions are $x^{-\frac12+\rmi\qty(\varsigma+\frac\theta\lambda)}$, up to a phase. However, the corner symmetry that acts on $\mathcal{H}_{\rm h}$ also has to preserve the discrete rapidities. It is therefore generated by the smallest boost $\hat K$ and by functions of the number $\hat m$, instead of by the algebra of SL$(2,\mathbb{R})$,
\begin{equation}\label{eq:corner generators}
\begin{aligned}
    \hat K\ket{\theta,s}&=\rme^{\rmi s}\ket{\theta,s}~,\qquad \hat K\ket{\theta,m}=\ket{\theta,m+1}~,\qquad \hat m\ket{\theta,m}=m\ket{\theta,m}~,\\
    \hat L_-&\equiv q^{-\hat m}\qty(1-q^{\frac12}\,\rme^{\rmi\theta}\hat K)~,\qquad \hat L_+\equiv q^{\hat m}\qty(q^{-\frac12}\,\rme^{-\rmi\theta}-\hat K^{-1})~.
\end{aligned}
\end{equation}
For any $\lambda$, these definitions imply
\begin{equation}\label{eq:corner quantum group}
    {~\begin{aligned}
    &\hat K\hat L_\pm=q^{\mp1}\hat L_\pm\hat K~,\qquad [\hat L_+,\hat L_-]=(q^{-1}-1)\qty(\hat K-\hat K^{-1})~,\\
    &q^{\frac12}\qty(\hat L_+\hat L_-+\hat K)+q^{-\frac12}\hat K^{-1}=2\cos\theta~,\qquad q=\rme^{-4\pi G_N}~,
    \end{aligned}~}
\end{equation}
the relations of the quantum algebra U$_q(\mathfrak{sl}_2)$ \cite{Kulish:1983md,Jimbo:1985zk,Klimyk:1997eb}. In the classical theory the corner symmetry is the group SL$(2,\mathbb{R})$, whose Lie algebra contains the generator $\varsigma=s/\lambda$ of boosts. In the quantum theory, in contrast, $s$ is an angle, and $\hat K=\rme^{\rmi\lambda\varsigma}$ takes the place of $\varsigma$. The commutator of $\hat L_+$ and $\hat L_-$ is then proportional to $\hat K-\hat K^{-1}$, instead of the generator itself as in a Lie algebra. The quantum corner symmetry is thus defined by the relations \eqref{eq:corner quantum group} and by their representations on the states $\ket{\theta,s}$. The classical corner symmetry follows in the limit $\lambda\to0$ at fixed $\varsigma$, with $\hat K\simeq1+\rmi\lambda\varsigma$ and $\hat L_\pm\simeq\pm\lambda\,\mathsf{P}_\pm$. The relations then become
\begin{equation}\label{eq:sl2 limit}
    [\rmi\varsigma,\mathsf{P}_\pm]=\pm\mathsf{P}_\pm~,\qquad [\mathsf{P}_+,\mathsf{P}_-]=-2\rmi\varsigma~.
\end{equation}
This is indeed the algebra \eqref{eq:cut charges} of the length of the entangling surface and its null derivatives, with $\varsigma=\mathsf{J}$.

The parameter $q=\rme^{\pi\rmi/\kappa}$ of the quantum algebra is that of a Chern-Simons theory of level $2\kappa$, because $A$ and $\bar A$ contribute equally to \eqref{eq:zero mode action}. This holds up to a shift of the level that is subleading in $G_N$. The second line of \eqref{eq:corner quantum group} is the Casimir, which is the trace of the holonomy along the horizon. The same relations are obeyed by the components of a holonomy in a frame at the entangling surface, in the minimal factorization of Chern-Simons theory of \cite{Mertens:2025ydx}. The difference is that the level is real for AdS$_3$ gravity and imaginary for dS$_3$ gravity. By \eqref{eq:chord from gravity}, the Casimir is proportional to $\hH_{\rm bulk}$, which corresponds to the Hamiltonian of the DSSYK model. The quantum algebra of the DSSYK model \cite{Berkooz:2018jqr,Berkooz:2022mfk,Blommaert:2023opb,Belaey:2025ijg,vanderHeijden:2025zkr} is thus the algebra of the corner charges of the cosmological horizon.\footnote{See \cite{Dupuis:2020ndx} for another derivation of the quantum algebra of three-dimensional gravity from its boundary symmetries.}

\paragraph{Singlets} Consider the state in which the two parts have the same $\theta$ and the same charge $s$, integrated over $s$. For each $\theta$, it is the only state that obeys
\begin{equation}\label{eq:singlets}
    \qty(\hat{\mathsf{O}}\otimes\mathbb{1}-\mathbb{1}\otimes\hat{\mathsf{O}}^{\,\rm t})\int_{-\pi}^\pi\rmd s\,\ket{\theta,s}\otimes\ket{\theta,s}=0~.
\end{equation}
for every operator $\hat{\mathsf{O}}$ generated by \eqref{eq:corner generators}. Here $\hat{\mathsf{O}}^{\,\rm t}$ is the transpose of $\hat{\mathsf{O}}$ in the basis $\ket{\theta,s}$. In the DSSYK model, these singlets exist because the charge $s$ labels a basis of a representation of its quantum algebra \cite{Belaey:2025ijg}. The states of the complete slice are thus the singlets of the corner symmetry, as in the fusion of phase spaces of \cite{Donnelly:2016auv}, and only the Casimir acts on them. For this reason chord states do not contain edge modes.

\paragraph{State at the ends of the slice} The horizon carries a complete representation of the corner symmetry, but the ends of the slice do not. By \eqref{eq:edge chords}, the state at an end of the slice satisfies
\begin{equation}\label{eq:parabolic observer}
    \hat L_-\mathsf{W}_\theta=\mathsf{W}_\theta~.
\end{equation}
This is the difference between a holographic boundary, where the wavefunctions satisfy a constraint of this form, and an entangling surface, where they do not \cite{Blommaert:2018iqz}. In terms of $x=q^m$, the amplitude $\mathsf{W}_\theta(m)$ is proportional to $x^{\frac12-\rmi\frac\theta\lambda}\,(qx;q)_\infty$, and \eqref{eq:parabolic observer} becomes
\begin{equation}\label{eq:q parabolic}
    \frac1x\qty(1-\rme^{\lambda x\partial_x})(qx;q)_\infty=(qx;q)_\infty\qquad\underset{\lambda\to0,~x\to\lambda x}{\longrightarrow}\qquad-\partial_x\,\rme^{-x}=\rme^{-x}~.
\end{equation}
The state at the end of the slice is thus an eigenvector of a parabolic generator, as at an asymptotic boundary in JT gravity and in AdS$_3$ gravity \cite{Blommaert:2018oro,Blommaert:2018iqz,Mertens:2022ujr}. Boosts also have a second orbit, with $x<0$, where this eigenvector grows without bound and has no overlap with the states $\ket{\theta,s}$. The restriction to positive group elements in \cite{Mertens:2022ujr} is therefore not an additional assumption. For the Schwarzschild black hole, this restriction follows from the causality of the QRFs \cite{Varrin:2026yfb}. Finally, the overlap of the state at the end of the slice with the eigenfunctions of boosts is
\begin{equation}\label{eq:q mellin}
\begin{aligned}
    \sqrt{2\pi}\,u_\theta(0,s)&=\frac{1}{(q;q)_\infty}\sum_{x=q^m}x^{\frac12-\rmi\qty(\varsigma+\frac\theta\lambda)}\,(qx;q)_\infty~,\qquad \varsigma=\frac s\lambda~,\\
    \Gamma\qty(\tfrac12-\rmi\varsigma-\rmi\tfrac\theta\lambda)&=\int_0^\infty\frac{\rmd x}{x}\,x^{\frac12-\rmi\qty(\varsigma+\frac\theta\lambda)}\,\rme^{-x}~,
\end{aligned}
\end{equation}
where the first line is \eqref{eq:edge chords}. The second line is the limit of the first one for $\lambda\to0$, up to normalization, and it is one of the two factors in \eqref{eq:JT edge}. In contrast to the horizon, each end of the slice thus selects a single state of the representation, and does not have edge modes.

\subsection{Density of edge modes}\label{ssec:map}
\paragraph{Trace over one part} There are infinitely many states in $\mathcal{H}_{\rm h}$ with a given $\theta$. For this reason, a trace on the functions of $\hH_{\rm bulk}$, which are the functions of the length of the horizon, is only determined up to a weight $w(\theta)\geq0$,
\begin{equation}\label{eq:weight}
    \Tr_{\mathcal{H}_{\rm h}}F(\hH_{\rm bulk})=\int_0^\pi\rmd\theta\,w(\theta)\,F(E(\theta))~,\qquad \Tr_{\mathcal{H}_{\rm h}}\int_{-\pi}^{\pi}\rmd s\,\ket{\theta,s}\bra{\theta,s}=w(\theta)~.
\end{equation}
This weight is the regularized number of edge modes at fixed $\theta$. We now derive $w(\theta)$ from the states of the complete slice and from matter that crosses it.

\paragraph{Norm of the states} The norm of the states $\ket{\theta}$ of the complete slice follows from the behavior of the wavefunctions \eqref{eq:edge modes} at large $n$. The two poles that lead to \eqref{eq:boost charge} then dominate the integral over $s$,
\begin{equation}\label{eq:amplitude C}
\begin{aligned}
    \bra{n}\ket{\theta}&\underset{n\to\infty}{\simeq}\mathcal{C}(\theta)\,\rme^{\rmi n\theta}+\mathcal{C}(-\theta)\,\rme^{-\rmi n\theta}~,\\
    \mathcal{C}(\theta)&=\frac{1}{\sqrt{(q;q)_\infty}\,(\rme^{-2\rmi\theta};q)_\infty}~.
\end{aligned}
\end{equation}
At each pole the edge mode of one part is on shell, and $\mathcal{C}(\theta)$ is, up to a constant, the wavefunction of the other part. Therefore
\begin{equation}\label{eq:slice norm}
\begin{aligned}
    \bra{\theta}\ket{\theta'}&=\sum_{n=0}^\infty\bra{\theta}\ket{n}\bra{n}\ket{\theta'}=2\pi\abs{\mathcal{C}(\theta)}^2\,\delta(\theta-\theta')~,\\
    \mathbb{1}&=\int_0^\pi\rmd\theta\,\frac{\ket{\theta}\bra{\theta}}{2\pi\abs{\mathcal{C}(\theta)}^2}~,\qquad \frac{1}{2\pi\abs{\mathcal{C}(\theta)}^2}=\frac{1}{2\pi}\,(q,\rme^{\pm2\rmi\theta};q)_\infty=\mu(\theta)~.
\end{aligned}
\end{equation}
However, this norm is a property of the complete slice, and does not determine $w(\theta)$ by itself.

\paragraph{Particle that crosses the slice} To determine $w(\theta)$, we add matter to the slice. Consider a field with squared mass $\Delta(2-\Delta)$. Its propagator between two points at infinity is a sum of the powers $-\Delta$ and $\Delta-2$ of $X_1\cdot X_2$. By \eqref{eq:length}, the first power is
\begin{equation}\label{eq:particle amplitude}
    (X_1\cdot X_2)^{-\Delta}\propto(\sin\theta)^{-2\Delta}\,\rme^{-\Delta\ell}~.
\end{equation}
The first factor in \eqref{eq:particle amplitude} only depends on the horizon, so we include it in the operators $\hmO_\Delta$ that emit and absorb the particle at the ends of the slice. A particle that crosses the slice then has the amplitude $\rme^{-\Delta\hat\ell}=q^{\Delta\hn}$ of a matter chord in \eqref{eq:one particle HH state}.

\paragraph{Density of edge modes from matter} Consider now a particle that is emitted and absorbed at the same end of the slice. Its worldline divides the geometry into two regions (Fig.~\ref{fig:factorization}(c)). When a function $F(\hH_{\rm bulk})$ acts between the emission and the absorption, it prepares the state of one of the regions. For $F=1$ the particle is absorbed as soon as it is emitted, and its amplitude relative to the state without the particle is one. Since the amplitude $q^{\Delta n}$ of \eqref{eq:particle amplitude} is smaller than one for $n>0$, the state of the region is then the shortest slice $\ket{\Omega}$. For a general function $F$, the state of the region is therefore $F(\hH_{\rm bulk})\ket{\Omega}$. The worldline then contributes the amplitude $q^{\Delta\hn}$. As a function of the horizon of the other region, the result is
\begin{equation}\label{eq:matter channel}
\begin{aligned}
    \qty(\hmO_\Delta F(\hH_{\rm bulk})\hmO_\Delta)(\theta)&=\bra{\theta}q^{\Delta\hn}F(\hH_{\rm bulk})\ket{\Omega}\\
    &=\int_0^\pi\rmd\theta'\,\mu(\theta')\,\bra{\theta}q^{\Delta\hn}\ket{\theta'}\,F(E(\theta'))~,
\end{aligned}
\end{equation}
once it is projected on the functions of $\hH_{\rm bulk}$. Since the particle can start at any point of the Euclidean circle around the horizon, the trace over one part must be cyclic,
\begin{equation}\label{eq:cyclicity}
\begin{aligned}
    0&=\Tr_{\mathcal{H}_{\rm h}}\qty[G(\hH_{\rm bulk})\,\hmO_\Delta F(\hH_{\rm bulk})\hmO_\Delta]-\Tr_{\mathcal{H}_{\rm h}}\qty[F(\hH_{\rm bulk})\,\hmO_\Delta G(\hH_{\rm bulk})\hmO_\Delta]\\
    &=\int_0^\pi\rmd\theta\int_0^\pi\rmd\theta'\,G(E(\theta))\,F(E(\theta'))\,\bra{\theta}q^{\Delta\hn}\ket{\theta'}\,\qty[w(\theta)\mu(\theta')-w(\theta')\mu(\theta)]~,
\end{aligned}
\end{equation}
for all $F$ and $G$. The kernel $\bra{\theta}q^{\Delta\hn}\ket{\theta'}$ in this condition is symmetric, and strictly positive for finite $\Delta$. With the normalization $\Tr_{\mathcal{H}_{\rm h}}\mathbb{1}=1$, the condition therefore has a single solution,
\begin{equation}\label{eq:cyclic weight}
    w(\theta)\,\mu(\theta')=w(\theta')\,\mu(\theta)\qquad\Longrightarrow\qquad w(\theta)=\mu(\theta)=\frac{1}{2\pi\abs{\mathcal{C}(\theta)}^2}~.
\end{equation}
The kernel would also be symmetric with any other function of the length of the slice in place of $q^{\Delta\hn}$. The weight therefore does not depend on the amplitude of the particle. This single solution is the bulk version of the uniqueness of the trace on the factor $\mathcal{A}_L$. The trace is also unique for the algebras of JT gravity with matter \cite{Penington:2023dql,Kolchmeyer:2023gwa}. Without matter, in contrast, the trace would be cyclic for any weight.

By \eqref{eq:slice norm}, $\mu(\theta)$ is the probability density of $\theta$ in the state $\ket{\Omega}$ of the shortest slice. The trace over the edge modes on one side of the cosmological horizon is therefore
\begin{equation}\label{eq:main trace}
    {~\begin{aligned}
    \Tr_{\mathcal{H}_{\rm h}}F(\hH_{\rm bulk})&=\int_0^\pi\rmd\theta\,\mu(\theta)\,F(E(\theta))\\
    &=\bra{\Omega}F(\hH)\ket{\Omega}=\Tr F(\hH)~,
    \end{aligned}~}
\end{equation}
when $\lambda=4\pi G_N$. Equation \eqref{eq:main trace} then has the same form as the type II$_1$ trace \eqref{eq:algebra trace} of the DSSYK model. The first line is the result in dS$_3$ gravity, and the second line is its correspondence with the DSSYK model. In the first line, $\hH_{\rm bulk}$ acts on the edge modes of one side of the horizon. In the second line, $\hH$ is instead the Hamiltonian of the DSSYK model. This derivation does not use the partition function or the density of states of the DSSYK model. It relies instead on two properties of dS$_3$ gravity. The first property is the gauge invariance \eqref{eq:gauge images}, or equivalently the positive masses at the podes in the phase space, which make $\ell$ a non-negative and discrete length. The second one is that the Hamiltonian and matter amplitudes only depend on the lengths of the horizon and of the slice, which contain zero modes alone. The fluctuations of the edge field along the horizon then only contribute a constant factor, as we show below. In contrast, the state $\ket{\Omega}$ in \eqref{eq:matter channel} is not an independent input. With another state $F_0(\hH_{\rm bulk})\ket{\Omega}$ in its place, the density of edge modes would be $F_0(E(\theta))\,\mu(\theta)$. However, a particle that is absorbed as soon as it is emitted would then have an amplitude that is different from one. Finally, the order of the operators in \eqref{eq:quantum disc} only affects the density of edge modes at subleading orders in $G_N$. At leading order, the density of edge modes is thus determined by dS$_3$ gravity with matter, up to its normalization.

The condition \eqref{eq:cyclic weight} then determines the ratio between the numbers of edge modes for two lengths of the horizon, $w(\theta)/w(\theta')=\mu(\theta)/\mu(\theta')$, although both numbers are infinite. In contrast, the normalization of the trace is a convention. With our convention, the fraction of edge modes between $\theta$ and $\theta+\rmd\theta$ is $\mu(\theta)\,\rmd\theta$. This fraction is the notion of dimension in an algebra of type II$_1$, where the trace of a projector takes all the values between zero and one \cite{Sorce:2023fdx}. The entropies that we compute with this trace are thus relative to the state of maximal entropy, which has $S=0$.

\paragraph{Gluing of the two parts} The weight $w(\theta)$ also determines how the two parts are glued. The state $\ket{\theta}$ is neutral under the corner symmetry, so in $\mathcal{H}_{\rm h}\otimes\mathcal{H}_{\rm h}$ it is
\begin{equation}\label{eq:glued state}
    \ket{\theta}\;\longmapsto\;\gamma(\theta)\int_{-\pi}^\pi\rmd s\,\ket{\theta,s}\otimes\ket{\theta,s}~,
\end{equation}
with a coefficient $\gamma(\theta)>0$. The norm of this state follows from \eqref{eq:weight}, and must be the one in \eqref{eq:slice norm},
\begin{equation}\label{eq:gluing weight}
    \gamma(\theta)^2\,w(\theta)=\frac{1}{\mu(\theta)}\qquad\Longrightarrow\qquad \gamma(\theta)=\frac{1}{\mu(\theta)}=\frac{1}{w(\theta)}~.
\end{equation}
This is the rule that glues the wavefunctions of a group with representations $R$ \cite{Donnelly:2016auv,Jafferis:2019wkd},
\begin{equation}\label{eq:group gluing}
\begin{aligned}
    \bra{g}\ket{R,i,s}&=\sqrt{\dim R}\;R_{is}(g)~,\\
    R_{ij}(g_1g_2)&=\frac{1}{\dim R}\sum_s\bra{g_1}\ket{R,i,s}\bra{g_2}\ket{R,s,j}~,
\end{aligned}
\end{equation}
with $\mu(\theta)$ in the place of $\dim R$. For a group this rule is a property of the representations \cite{Knapp:2002,Donnelly:2014gva}, whereas here it is a consequence of the cyclicity with matter operators. By \eqref{eq:slice norm}, the density of edge modes is moreover the inverse of the probability density of the glued wavefunction at large length. The Plancherel measure of a semisimple group has the same property \cite{HarishChandra:1958a,HarishChandra:1958b,Helgason:2000}. The density $\mu(\theta)$ is thus the analogue of this measure for the corner symmetry.

\paragraph{Closing of the hole} For black holes, the density of edge modes is derived in a different way. For example, in JT gravity the states of a two-sided black hole without matter are functions of the length of the geodesic between the two boundaries \cite{Mertens:2022irh}. This length cannot be divided into a variable of the left side and one of the right side \cite{Harlow:2018tqv}. However, the states can be embedded in two copies of a larger Hilbert space, where the horizon carries the states of a representation of SL$(2,\mathbb{R})$ \cite{Lin:2018xkj,Blommaert:2018iqz,Jafferis:2019wkd}. For a state with energy $k^2$, in units of the coupling of the boundary theory, the factorization map is \cite{Jafferis:2019wkd}
\begin{equation}\label{eq:JT map}
    \ket{k}\;\longmapsto\;\frac{1}{\rho(k)}\int_{-\infty}^\infty\rmd\varsigma\,\ket{k,\varsigma}\otimes\ket{k,\varsigma}~,\qquad \rho(k)\propto k\sinh(2\pi k)~,
\end{equation}
where $\varsigma$ is the boost charge of these edge modes.\footnote{The reparametrizations of the asymptotic boundary of JT gravity are also called edge modes \cite{Joung:2023doq,Liu:2025cjl}. In this paper, the term only refers to degrees of freedom at the horizon.} The density of edge modes $\rho(k)$ follows from the partition function of the black hole at the inverse temperature $\beta$ \cite{Jafferis:2019wkd,Mertens:2022ujr,Kitaev:2018wpr}. This partition function is a path integral over Euclidean geometries with the topology of a disk, whose center is the horizon. All the slices of constant Euclidean time meet at this point. To write the path integral as a trace over the states of one side, one removes a small disk around the horizon (Fig.~\ref{fig:factorization}(b)). Edge modes are then the degrees of freedom at the boundary of this hole. However, the geometry of the black hole does not have a hole. One therefore requires the trace over one side to be equal to the path integral $Z_{\rm disk}(\beta)$ without the hole,
\begin{equation}\label{eq:JT shrinkable}
    \int_0^\infty\rmd k\,\rho(k)\,\rme^{-\beta k^2}=Z_{\rm disk}(\beta)~.
\end{equation}
This requirement is known as the shrinkable boundary condition \cite{Donnelly:2018ppr,Mertens:2022ujr}. It determines $\rho(k)$, which is therefore also the density of states of the black hole, with $\log\rho(k)\simeq2\pi k$ its Bekenstein-Hawking entropy. The same condition is imposed in AdS$_3$ gravity \cite{Mertens:2022ujr}. In both cases, the hole is thus closed by a disk, with a smooth horizon at its center.

For the cosmological horizon, in contrast, we do not impose a condition of this type. It is instead a consequence of the cyclicity of the trace. To see this, note that the wavefunctions \eqref{eq:edge modes} at $n=0$ obey $\int_{-\pi}^\pi\rmd s\,u_\theta(m,s)\,u_{-\theta}(-m,s)=1$ for every position $m$ of the entangling surface, that is, $\bra{\Omega}\ket{\theta}=1$. With the weight \eqref{eq:cyclic weight}, it follows that
\begin{equation}\label{eq:shrinkable}
    \Tr_{\mathcal{H}_{\rm h}}\rme^{-\beta\hH_{\rm bulk}}=\int_0^\pi\rmd\theta\,\mu(\theta)\,\rme^{-\beta E(\theta)}=\bra{\Omega}\rme^{-\beta\hH}\ket{\Omega}=Z(\beta)~.
\end{equation}
The hole at the cosmological horizon is thus closed by the state $\ket{\Omega}$ of the shortest slice, instead of a disk. We write the path integral for $Z(\beta)$ explicitly in Sec.~\ref{ssec:framing}, and show that the horizon is not smooth.\footnote{The trace can also be written as the regularized trace of \cite{Belaey:2025ijg}, which is analogous to the trace of \cite{Kitaev:2018wpr} for JT gravity.}

\paragraph{Fluctuations along the horizon} So far we have only counted the zero modes of the edge field. The other generators of \eqref{eq:corner algebra} create a tower of descendants $\ket{\theta,s;\mathsf{N}}$ for each edge state \cite{Wong:2017pdm}. These descendants are present in the edge theory of \cite{Anninos:2021ihe} for dS$_3$ gravity. Similarly, in the quantization of a causal diamond in three dimensions, the modes along its boundary lead to an infinite number of states \cite{Ageev:2026ncq}. However, the Hamiltonian and matter operators act in the same way on all the descendants of an edge state. Indeed, the Hamiltonian is a function of $\theta$, which labels the representations of \eqref{eq:corner algebra}. The matter amplitude $q^{\Delta\hn}$ in \eqref{eq:matter channel} only depends on the length of the slice, which contains zero modes alone. Moreover, a representation of \eqref{eq:corner algebra} generically does not have null states, so the number of descendants below a given excitation level is the same for each $\theta$. With a cutoff on this level, the number $N_{\rm d}$ of descendants is thus finite, and the trace becomes
\begin{equation}\label{eq:descendants}
    \Tr_{\mathcal{H}_{\rm h}}F(\hH_{\rm bulk})=N_{\rm d}\int_0^\pi\rmd\theta\,w(\theta)\,F(E(\theta))~.
\end{equation}
The ratios \eqref{eq:cyclic weight} between the numbers of edge modes do not depend on $N_{\rm d}$. The fluctuations therefore add the same constant $\log N_{\rm d}$ to all the edge-mode entropies. This constant diverges when the cutoff is removed. However, closing the hole in the path integral as in \eqref{eq:shrinkable} requires $N_{\rm d}=1$. This excludes descendants, as in AdS$_3$ gravity \cite{Mertens:2022ujr}. The DSSYK model agrees with this conclusion, because the wavefunctions \eqref{eq:edge modes} contain an integral over $s$ alone. The same holds for the two-dimensional theories that we discuss in Sec.~\ref{sec:edge}. Sine dilaton gravity does not contain the circle $\phi$ along which edge modes could fluctuate. Complex Liouville string contains two Liouville fields, and the Virasoro constraints remove the descendants of one of them, so only its zero modes are physical \cite{Blommaert:2025eps}. The trace of the DSSYK model thus only counts the zero modes of the edge field.

\paragraph{Entanglement entropy} With the weight \eqref{eq:gluing weight}, the map
\begin{equation}\label{eq:bulk map}
\begin{aligned}
    \hat{\mathcal{F}}_{\rm h}&:~\mathcal{H}_0\rightarrow\mathcal{H}_{\rm h}\otimes\mathcal{H}_{\rm h}~,\\
    \hat{\mathcal{F}}_{\rm h}\ket{\theta}&=\frac{1}{\mu(\theta)}\int_{-\pi}^{\pi}\rmd s\,\ket{\theta,s}\otimes\ket{\theta,s}~,
\end{aligned}
\end{equation}
preserves the inner product, in the sense of the regularized trace \eqref{eq:weight}. Its image consists of neutral states. Since $\ket{\Omega}=\int_0^\pi\rmd\theta\,\mu(\theta)\ket{\theta}$ by \eqref{eq:slice norm}, a state without matter is mapped to
\begin{equation}\label{eq:bulk choi}
    \hat{\mathcal{F}}_{\rm h}\,f_e(\hH_{\rm bulk})\ket{\Omega}=\qty(f_e(\hH_{\rm bulk})\otimes\mathbb{1})\int_0^\pi\rmd\theta\int_{-\pi}^{\pi}\rmd s\,\ket{\theta,s}\otimes\ket{\theta,s}~.
\end{equation}
In this state, each edge mode $\ket{\theta,s}$ of one part is paired with the same edge mode of the other part, with an amplitude $f_e(E(\theta))$ that only depends on the length of the horizon. The density matrix of one part is $\hrho_{\rm h}=f_e(\hH_{\rm bulk})^2$, as an operator on $\mathcal{H}_{\rm h}$, with moments
\begin{equation}\label{eq:bulk renyi}
    \Tr_{\mathcal{H}_{\rm h}}\hrho_{\rm h}^{\,\alpha}=\int_0^\pi\rmd\theta\,\mu(\theta)\,f_e(E(\theta))^{2\alpha}=\bra{\Omega}f_e(\hH)^{2\alpha}\ket{\Omega}~.
\end{equation}
By \eqref{eq:algebra Renyi entropy}, the moments on the right-hand side of \eqref{eq:bulk renyi} determine the algebraic R\'enyi entropies $S_\alpha$ of the states without matter. These are thus R\'enyi entropies of the entanglement between the two sides of the horizon. In particular, for $\alpha\to1$ one obtains the algebraic entropy \eqref{eq:entropy probability dist},
\begin{equation}\label{eq:bulk entropy}
    S=-\int_0^\pi\rmd\theta\,p(\theta)\log p(\theta)+\int_0^\pi\rmd\theta\,p(\theta)\log\mu(\theta)~,
\end{equation}
where $p(\theta)$ is now the probability distribution of $\theta$, half of the length of the horizon. The first term is the Shannon entropy of this distribution. It is classical, because the length of the horizon is an observable of both parts. The second term is the entanglement entropy of edge modes, which are maximally entangled at fixed $\theta$. These are the first two terms of the entropy \eqref{eq:intro gauge} in gauge theories \cite{Donnelly:2014gva,Donnelly:2016auv}, with $\log\mu(\theta)$ as the area operator of \cite{Faulkner:2013ana}. The third term of \eqref{eq:intro gauge} is absent, because dS$_3$ gravity without matter has no local degrees of freedom. Without matter, the algebraic entropy thus only depends on the distribution of $\theta$ and on the density of edge modes.

\section{Edge-mode entropy}\label{sec:horizon entropy}
For a horizon of given length, the edge-mode entropy is the logarithm of the density of edge modes. In this section we compare it with the GH entropy. We first show that the minimal length of the slice is the origin of their difference (Sec.~\ref{ssec:framing}). We then show that a slice with a smooth horizon cannot be divided into two subsystems (Sec.~\ref{ssec:closing}). Next, we include matter. If a particle separates two horizons, the slice can be divided at either of them, and the edge-mode entropies of the two bipartitions determine the algebraic entropy at leading order in $G_N$ (Secs.~\ref{ssec:matter cuts} and \ref{ssec:semiclassical matter}). If particles instead cross the horizon, the edge fields determine their high-energy scattering phase (Sec.~\ref{ssec:scattering}). This phase, in turn, determines the initial growth of the OTOCs of operators that are dressed to an observer in a static patch, which is known as anti-scrambling (Sec.~\ref{ssec:anti scrambling}). Finally, we describe the edge fields as QRFs (Sec.~\ref{ssec:relational}). We compare our derivation with previous works in App.~\ref{app:proposals}.

\subsection{Area term and minimal length}\label{ssec:framing}
The modular transformation of the theta function in \eqref{eq:norm theta} gives the density of edge modes as a sum \cite{Blommaert:2024whf},
\begin{equation}\label{eq:mu modular}
\begin{aligned}
    \mu(\theta)&=\sqrt{\frac{8}{\pi\lambda}}\,\rme^{\frac{\lambda}{8}-\frac{\pi^2}{2\lambda}}\sum_{j\in\mathbb{Z}}\sin\theta_j\,\sinh\frac{2\pi\theta_j}{\lambda}\,\rme^{-\frac{2\theta_j^2}{\lambda}}~,\\
    \theta_j&\equiv\theta+2\pi j~.
\end{aligned}
\end{equation}
For $\lambda\to0$ at fixed $0<\theta<\pi$ the term with $j=0$ dominates. With $\lambda=4\pi G_N$, and with the GH entropy $S_{\rm GH}(\theta)$ \cite{Gibbons:1977mu} of a horizon of length $2\theta$, this term gives
\begin{equation}\label{eq:log mu dS}
    {~\begin{aligned}
    \log\mu(\theta)&\eqlambda S_{\rm GH}(\theta)-\frac{\theta^2}{2\pi G_N}-\frac{\pi}{8G_N}=-\frac{(2\theta-\pi)^2}{8\pi G_N}~,\\
    S_{\rm GH}(\theta)&\equiv\frac{2\theta}{4G_N}~.
    \end{aligned}~}
\end{equation}
The first term $S_{\rm GH}(\theta)$ is the area term. It is the boost charge \eqref{eq:boost charge} times the angle $2\pi$ around a smooth horizon. For $\theta\to\pi$, without masses at the podes, the area term is also the leading term in the logarithm of the three-sphere partition function of dS$_3$ gravity \cite{Anninos:2020hfj}. However, the second term $-\frac{\theta^2}{2\pi G_N}$ in \eqref{eq:log mu dS} is of the same order as the area term. We now show that it is due to the minimal length of the slice.

\paragraph{Shortest slice} By \eqref{eq:slice norm}, $\mu(\theta)$ is the probability density of $\theta$ in the state $\ket{\Omega}$, with $\ell=0$. At leading order, the wavefunction of this state is $\exp[-\frac{\rmi}{\lambda}\int\rmd\theta\,\eta(\theta)]$, where $\eta(\theta)$ is the rapidity for which the length \eqref{eq:length} vanishes. This rapidity is imaginary, and
\begin{equation}\label{eq:first law dS}
\begin{aligned}
    \cosh\frac\eta2=\sin\theta\qquad&\Longrightarrow\qquad\eta=\pm\rmi\,(\pi-2\theta)~,\\
    \partial_\theta\log\mu(\theta)&\eqlambda\frac{2\,(\pi-2\theta)}{\lambda}=\frac{2\pi-4\theta}{4\pi G_N}~,
\end{aligned}
\end{equation}
which is \eqref{eq:log mu dS}. An imaginary rapidity is an angle in the Euclidean geometry around the horizon. In this geometry, the two ends of a slice with $\eta=0$ are at opposite sides of the horizon. Ends separated by an angle $t_{\rm E}$ in the Euclidean time thus have $\eta=\pm\rmi(\pi-t_{\rm E})$ and
\begin{equation}\label{eq:euclidean length}
    \rme^{-\ell}=\frac{\sin^2\theta}{\sin^2(t_{\rm E}/2)}~.
\end{equation}
This length decreases when the ends approach each other, and vanishes for $t_{\rm E}=2\theta$. Slices with closer ends would have a negative length, so they do not exist in the quantum theory. The probability density thus describes slices that start at $t_{\rm E}=2\theta$, with $\ket{\Omega}$, and end at $t_{\rm E}=2\pi-2\theta$, with $\bra{\Omega}$. They only cover the angle $2\pi-4\theta$ in \eqref{eq:first law dS}, so each of the two shortest slices removes an angle $2\theta$ from the circle around the horizon (Fig.~\ref{fig:intro entropy}(a)). The angle $4\theta$ that is removed depends on the function of $\theta$ in the definition \eqref{eq:length} of the length. In Sec.~\ref{ssec:closing} we show that this function is determined by the existence of two parts. For the thermal state of the Hamiltonian \eqref{eq:chord from gravity}, the remaining angle is $2\beta J\sin\theta$ at the saddle point of $Z(\beta)$, and
\begin{equation}\label{eq:smoothness}
    2\beta J\sin\theta+4\theta=2\pi~.
\end{equation}
In the DSSYK model, the angle $4\theta$ is known as the fake part of the thermal circle \cite{Lin:2023trc}. In dS$_3$ gravity, it is the part of the circle around the horizon where the slices would have a negative length, by \eqref{eq:euclidean length}.

\paragraph{Path integral over slices} The density of edge modes can also be read from a path integral. By \eqref{eq:shrinkable}, the trace of $\rme^{-\beta\hH_{\rm bulk}}$ over edge modes is the amplitude $\bra{\Omega}\rme^{-\beta\hH_{\rm bulk}}\ket{\Omega}$ between two slices with $\ell=0$. For small $G_N$, this amplitude is an integral over paths in the phase space \eqref{eq:disc}. As coordinates, we use the length $\ell$ and the phase $\xi$ of $z=\sqrt{1-\rme^{-\ell}}\,\rme^{\rmi\xi}$. These coordinates are conjugate to each other, with $\boldsymbol{\Omega}=\frac1\lambda\,\delta\xi\wedge\delta\ell$, so that
\begin{equation}\label{eq:path integral}
\begin{aligned}
    Z(\beta)&\simeq\int_{\ell(0)=\ell(\beta)=0}\mathcal{D}\ell\,\mathcal{D}\xi\;\rme^{\mathcal{I}}~,\qquad \cos\theta=\sqrt{1-\rme^{-\ell}}\,\cos\xi~,\\
    \mathcal{I}&\equiv\frac{1}{4\pi G_N}\int_0^\beta\rmd\tau\,\qty(\rmi\,\xi\,\partial_\tau\ell+2J\cos\theta)~.
\end{aligned}
\end{equation}
The first term of $\mathcal{I}$ comes from the symplectic form of the slice, and the second one from the Hamiltonian \eqref{eq:chord from gravity}. For dS$_3$ gravity, this action was derived in \cite{Marini:2026zjk} from the Einstein-Hilbert action, with boundary conditions at past and future infinity. For sine dilaton gravity, the same path integral was found in \cite{Blommaert:2024ymv,Blommaert:2024whf}.

At the saddle point of \eqref{eq:path integral} the Hamiltonian is conserved, so $\theta$ is constant. For $0<\theta<\frac\pi2$ this requires $\cos\xi\geq1$, so $\xi$ is imaginary. The length grows from zero to its value at $\eta=0$, where $\rme^{-\ell}=\sin^2\theta$, and then decreases to zero again. The first term of $\mathcal{I}$ is therefore \cite{Blommaert:2024ymv,Marini:2026zjk}
\begin{equation}\label{eq:path integral saddle}
\begin{aligned}
    \frac{\rmi}{4\pi G_N}\int_0^\beta\rmd\tau\;\xi\,\partial_\tau\ell&=-\frac{1}{2\pi G_N}\int_0^{-2\log\sin\theta}\rmd\ell\;{\rm arccosh}\,\frac{\cos\theta}{\sqrt{1-\rme^{-\ell}}}\\
    &=-\frac{(2\theta-\pi)^2}{8\pi G_N}~.
\end{aligned}
\end{equation}
This term is thus $\log\mu(\theta)$ in \eqref{eq:log mu dS}. The same value follows for $\theta>\frac\pi2$, where $\beta<0$. The second term of $\mathcal{I}$ is $-\beta E(\theta)$, and $\mathcal{I}$ is stationary in $\theta$ if \eqref{eq:smoothness} holds. The edge-mode entropy therefore comes from the symplectic form alone, and does not depend on the Hamiltonian.

The path integral also contains the corrections to this result. The images $\theta'=\pm\theta+2\pi j$ of $\theta$ under \eqref{eq:gauge images}, with $j\in\mathbb{Z}$, are saddle points with the same energy. The fluctuations around each of these saddle points contribute a factor $\sin\theta'$ \cite{Blommaert:2024whf}. The sum of the terms $\sin\theta'\,\rme^{-(2\theta'-\pi)^2/(2\lambda)}$ is \eqref{eq:mu modular}, up to a constant factor. The saddle points and their one-loop factors thus add up to the exact density of edge modes.

At leading order, the minimal length only enters in \eqref{eq:path integral} through the condition $\ell=0$ at the two ends. For a smooth horizon, the ends of the slice coincide, and one has $\ell\to-\infty$ instead, as discussed for sine dilaton gravity in \cite{Blommaert:2024whf}. The edge-mode entropy \eqref{eq:log mu dS} and the GH entropy thus differ in the condition on the length at the ends of the path integral.

\paragraph{GH entropy} The area term alone follows from the same variables if one quantizes a length without a lower bound. This is the case if the ends of the geodesic are on circles with a fixed circumference. The length of the slice is then, up to a constant,
\begin{equation}\label{eq:continuous}
\begin{aligned}
    &\rme^{-\ell'}\equiv\frac{\theta^2}{\cosh^2(\eta/2)}~,\qquad \hat\theta^2=-\lambda^2\partial_{\ell'}^2+\rme^{-\hat\ell'}~,\qquad -\infty<\ell'<\infty~,\\
    &\text{density of }\theta~:\qquad\theta\,\sinh\frac{2\pi\theta}{\lambda}\simeq\rme^{S_{\rm GH}(\theta)}~,\qquad 0<\theta<\infty~.
\end{aligned}
\end{equation}
The equation for $\hat\theta^2$ follows from \eqref{eq:slice symplectic}, and the second line is the density of edge modes \eqref{eq:JT map} of JT gravity with $k=\theta/\lambda$. In the limit $\ell'\to-\infty$ the ends of the slice coincide, and the angle around the horizon is $2\pi$ for every $\theta$. However, $\ell'$ is not invariant under the shift of $\theta$ in \eqref{eq:gauge images}. The motion that it generates in the phase space passes through $\theta=\pi$, where the masses at the podes vanish, and continues to negative masses. The spectrum of $\hat\theta$ therefore includes the values $\theta>\pi$, for which the horizon is longer than that of empty dS$_3$ space, and the trace of the identity is infinite. In the Chern-Simons formulation, this quantization thus counts equivalent values of $\theta$ as different states. In the metric formulation, in contrast, the values $\theta>\pi$ can be removed with a projector after the quantization, as in the algebra of a static patch of \cite{Chandrasekaran:2022cip}. The trace of the identity is then finite, and the entropy of each horizon is the GH entropy.

The edge-mode entropy and the GH entropy thus correspond to two orders of the same operations, the quantization and the restriction to positive masses. In \eqref{eq:log mu dS} equivalent values of $\theta$ are identified in the phase space, so the masses at the podes are positive before the quantization. The same order is used in JT and AdS$_3$ gravity, where the phase space is restricted to smooth geometries and then quantized \cite{Blommaert:2018iqz,Mertens:2022ujr,Collier:2023fwi}. In \eqref{eq:continuous}, in contrast, the restriction is imposed after the quantization. This order requires negative masses at the podes in an intermediate step, because classically
\begin{equation}\label{eq:length bound}
    \rme^{-\ell'}\leq\theta^2\qquad\Longrightarrow\qquad\ell'>-2\log\pi\quad\text{for}\quad0<\theta<\pi~.
\end{equation}
The limit $\ell'\to-\infty$, from which the GH entropy in \eqref{eq:continuous} follows, thus corresponds to $\theta\to\infty$. For $0<\theta<\pi$, the exponential of the GH entropy is therefore only the tail of a distribution that is dominated by negative masses.

\paragraph{Matter at short distances} The two orders of quantization can also be distinguished by matter. Consider a particle that is emitted and absorbed at the same end of the slice, with a Euclidean time $t_{\rm E}$ in between. If the horizon is smooth, the angle between the two points is $t_{\rm E}$. With a minimal length, the slice $\ket{\Omega}$ adds the angle $2\theta$. By \eqref{eq:euclidean length}, the amplitude of the particle is
\begin{equation}\label{eq:short distance}
    \rme^{-\Delta\ell}=\left\{\begin{aligned}
    &\qty(\frac{\sin\theta}{\sin(\theta+t_{\rm E}/2)})^{2\Delta}~,&\qquad&\text{positive mass before the quantization,}\\
    &\qty(\frac{\sin\theta}{\sin(t_{\rm E}/2)})^{2\Delta}~,&&\text{positive mass after the quantization.}
    \end{aligned}\right.
\end{equation}
The second amplitude diverges for $t_{\rm E}\to0$, as in quantum field theory. The first amplitude, in contrast, is equal to one in this limit, for every horizon. It is also the two-point function of the DSSYK model at small $\lambda$ \cite{Goel:2023svz}. The trace \eqref{eq:main trace} thus describes matter whose operators have a finite norm, because the gauge-invariant length has a lower bound.

\paragraph{Observers without backreaction} The difference between the two orders is largest for point masses that stay finite when $G_N\to0$. These masses do not backreact, so $\theta\to\pi$, and the podes are the worldlines of two observers in empty dS$_3$ space. In this limit, the two orders of quantization assign different weights to a horizon,
\begin{equation}\label{eq:light observers}
\begin{aligned}
    \text{positive mass before the quantization:}&\qquad\mu(\theta)\propto m_{\rm o}\sinh(2\pi m_{\rm o})~,\\
    \text{positive mass after the quantization:}&\qquad\rme^{S_{\rm GH}(\theta)}\propto\rme^{-2\pi m_{\rm o}}~.
\end{aligned}
\end{equation}
The second weight is that of the trace in the algebra of a static patch \cite{Chandrasekaran:2022cip}. It decreases with the mass, whereas the first weight increases. Nevertheless, both weights follow from quantum field theory in dS$_3$ space. They correspond to matter on different sides of the horizon, as we now explain.

Let $m_L$ and $m_R$ be the masses of the two observers, and let $H_l$ and $H_r$ be the energies of the fields in their static patches. The boost charges of the two sides of the horizon are equal, so that
\begin{equation}\label{eq:light constraint}
    m_L+H_l=m_R+H_r~.
\end{equation}
An operator of the left algebra changes $m_L$ at fixed $m_R$. If it creates a particle of energy $\omega$ in the left patch, $m_L$ decreases by $\omega$. If it instead creates the particle in the right patch, $m_L$ increases by $\omega$. Moreover, in the vacuum of the fields each patch is in thermal equilibrium at the inverse temperature $2\pi$ \cite{Gibbons:1977mu}. The rate at which the particle is created is therefore larger than the rate at which it is absorbed, by a factor $\rme^{2\pi\omega}$. As in \eqref{eq:cyclicity}, the trace is only cyclic if its weight $w(m_L)$ compensates for this factor,
\begin{equation}\label{eq:light weights}
\begin{aligned}
    \text{matter in the left patch:}&\qquad\frac{w(m_L-\omega)}{w(m_L)}=\rme^{2\pi\omega}~,&\qquad w(m_L)&\propto\rme^{-2\pi m_L}~,\\
    \text{matter in the right patch:}&\qquad\frac{w(m_L+\omega)}{w(m_L)}=\rme^{2\pi\omega}~,&\qquad w(m_L)&\propto\rme^{2\pi m_L}~.
\end{aligned}
\end{equation}
The second case also applies to a black hole. There, a particle that is created outside the horizon increases the mass that is measured at infinity, and the number of states grows with this mass.

For edge modes, the minimal length selects the second case. To see this, note that the first line of \eqref{eq:short distance} is the second line with $t_{\rm E}+2\theta$ in place of $t_{\rm E}$. The shortest slice thus displaces the point where the particle is emitted, and the one where it is absorbed, by the angle $\theta$ around the horizon. For $\theta\to\pi$, each of these points is moved to the opposite side of the horizon. The matter operators of the left algebra, which are defined relative to the clock of the left observer, then act on the fields in the patch of the right observer. More generally, for any horizon a displacement by the Euclidean angle $\theta$ changes the ratio $\rme^{2\pi\omega}$ between creation and absorption to $\rme^{(2\pi-4\theta)\omega}$. The weight of the trace then satisfies
\begin{equation}\label{eq:displaced weight}
    \frac{\partial\log\mu}{\partial m_{\rm o}}\eqlambda-(2\pi-4\theta)~,
\end{equation}
which is \eqref{eq:first law dS}. This argument uses quantum fields on a fixed geometry, so it only holds at leading order in $G_N$. For any $G_N$, the weight instead follows from the cyclicity condition \eqref{eq:cyclic weight}. The slope \eqref{eq:displaced weight} is $-2\pi$ for $\theta\to0$, as for the GH entropy, and $2\pi$ for observers without backreaction. The weight is therefore maximal in between, for the mass $m_{\rm o}=\frac{1}{8G_N}$. If heavier masses did not shorten the horizon, the weight would keep growing, and the trace of the identity would be infinite. The backreaction is thus the reason why this trace is finite.

However, matter correlators do not distinguish the two cases, because the vacuum is the same in both patches. Indeed, for $\theta>\frac\pi2$ the angle $2\beta J\sin\theta$ in \eqref{eq:smoothness} is negative, and so is the time $t_{\rm E}$ in the first line of \eqref{eq:short distance}. For $\theta\to\pi$ this first line becomes the second line, with $\abs{t_{\rm E}}$ in place of $t_{\rm E}$. An observer without backreaction thus measures the correlators of quantum field theory in dS$_3$ space. Without backreaction, the two weights in \eqref{eq:light observers} can therefore only be distinguished by the entropy that they assign to the horizon.\footnote{The weight $\rme^{-2\pi m_{\rm o}}$ is also the Boltzmann factor of a matter particle with energy $m_{\rm o}$ in a static patch of empty dS$_3$ space, whose inverse temperature is $2\pi$ \cite{Gibbons:1977mu}.}

\paragraph{State of maximal entropy} The state $\ket{\Omega}$, which closes the hole in \eqref{eq:shrinkable}, is also the state of maximal entropy. Its distribution of $\theta$ is $\mu(\theta)$. By \eqref{eq:log mu dS}, the mean value and the variance of the length $2\theta$ of its horizon are therefore
\begin{equation}\label{eq:horizon fluctuations}
    \langle2\theta\rangle_\Omega=\pi~,\qquad \langle(2\theta-\pi)^2\rangle_\Omega\eqlambda4\pi G_N~.
\end{equation}
The state of maximal entropy is thus not empty dS$_3$ space, with $2\theta=2\pi$, but a static patch with half of its opening angle. Moreover, the fluctuations of its horizon are fixed by $G_N$. For all other states without matter, the entanglement entropy \eqref{eq:bulk entropy} between the two sides of the horizon is lower. If $p(\theta)$ has a width of order $\sqrt{G_N}$ or larger, as in the HH state \eqref{eq:HH state}, the Shannon entropy in \eqref{eq:bulk entropy} is only logarithmic in $G_N$. When the length of the horizon differs from $\pi$ at order one, the entropy is then
\begin{equation}\label{eq:dS deficit}
    S\eqlambda-\frac{\langle(2\theta-\pi)^2\rangle}{8\pi G_N}~,
\end{equation}
where the average is over $p(\theta)$.

The edge-mode entropy and the GH entropy disagree most for empty dS$_3$ space. By \eqref{eq:log mu dS},
\begin{equation}\label{eq:empty dS}
    \log\mu\big|_{2\theta\to2\pi}\eqlambda\log\mu\big|_{2\theta\to0}\eqlambda-\frac{\pi}{8G_N}~,
\end{equation}
and the second term of \eqref{eq:log mu dS} cancels the whole area term for empty dS$_3$ space. This cancellation is a consequence of the symmetry of the phase space \eqref{eq:disc} under the reflection $z\to-z^*$,
\begin{equation}\label{eq:spectrum symmetry}
    \theta\to\pi-\theta~:\qquad \hH_{\rm bulk}\to-\hH_{\rm bulk}~,\qquad \mu(\theta)\to\mu(\theta)~,\qquad\beta\to-\beta~.
\end{equation}
By this symmetry, static patches with $2\theta>\pi$ are the saddle points of the thermal states only for $\beta<0$. The trace \eqref{eq:main trace} therefore does not account for the GH entropy of empty dS$_3$ space. For the observer of \cite{Chandrasekaran:2022cip}, in contrast, empty dS$_3$ space is the state of maximal entropy. The GH entropy and $\log\mu(\theta)$ in \eqref{eq:log mu dS} thus only agree for $2\theta\ll2\pi$, up to a constant. In particular, for a horizon with a length of order $G_N$, that is, for $\theta=\lambda k$ with $\lambda\to0$ at fixed $k$, \eqref{eq:mu modular} becomes
\begin{equation}\label{eq:short horizons}
    \mu(\theta)\propto k\sinh(2\pi k)~,\qquad S_{\rm GH}(\theta)=2\pi k~.
\end{equation}
This is the low-energy density of states of the DSSYK model \cite{Berkooz:2018jqr}, and the density of edge modes \eqref{eq:JT map} of a black hole in JT gravity. For $k\gg1$, its logarithm is $S_{\rm GH}(\theta)$ at leading order.

\paragraph{Mass at the podes} The difference between $\log\mu(\theta)$ and the GH entropy has a simple form in terms of the mass at a pode that includes its gravitational energy, $M_{\rm o}=m_{\rm o}-2G_Nm_{\rm o}^2$. If the angle $\phi$ is normalized to the period $2\pi$, the horizon is at $r^2=1-8G_NM_{\rm o}$. Hence $\theta=\pi\sqrt{1-8G_NM_{\rm o}}$ and
\begin{equation}\label{eq:equilibrium}
\begin{aligned}
    \log\mu&\eqlambda S_{\rm GH}+4\pi M_{\rm o}-\frac{5\pi}{8G_N}~,\\
    -\frac{\partial S_{\rm GH}}{\partial M_{\rm o}}&=\frac{2\pi}{\sqrt{1-8G_NM_{\rm o}}}=4\pi\qquad\Longrightarrow\qquad2\theta=\pi~.
\end{aligned}
\end{equation}
The number of edge modes is thus the exponential of the GH entropy, weighted as in a canonical ensemble. The inverse temperature $4\pi$ of this ensemble is twice that of empty dS$_3$ space. The state of maximal entropy is the static patch in equilibrium at this temperature. The origin of this temperature is the minimal length, because in these coordinates the angle $4\theta$ that it removes is a Euclidean time $4\pi$ for every horizon.

\subsection{Angle around the horizon}\label{ssec:closing}
In the GH calculation, the circle of Euclidean time contracts smoothly to a point at the horizon, whatever the length of the horizon. The angle around the horizon is then $2\pi$. The replica argument of \cite{Krishnan:2026obs} makes the same assumption. We now show that a slice with discrete rapidities cannot be divided into two parts if its horizon is smooth in this sense. The argument does not use the length \eqref{eq:length}. It only uses that the slice has two parts and that their rapidities are multiples of $\lambda$, which by \eqref{eq:gauge images} holds in the Chern-Simons formulation. We then show that the length \eqref{eq:length} follows from the existence of a bipartition.

\paragraph{Amplitudes of the two parts} By \eqref{eq:zero mode action}, the rapidity of a part of the slice is conjugate to $\theta$, and acts as $\rmi\lambda\partial_\theta$. Its sign depends on the orientation of the part. For one orientation, the amplitude $\mathsf{W}_\theta(m)$ of a part with rapidity $-\lambda m$ satisfies
\begin{equation}\label{eq:part amplitude}
    \rmi\lambda\,\partial_\theta\mathsf{W}_\theta(m)=-\lambda m\,\mathsf{W}_\theta(m)\qquad\Longrightarrow\qquad\mathsf{W}_\theta(m)=\mathsf{v}_m\,\rme^{\rmi m\theta}~.
\end{equation}
The coefficient $\mathsf{v}_m$ describes the end of the slice at the pode, and does not depend on $\theta$. A factor that depends on $\theta$ but not on $m$ can be absorbed in the normalization of $\ket{\theta}$. The part on the other side of the horizon has the opposite orientation and the amplitude $\mathsf{W}_{-\theta}(m)$. Its coefficients $\mathsf{v}_m$ are the same, because the holonomies $\rme^{\pm\rmi\theta\sigma_3}$ are conjugate to each other. A slice with rapidity $\lambda n$ is then
\begin{equation}\label{eq:general slice}
    \bra{n}\ket{\theta}\propto\sum_{m_1+m_2=n}\mathsf{W}_\theta(m_1)\,\mathsf{W}_{-\theta}(m_2)=\sum_{m_1+m_2=n}\mathsf{v}_{m_1}\mathsf{v}_{m_2}\,\rme^{\rmi(m_1-m_2)\theta}~.
\end{equation}
By \eqref{eq:torus algebra}, the trace $2\cos\theta$ of the holonomy along the horizon changes $n$ by one unit. This requires that, for all $a,b\geq1$,
\begin{equation}\label{eq:amplitude condition}
    \mathsf{r}_a+\mathsf{r}_b-\frac{\mathsf{r}_a\,\mathsf{r}_b}{\mathsf{r}_{a+b}}=\mathsf{r}_1+\mathsf{r}_{a+b-1}-\frac{\mathsf{r}_1\,\mathsf{r}_{a+b-1}}{\mathsf{r}_{a+b}}~,\qquad \mathsf{r}_m\equiv\frac{\mathsf{v}_m}{\mathsf{v}_{m-1}}~,
\end{equation}
which determines $\mathsf{r}_4,\mathsf{r}_5,\dots$ from $\mathsf{r}_1$, $\mathsf{r}_2$ and $\mathsf{r}_3$. One of these three parameters only changes the normalization of \eqref{eq:general slice}. In terms of the other two, $\zeta$ and $\tilde q\equiv\rme^{-\tilde\lambda}$, the solution is \cite{bustoz1982associated}
\begin{equation}\label{eq:amplitude solution}
\begin{aligned}
    \mathsf{v}_m&=\frac{(\zeta;\tilde q)_m}{(\tilde q;\tilde q)_m}~,\qquad\qquad \mu_\zeta(\theta)\propto\frac{(\rme^{\pm2\rmi\theta};\tilde q)_\infty}{(\zeta\,\rme^{\pm2\rmi\theta};\tilde q)_\infty}~,\\
    \partial_\theta^2\log\mu_\zeta(\theta)&\simeq-\frac{4}{\tilde\lambda}\,\frac{1-\zeta^2}{1-2\zeta\cos2\theta+\zeta^2}~.
\end{aligned}
\end{equation}
Here $\mu_\zeta(\theta)$ is the density for which slices with different rapidity are orthogonal \cite{koekoek2010hypergeometric}. It is positive for $\abs{\zeta}<1$. The second line holds for $\tilde\lambda\to0$ at fixed $\zeta$. Since $\bra{0}\ket{\theta}$ does not depend on $\theta$, $\mu_\zeta(\theta)$ is also the density of the state with $n=0$, which closes the hole as in \eqref{eq:shrinkable}.

\paragraph{Smooth horizons} The logarithm of $\mu_\zeta(\theta)$ is symmetric under $\theta\to\pi-\theta$ and concave, so its slope vanishes at $\theta=\frac\pi2$. If the horizon is smooth for every $\theta$, the slope is instead $\frac{2\pi}{\lambda}$, or $\frac{2\pi}{\lambda d}$ if the curve that contracts to a point at the horizon winds $d$ times along the circle of Euclidean time \cite{Chakravarty:2025sbg,Blommaert:2026oqd}. A slice with a smooth horizon thus cannot be divided into two parts. More generally, if the angle around the horizon is $2\pi-c\,\theta$, with a constant $c$, the slope vanishes at $\theta=\frac\pi2$ only for $c=4$. The second line of \eqref{eq:amplitude solution} then requires $\zeta=0$ and $\tilde q=q$. In this case $\mu_\zeta(\theta)$ is the density of edge modes \eqref{eq:cyclic weight}. Similarly, the amplitude $\mathsf{W}_\theta(m)$ is the amplitude in \eqref{eq:edge chords}, up to a factor $q^{\frac m2}$ that can be absorbed in the normalization. For comparison, a parameter $\zeta=q^\Delta$ would multiply the density by $\bra{\theta}q^{\Delta\hn}\ket{\theta}$, as if a particle of weight $\Delta$ surrounded the horizon.

This argument assumes that the slice ends at the podes, where each part has a definite rapidity. If a part is instead a superposition of different rapidities, its amplitude does not have the form \eqref{eq:part amplitude}, and the argument does not apply. For a slice between the podes, the existence of a bipartition thus determines the angle $4\theta$ that we derived from the minimal length in Sec.~\ref{ssec:framing}.

\paragraph{Geodesic slices} The parameters $\zeta$ and $\tilde q$ are also determined if every slice is a geodesic, as in Sec.~\ref{ssec:phase space}. To see this, we write $2\cos\hat\theta=\hat z+\hat z^\dagger$, where $\hat z$ decreases $n$ by one. For the slices that consist of two parts, the recursion relation of \cite{koekoek2010hypergeometric} gives, for any $\lambda$,
\begin{equation}\label{eq:geodesic slices}
    \qty(1-\hat z^\dagger\hat z)\ket{n}=\mathsf{c}_n\ket{n}~,\qquad\mathsf{c}_n=\frac{(1-\zeta)(\tilde q-\zeta)\,\tilde q^{\,n-1}}{(1-\zeta\,\tilde q^{\,n-1})(1-\zeta\,\tilde q^{\,n})}~.
\end{equation}
For the geodesics between past and future infinity, \eqref{eq:quantum disc} and \eqref{eq:quantized length} give $\mathsf{c}_n=\rme^{-\ell}=q^n$. This value and the one in \eqref{eq:geodesic slices} agree for all the slices only if $\zeta=0$ and $\tilde q=q$.

The bipartition also selects the regularization of the length. Indeed, the length of a geodesic is only defined up to an additive function $\ell_0(\theta)$, which depends on how its ends approach infinity. To find this function, we compare in the classical limit
\begin{equation}\label{eq:length regularization}
\begin{aligned}
    \text{geodesic:}&\qquad\rme^{-\ell}=\frac{\rme^{-\ell_0(\theta)}}{\cosh^2(\eta/2)}&\quad&\Longrightarrow\quad\qty(\partial_\eta\ell)^2=1-\rme^{\ell_0(\theta)-\ell}~,\\
    \text{two parts:}&\qquad\cos\theta=\sqrt{1-\rme^{-\ell}}\,\cos\xi&&\Longrightarrow\quad\qty(\partial_\eta\ell)^2=1-\frac{\rme^{-\ell}}{\sin^2\theta}~,
\end{aligned}
\end{equation}
with $\xi$ the phase of $z$ in \eqref{eq:path integral}, which is conjugate to $\ell$. The two lines agree for $\rme^{-\ell_0(\theta)}=\sin^2\theta$, so the length is \eqref{eq:length}. In contrast, the regularization with $\rme^{-\ell_0(\theta)}=\theta^2$ in \eqref{eq:continuous}, which leads to the GH entropy, does not allow for a bipartition.

\paragraph{Horizons shorter than $\pi$} The horizon can still be smooth for some values of $\theta$. For $\zeta\to-1$ the second derivative in \eqref{eq:amplitude solution} vanishes for $\theta\neq\frac\pi2$, as for a smooth horizon. With $\tilde q=q$ and $\zeta=-\sqrt q$, the density is exactly
\begin{equation}\label{eq:folded}
\begin{aligned}
    \mu_{\zeta}(\theta)\Big|_{\zeta=-\sqrt q}&\propto\sin\theta\,\sum_{j\in\mathbb{Z}}\frac{(-1)^j}{\cosh\qty[\frac{2\pi}{\lambda}\qty(\theta-\frac\pi2-\pi j)]}\\
    &\simeq\left\{\begin{aligned}
    &\mu_{\rm disk}(\theta)~,&\qquad\theta&<\tfrac\pi2~,\\
    &\mu_{\rm disk}(\pi-\theta)~,&\theta&>\tfrac\pi2~,
    \end{aligned}\right.
\end{aligned}
\end{equation}
with $\mu_{\rm disk}(\theta)\propto\sin\theta\,\sinh\frac{2\pi\theta}{\lambda}$, up to normalization and to corrections that are exponentially small in $1/G_N$. For horizons that are shorter than $\pi$, the area term can thus be the logarithm of the number of edge modes, but for longer horizons it cannot. Indeed, by \eqref{eq:folded} the angle around the horizon is $2\pi$ for $\theta<\frac\pi2$ and $-2\pi$ for $\theta>\frac\pi2$. The horizon of length $\pi$, which has the largest number of edge modes, is therefore not smooth.

\subsection{Bipartitions in the presence of matter}\label{ssec:matter cuts}
In Secs.~\ref{ssec:framing} and \ref{ssec:closing} the slice did not contain matter. We now consider a slice with a matter particle. The masses at the two podes can then be different, so by \eqref{eq:deficit} each pode has its own horizon. The particle separates these two horizons, which have lengths $2\theta_L$ and $2\theta_R$. The labels $\theta_L$ and $\theta_R$ are those of the energy basis in \eqref{eq:norm theta 1p}. In this basis, the norm \eqref{eq:one particle HH state} of the one-particle HH state is \cite{Berkooz:2018jqr}
\begin{equation}\label{eq:qGamma correlator}
\begin{aligned}
    Z_\Delta(\beta_L,\beta_R)&=\int_0^\pi\rmd\theta_L\,\mu(\theta_L)\int_0^\pi\rmd\theta_R\,\mu(\theta_R)\\
    &\qquad\qquad\times\rme^{-\beta_LE(\theta_L)-\beta_RE(\theta_R)}\,\bra{\theta_L}q^{\Delta\hat n}\ket{\theta_R}~,\\
    \bra{\theta_L}q^{\Delta\hat n}\ket{\theta_R}&=\frac{(q^{2\Delta};q)_\infty}{(q^{\Delta}\rme^{\rmi(\pm\theta_L\pm\theta_R)};q)_\infty}~,
\end{aligned}
\end{equation}
where the product in the denominator runs over the four sign choices. The integrand divided by $Z_\Delta(\beta_L,\beta_R)$ is the joint probability distribution of $\theta_L$ and $\theta_R$, with marginals $p_L(\theta_L)$ and $p_R(\theta_R)$. The slice can be divided at the horizon on either side of the particle (Fig.~\ref{fig:factorization}(c)). To this end, we first apply the isometry $\hat{\mathcal{F}}_\Delta$ of \eqref{eq:norm theta 1p}, and then the map \eqref{eq:bulk map} to one of the two factors of $\mathcal{H}_0\otimes\mathcal{H}_0$. The observables of the part without the particle are then the functions of only one of the two Hamiltonians. In fact, there is no map that represents all the operators in $\mathcal{A}_L$ and $\mathcal{A}_R$ on a tensor product, because these algebras are factors of type II$_1$. The same was pointed out for JT gravity in \cite{Kolchmeyer:2023gwa}. The edge-mode entropies of the two bipartitions are then
\begin{equation}\label{eq:cut entropies}
\begin{aligned}
    S_{\theta_L}&\equiv-\int_0^\pi\rmd\theta\,p_L(\theta)\log\frac{p_L(\theta)}{\mu(\theta)}~,\\
    S_{\theta_R}&\equiv-\int_0^\pi\rmd\theta\,p_R(\theta)\log\frac{p_R(\theta)}{\mu(\theta)}~.
\end{aligned}
\end{equation}
With the opposite sign, these entropies are relative entropies between the state and the tracial state on the functions of one Hamiltonian. On the whole algebra $\mathcal{A}_L$, in turn, the relative entropy is $-S(\hrho_L)$. Since relative entropy does not increase when a state is restricted to a subalgebra, and since $S(\hrho_L)=S(\hrho_R)$, we obtain the bound
\begin{equation}\label{eq:cut bound}
    S(\hrho_L)\leq\min\qty{S_{\theta_L}\,,~S_{\theta_R}}
\end{equation}
for any $\lambda$ and $\Delta$. We find the difference between the two sides of this bound in Sec.~\ref{ssec:relational}.

\paragraph{Exact algebraic entropy at infinite temperature} For $\beta_L=\beta_R=0$ the entropies \eqref{eq:cut entropies} vanish and $\hrho_L=(\hmO_\Delta^L)^2$. The chords of $\hmO_\Delta^L$ cross each other with weight $q_\Delta\equiv q^{\Delta^2}$, so $\hmO_\Delta^L$ has a q-Gaussian distribution with $q_\Delta$ in place of $q$,
\begin{equation}\label{eq:matter distribution}
    S(\hrho_L)=-\int_0^\pi\frac{\rmd\chi}{2\pi}\,(q_\Delta,\rme^{\pm2\rmi\chi};q_\Delta)_\infty\,x^2\log x^2~,\qquad x=\frac{2\cos\chi}{\sqrt{1-q_\Delta}}~.
\end{equation}
With the expansions
\begin{equation}\label{eq:matter expansions}
\begin{aligned}
    (q_\Delta,\rme^{\pm2\rmi\chi};q_\Delta)_\infty&=2\sum_{k=0}^\infty(-1)^k\,q_\Delta^{\frac{k(k+1)}{2}}\qty[\cos2k\chi-\cos2(k+1)\chi]~,\\
    4\cos^2\chi\,\log(4\cos^2\chi)&=2+3\cos2\chi+\sum_{k=2}^\infty\frac{4(-1)^k}{k(k^2-1)}\cos2k\chi~,
\end{aligned}
\end{equation}
the integral over $\chi$ gives
\begin{equation}\label{eq:exact entropy matter}
\begin{aligned}
    S(\hrho_L)\big|_{\beta_{L}=\beta_R=0}&=\log(1-q_\Delta)\\
    &\quad-\frac{1}{1-q_\Delta}\qty[\frac12-\frac{7q_\Delta}{6}+\sum_{k=2}^\infty\frac{2(2k+1)\,q_\Delta^{\frac{k(k+1)}{2}}}{(k-1)k(k+1)(k+2)}]~,
\end{aligned}
\end{equation}
which decreases with $q_\Delta$ between the limits
\begin{equation}\label{eq:matter limits}
    S(\hrho_L)\underset{q_\Delta\to0}{\longrightarrow}-\frac12~,\qquad S(\hrho_L)\underset{q_\Delta\to1}{\longrightarrow}-\log2-\psi\qty(\tfrac32)\simeq-0.73~,
\end{equation}
with $\psi$ the digamma function. This deficit of order one is due to matter operators, and has no counterpart in the edge-mode entropies.

\subsection{Saturation of the bound}\label{ssec:semiclassical matter}
In contrast to the limit of infinite temperature, in the semiclassical limit only edge modes contribute to the algebraic entropy at leading order, and the bound \eqref{eq:cut bound} is saturated. To show this, we consider the one-particle HH state. For this state, the density matrix of the left side is
\begin{equation}\label{eq:one particle rho}
    \hrho_L=\hat A^{1/2}\,\hmO^L_\Delta\,\hat B\,\hmO^L_\Delta\,\hat A^{1/2}~,\qquad \hat A\equiv\rme^{-\beta_L\hH_L}~,\qquad \hat B\equiv\rme^{-\beta_R\hH_L}~.
\end{equation}

\paragraph{Second moment} Three contractions of the four matter operators contribute to $\Tr\hrho_L^2$. With $K_\Delta(\theta,\theta')\equiv\bra{\theta}q^{\Delta\hn}\ket{\theta'}$, they are
\begin{equation}\label{eq:second moment}
\begin{aligned}
    \Tr\hrho_L^2&=\mathsf{T}_L+\mathsf{T}_R+\mathsf{T}_\times~,\\
    \mathsf{T}_L&=\int_0^\pi\rmd\theta\,\mu(\theta)\,\rme^{-2\beta_LE(\theta)}\qty[\int_0^\pi\rmd\theta'\,\mu(\theta')\,K_\Delta(\theta,\theta')\,\rme^{-\beta_RE(\theta')}]^2~,\\
    \mathsf{T}_R&=\mathsf{T}_L\big|_{\beta_L\leftrightarrow\beta_R}~.
\end{aligned}
\end{equation}
The two matter chords cross in $\mathsf{T}_\times$, which involves the quantum $6j$-symbols of the model \cite{Berkooz:2018jqr}. We do not need the value of $\mathsf{T}_\times$, because it is bounded by the other two terms. Indeed, for two independent operators $\hmO_1$ and $\hmO_2$ of weight $\Delta$,
\begin{equation}\label{eq:crossed bound}
\begin{aligned}
    \mathsf{T}_\times&=\Tr[\hat X\hat X]~,\qquad \mathsf{T}_R=\Tr[\hat X\hat X^\dagger]~,\qquad \hat X\equiv\hat A^{1/2}\hmO_1\hat B\,\hmO_2\hat A^{1/2}~,\\
    \abs{\mathsf{T}_\times}&\leq\min\qty{\mathsf{T}_L\,,\mathsf{T}_R}~.
\end{aligned}
\end{equation}
The bound by $\mathsf{T}_R$ is the Cauchy-Schwarz inequality, and the one by $\mathsf{T}_L$ follows from the exchange of $\hat A$ and $\hat B$. Hence
\begin{equation}\label{eq:S2 bound}
    \Tr\hrho_L^2\leq3\max\qty{\mathsf{T}_L\,,~\mathsf{T}_R}
\end{equation}
for any $\lambda$ and $\Delta$. This argument holds for any positive functions $\hat A$ and $\hat B$ of $\hH_L$.

\paragraph{Lower bound} To bound the algebraic entropy from below, we divide the range of $\theta$ into windows of width of order $\lambda$, so that $\hat A=\sum_iA_i$ and $\hat B=\sum_jB_j$. Each $A_i$ and $B_j$ is supported on one window. Let $\hrho_{ij}$ be the normalized state for one choice of windows, and $p_{ij}$ its probability. Up to cyclic permutations, $\hrho_L$ is linear in $\hat A$ and in $\hat B$. The concavity of $S$ and the inequality $S\geq S_2$ then give
\begin{equation}\label{eq:heavy lower}
\begin{aligned}
    S(\hrho_L)&\geq\sum_{i,j}p_{ij}\,S(\hrho_{ij})\geq\sum_{i,j}p_{ij}\,S_2(\hrho_{ij})\\
    &\geq\sum_{i,j}p_{ij}\min\qty{\log\mu(\vartheta_i)\,,~\log\mu(\vartheta_j)}+\mathcal{O}\qty(\log\tfrac1\lambda)~.
\end{aligned}
\end{equation}
Here $\vartheta_i$ and $\vartheta_j$ are the positions of the windows. The last inequality is \eqref{eq:S2 bound}, because $\mu(\theta)$, $K_\Delta$ and the Boltzmann factors only vary by a factor of order one within a window. Indeed, the logarithms of these functions have slopes of order $\lambda^{-1}$ at most, away from the edges of the spectrum. For $K_\Delta$ this follows from the product in \eqref{eq:qGamma correlator}, if $\Delta$ is bounded from below.\footnote{A similar argument was used in \cite{Cheng:2022ori} for random tensor networks, which do not have crossed contractions.}

\paragraph{Result} The averages of $\log\mu(\vartheta_i)$ and $\log\mu(\vartheta_j)$ are $S_{\theta_L}$ and $S_{\theta_R}$, up to terms of order $\log\frac1\lambda$. The average of their minimum is smaller than the minimum of the averages, by at most one half of the standard deviation of $\log[\mu(\theta_L)/\mu(\theta_R)]$. Let ${\rm Var}$ be the variance in the joint distribution of $\theta_L$ and $\theta_R$ in \eqref{eq:qGamma correlator}. Compared with the difference between the two edge-mode entropies, the standard deviation is
\begin{equation}\label{eq:delta regimes}
    \frac{1}{\abs{S_{\theta_L}-S_{\theta_R}}}\sqrt{{\rm Var}\qty[\log\frac{\mu(\theta_L)}{\mu(\theta_R)}]}\sim\left\{\begin{aligned}
    &\lambda^{-1/2}/\lambda^{-1}~,&\qquad&\lambda\Delta=\mathcal{O}(1)~,\\
    &\Delta^{1/2}/\Delta~,&&\lambda\Delta\ll1~.
    \end{aligned}\right.
\end{equation}
This ratio is small for $\lambda\to0$ and $\Delta\gg1$. Together with the bound \eqref{eq:cut bound}, it follows that
\begin{equation}\label{eq:heavy result}
    {~S(\hrho_L)\simeq\min\qty{S_{\theta_L}\,,~S_{\theta_R}}~,\qquad \Delta\gg\log\tfrac1\lambda~,~}
\end{equation}
at leading order and away from the transition at $S_{\theta_L}=S_{\theta_R}$. At the transition, in contrast, the lower bound \eqref{eq:heavy lower} is smaller than both edge-mode entropies by an amount of the order of this standard deviation. The two bounds then only determine the algebraic entropy up to corrections of this order. This derivation does not use the replica trick, and includes the backreaction of the particle for $\lambda\Delta=\mathcal{O}(1)$. By \eqref{eq:log mu dS}, $\log\mu\simeq-\frac{(2\theta-\pi)^2}{8\pi G_N}$ for each side. The algebraic entropy of a subregion with matter is thus the edge-mode entropy of the horizon whose length differs more from $\pi$. If this horizon is on the right of the particle, the entanglement wedge of the left side contains the particle. The same result applies to the other side, since $S(\hrho_L)=S(\hrho_R)$. The entangling surface is thus the same horizon for the two sides, and the particle belongs to the entanglement wedge of only one of them.

\subsection{Scattering at the horizon}\label{ssec:scattering}
In Secs.~\ref{ssec:matter cuts} and \ref{ssec:semiclassical matter} the particle separates two horizons. In this section, particles instead cross the horizon. If they cross it in opposite directions, they interact through the shock waves that they produce \cite{Aalsma:2020aib,Chen:2026boh,Kim:2026dwc,Marini:2026bzp}. We show that the edge field is the variable that the particles displace. For this reason, its symplectic form determines the strength of the interaction and its dependence on the angle between the particles.

\paragraph{Displacements of the horizon} A small fluctuation of $g(\bar\phi)$ in \eqref{eq:horizon symplectic} displaces the horizon relative to the pode. Up to a displacement along the horizon itself, its points in dS$_3$ space become
\begin{equation}\label{eq:null displacement}
    \rme^{\frac{\rmi\phi}{2}\sigma_3}\,g\,\sigma_2\,g^\dagger\,\rme^{-\frac{\rmi\phi}{2}\sigma_3}\simeq\begin{pmatrix}2x^+(\phi)&-\rmi\,\rme^{\rmi\phi}\\\rmi\,\rme^{-\rmi\phi}&2x^-(\phi)\end{pmatrix}~.
\end{equation}
Here $x^\pm(\phi)$ are the displacements in the two null directions, in which the metric is $\rmd s^2\simeq-4\,\rmd x^+\rmd x^-+\rmd\phi^2$. With the contributions of $A$ and $\bar A$ in \eqref{eq:horizon symplectic}, $x^\pm$ decouple from the orientation of the local frame at leading order in the fluctuations, and
\begin{equation}\label{eq:horizon commutator}
    {~\begin{aligned}
    \boldsymbol{\Omega}_{\rm h}\Big|_{x^\pm}&=\frac{1}{4\pi G_N}\oint_{\partial\Sigma}\rmd\phi\;\delta x^+\wedge\qty(\partial_\phi^2+1)\,\delta x^-~,\\
    \qty[\hat x^-(\phi),\hat x^+(\phi')]&=\frac{2\pi\rmi\,G_N}{\sin\theta}\,\cos\qty(\abs{\phi-\phi'}-\theta)~,\qquad\abs{\phi-\phi'}\leq2\theta~.
    \end{aligned}~}
\end{equation}
The second line contains the inverse of the operator $\partial_\phi^2+1$ on a circle of length $2\theta$. Commutators of this form were proposed for black hole horizons in \cite{tHooft:1996rdg}, and derived in flat space from the gravitational phase space in \cite{He:2023qha}.\footnote{See also \cite{Verlinde:1991iu}, where the scattering amplitude in flat space was obtained from a topological field theory.} In $D>3$ dimensions, the analogous operator $\nabla^2+D-2$, with $\nabla^2$ the Laplacian of the horizon, acts on its displacements in the edge theory of the graviton \cite{Law:2025ktz,Bonifacio:2026jik}. The displacements in the two null directions are thus conjugate to each other, also at different angles along the horizon.

\paragraph{Shock waves} By \eqref{eq:horizon commutator}, the field ${\frac{1}{4\pi G_N}(\partial_\phi^2+1)\,x^+}$ generates the displacements in the direction of $x^-$. This field is a component of the corner charge $\mathsf{P}_a$ in \eqref{eq:JP}, in the local frame that is tangent to the horizon. A particle that crosses the horizon at the angle $\phi'$ adds its null momentum $\mathsf{p}$ in the same direction. The gravitational constraint then sets the sum of the two contributions to zero,
\begin{equation}\label{eq:shock wave}
\begin{aligned}
    &\frac{1}{4\pi G_N}\qty(\partial_\phi^2+1)\,x^+(\phi)+\mathsf{p}\,\delta(\phi-\phi')=0\\
    &\qquad\Longrightarrow\qquad x^+(\phi)=-\frac{2\pi G_N\,\mathsf{p}}{\sin\theta}\,\cos\qty(\abs{\phi-\phi'}-\theta)~.
\end{aligned}
\end{equation}
The solution is the shock wave of the particle for a point mass at the pode \cite{Chen:2026boh}. For $2\theta<\pi$ this shock wave has the same sign at every angle, and for $2\theta>\pi$ its sign depends on the angle \cite{Chen:2026boh}. The horizon of length $\pi$, which has the largest number of edge modes, separates the two cases. A second particle, which crosses the horizon in the opposite direction with null momentum $\mathsf{p}'$, acquires the phase $\mathsf{p}'x^+(\phi)$. This is the phase of the scattering amplitude of dS$_3$ gravity at high energies \cite{Chen:2026boh}. The scattering phase thus follows from the symplectic form of the edge field.

\paragraph{Zero modes} The average of \eqref{eq:horizon commutator} over the horizon is the contribution of zero modes, the only ones that the trace \eqref{eq:main trace} retains,
\begin{equation}\label{eq:zero mode commutator}
    \qty[\hat x^-_0,\hat x^+_0]=\frac{4\pi\rmi\,G_N}{2\theta}~,\qquad x^\pm_0\equiv\frac{1}{2\theta}\oint_{\partial\Sigma}\rmd\phi\;x^\pm(\phi)~.
\end{equation}
The average displacement of the horizon by a particle is thus inversely proportional to the length of the horizon. In a complete slice, the constraint $\rmd A+A\wedge A=0$ implies $(\partial_\phi^2+1)\,x^\pm=0$ between the particles. The dependence of the scattering phase on the angle therefore does not require independent fluctuations along the horizon, which are absent in the DSSYK model.

\subsection{Anti-scrambling from zero modes}\label{ssec:anti scrambling}
The scattering phase of Sec.~\ref{ssec:scattering} determines the OTOCs of operators that are dressed to an observer in a static patch. These OTOCs initially grow with time, instead of decreasing as for a black hole \cite{Chen:2026boh,Harlow:2026antiscrambling,Cui:2026antiscrambling,Milekhin:2026otoc,Kim:2026dwc}. This behavior is known as anti-scrambling \cite{Harlow:2026antiscrambling}. We now show that, at first order in $G_N$, it is due to the zero modes of the edge field.

Consider the components $x^+_k$ of the shock wave \eqref{eq:shock wave} with the dependence $\rme^{\rmi\pi k(\phi-\phi')/\theta}$ ($k\in\mathbb Z$) along the horizon. By \eqref{eq:shock wave}, they obey
\begin{equation}\label{eq:shock modes}
\begin{aligned}
    \qty(1-\frac{\pi^2k^2}{\theta^2})\,x^+_k&=-\frac{4\pi G_N}{2\theta}\,\mathsf{p}~,\qquad k\in\mathbb{Z}~,\\
    x^+_0&=-\frac{4\pi G_N}{2\theta}\,\mathsf{p}=-\frac{\pi}{S_{\rm GH}(\theta)}\,\mathsf{p}~.
\end{aligned}
\end{equation}
For $\mathsf{p}>0$, a negative displacement is a time advance, and a positive one is a time delay \cite{Chen:2026boh}. Since the masses at the podes are positive, $0<\theta<\pi$, the parenthesis in the first line is negative for every $k\neq0$. The zero mode is thus the only mode that is a \emph{time advance}. For a black hole horizon, in contrast, all the modes are time delays \cite{Chen:2026boh}.

\paragraph{Growth of the OTOC} The zero mode also determines the growth of the OTOC at first order in $G_N$. The operators in the OTOC act at a pode, and create matter particles that leave the static patch. These particles cross the horizon and displace it. A particle that is emitted at a pode without angular momentum crosses the horizon at any angle with the same probability. At this order, only the zero mode $x^+_0$ in \eqref{eq:shock modes} therefore contributes to the phase $\mathsf{p}'x^+(\phi)$ of the second particle. Let $\langle\cdots\rangle$ be the average over the momenta and the angle, with the wavefunctions of the two particles on the horizon. Relative to its value ${\rm OTOC}_0$ without the interaction, the OTOC is then
\begin{equation}\label{eq:anti scrambling}
\begin{aligned}
    \frac{{\rm OTOC}}{{\rm OTOC}_0}&=\Big\langle\rme^{\rmi\,\mathsf{p}'x^+(\phi)}\Big\rangle\simeq1-\frac{\rmi\pi}{S_{\rm GH}(\theta)}\,\langle\mathsf{p}\,\mathsf{p}'\rangle~.
\end{aligned}
\end{equation}
Here $\langle\mathsf{p}\,\mathsf{p}'\rangle\propto\rme^{t}$ and $t$ is the time between the two particles. The product grows because a translation of the time at a pode acts at the horizon as a boost, which rescales the null momenta.
The coefficient $\pi/S_{\rm GH}(\theta)$ is the $\theta$-dependence of the first-order correction in \cite{Chen:2026boh}, which is positive if the operators are equally spaced in the Euclidean time. The growth thus becomes important after a time $t\sim\log S_{\rm GH}(\theta)$. The modes with $k\neq0$ defined above \eqref{eq:shock modes} only contribute at higher orders in $G_N$. At first order in $G_N$, anti-scrambling is therefore due to the same edge modes that the trace \eqref{eq:main trace} counts.

We note that OTOC growth is not compatible with the correlators of a positive trace \cite{Chen:2026boh}, whereas the trace over the edge modes \eqref{eq:main trace} is positive. The correlators of the DSSYK model therefore cannot be those of operators at the podes at the same times. Two relations between the two types of correlators were proposed. In the first one, the times of the operators are shifted in the imaginary direction \cite{Kim:2026dwc,Marini:2026bzp}. In the second one, the correlators are folded in the Euclidean time \cite{Harlow:2026antiscrambling}, which leads to anti-scrambling in the DSSYK model \cite{Lykken:2026folded}. The second proposal requires a Hamiltonian that is bounded from above and from below. In our derivation, $\hH_{\rm bulk}$ has this property because the masses at the podes are positive. The same condition $0<\theta<\pi$ thus bounds the energy, and makes the zero mode the only one that is a time advance.

Meanwhile, particles that cross the horizon at different angles distinguish $A$ from $\bar A$, because a translation along the horizon acts on the two connections with opposite signs. Accordingly, the OTOCs of a pair of DSSYK models, one for each connection, reproduce the effect of the shock wave \eqref{eq:shock wave} and its dependence on the angle \cite{Marini:2026bzp}.

\subsection{Edge modes as quantum reference frames}\label{ssec:relational}
\begin{figure}[t]
    \centering
    \subfloat[]{\begin{tikzpicture}[scale=0.92]
    \useasboundingbox (-0.45,-2.15) rectangle (8.75,1.95);
    \draw[blue,very thick] (0,0)--(7.4,0);
    \draw[violet,thick,dashed] (3.2,-0.6)--(3.2,0);
    \foreach \x/\u/\v in {0/0/1,7.4/0.82/1.294} {\draw[very thick,->] (\x,0)--({\x+0.7*\u},{0.7*\v}); \draw[very thick,->] (\x,0)--({\x+0.7*\v},{0.7*\u});}
    \draw[orange,very thick,->] (3.2,0)--(3.452,0.744); \draw[orange,very thick,->] (3.2,0)--(3.944,0.252);
    \fill (0,0) circle (2.4pt); \fill (7.4,0) circle (2.4pt); \fill[violet] (3.2,0) circle (2.4pt);
    \node[orange!85!black] at (3.95,0.68) {$Y$};
    \draw[->] (0.15,0.95) to[bend left=16] node[above] {$U_L$} (3.1,1.0);
    \draw[->] (7.75,1.2) to[bend right=16] node[above] {$U_R$} (3.7,1.0);
    \draw (0,-0.7)--(0,-0.82)--(3.15,-0.82)--(3.15,-0.7); \node at (1.57,-1.12) {$\lambda m_1$};
    \draw (3.25,-0.7)--(3.25,-0.82)--(7.4,-0.82)--(7.4,-0.7); \node at (5.32,-1.12) {$\lambda m_2$};
    \draw (0,-1.45)--(0,-1.57)--(7.4,-1.57)--(7.4,-1.45); \node at (3.7,-1.9) {$\lambda n$};
    \end{tikzpicture}}\hfill
    \subfloat[]{\begin{tikzpicture}[scale=0.92]
    \useasboundingbox (-0.5,-2.15) rectangle (4.65,1.95);
    \draw[blue,very thick] (0,0.75)--(4.2,0.75);
    \draw[violet,thick,dashed] (1.35,0.3)--(1.35,1.2); \draw[violet,thick,dashed] (2.85,0.3)--(2.85,1.2);
    \fill[violet] (1.35,0.75) circle (2.4pt); \fill[violet] (2.85,0.75) circle (2.4pt); \fill[red] (2.1,0.75) circle (3pt);
    \filldraw[thick,fill=white] (0,0.75) circle (0.3); \draw[thick] (0,0.95)--(0,0.75)--(0.14,0.83); \fill (4.2,0.75) circle (2.4pt);
    \node[violet] at (1.35,1.5) {$2\theta_L$}; \node[violet] at (2.85,1.5) {$2\theta_R$};
    \draw[thick,->] (0.67,0.25)--(0.67,-0.6) node[midway,right] {$\mathcal{T}$};
    \draw[blue,very thick] (0,-1.15)--(1.35,-1.15); \draw[violet,thick,dashed] (1.35,-1.6)--(1.35,-0.7); \fill[violet] (1.35,-1.15) circle (2.4pt);
    \filldraw[thick,fill=white] (0,-1.15) circle (0.3);
    \node at (2.75,-1.15) {$\qty{F(\hH_L)}$};
    \end{tikzpicture}}
    \caption{(a) QRFs of a slice (blue). The podes at its ends (black) and the horizon (violet) have local frames with different rapidity. The parallel transports $U_L$ and $U_R$ bring the frames at the podes to the horizon. There they are compared with the edge field $Y$ (orange). The relative orientation of the frames at the podes, with rapidity $\lambda n$, does not depend on $Y$. (b) With a particle (red), the observables of the left side are described relative to the clock at its pode. The average $\mathcal{T}$ over the readings of the clock removes the particle, and leaves the length $2\theta_L$ of the horizon as the only observable.}
    \label{fig:frames}
\end{figure}
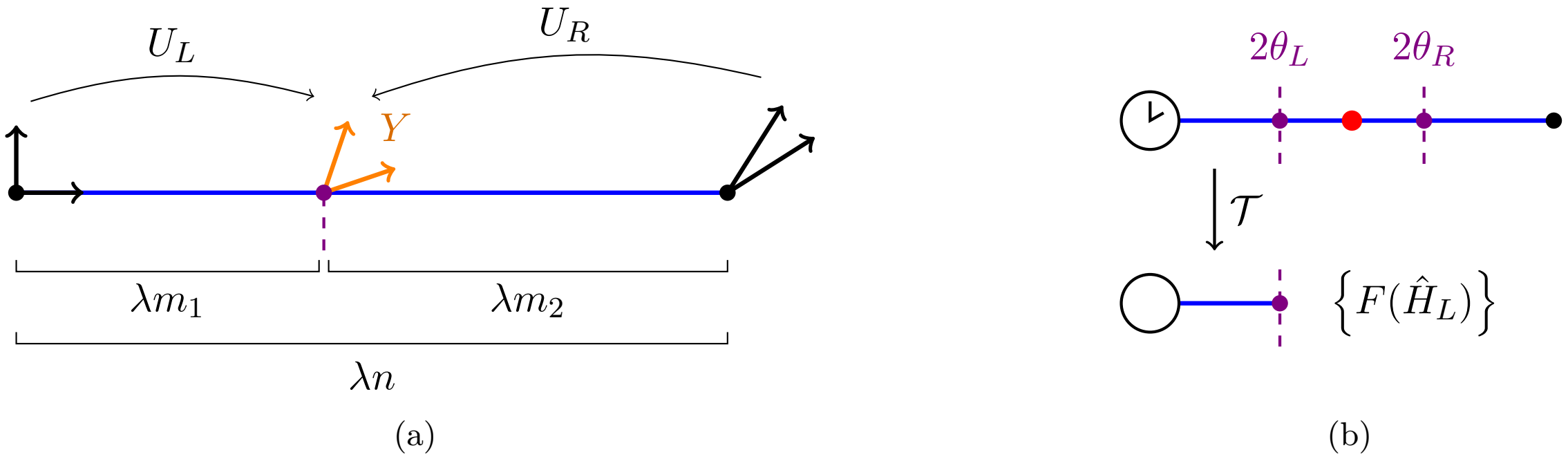

In our set up, a slice has three QRFs (Fig.~\ref{fig:frames}), the edge field at the horizon and a local frame at each pode. We now find their relative orientations, and the observables and entropies that are defined relative to them \cite{Carrozza:2021gju,Carrozza:2022xut,Araujo-Regado:2025ejs}.

\paragraph{Frames at the horizon} The edge field $Y$ is a QRF for gauge transformations at the horizon. Under these transformations $Y\to Y\Lambda$, and a charged field changes as $\psi\to\Lambda^{-1}\psi$. The field $Y\psi$, measured in the frame $Y$, is therefore gauge invariant. In contrast, the transformations $Y\to h\,Y$ of Sec.~\ref{ssec:dS3} replace $Y\psi$ by $hY\psi$. They are the reorientations of the QRF, and form the corner symmetry \cite{Carrozza:2021gju,Carrozza:2022xut}. A second frame at the horizon is the local frame at the pode, transported to the horizon. Its parallel transport $U$, defined in \eqref{eq:flat connection}, transforms in the same way as the edge field, $U\to U\Lambda$. The field $g=UY^{-1}$ in \eqref{eq:horizon symplectic} is thus the orientation of one frame relative to the other. In electromagnetism, the analogous relative phase is the Goldstone mode of the region \cite{Araujo-Regado:2024dpr}. The two parts of a complete slice, with subscripts $L$ and $R$, share the edge field, so that
\begin{equation}\label{eq:relative orientation}
    g_L\,g_R^{-1}=\qty(U_LY^{-1})\qty(U_RY^{-1})^{-1}=U_LU_R^{-1}
\end{equation}
at the horizon. This product is the parallel transport between the podes. It gives the relative orientation of their local frames, and does not depend on $Y$. A complete slice therefore does not contain edge modes. For one part alone, in contrast, the choice $Y=U_R$ describes the left side in the frame of the right pode. In this sense, the edge modes of one side can be constructed from the fields of the other side. In gauge theories, QRFs of this type are the Wilson lines that end at the entangling surface \cite{Carrozza:2021gju}. In gravity, they can be constructed from geodesics \cite{Carrozza:2022xut,Goeller:2022rsx}.

The clock at a pode is also a QRF, because the time translations act at the horizon as boosts. By \eqref{eq:slice symplectic}, the length of the horizon is conjugate to the sum of the rapidity of the edge frame and the time $t$ that the clock shows. This sum is the orientation of the edge frame relative to the clock. Only the sum is observable, and not each of its terms.\footnote{The same holds for the Schwarzschild black hole, where the area term of the black hole entropy follows if the QRFs are required to be causal \cite{Varrin:2026yfb}.}

\paragraph{Orientations in the quantum theory} For zero modes, $g$ is a boost with rapidity $\lambda m$, up to a constant, and by \eqref{eq:edge basis} and \eqref{eq:corner generators}
\begin{equation}\label{eq:ideal frame}
    \hat K^a\ket{\theta,m}=\ket{\theta,m+a}~,\qquad \bra{\theta,m}\ket{\theta',m'}=\delta(\theta-\theta')\,\delta_{mm'}~.
\end{equation}
Boosts change the orientation, and different orientations are orthogonal. At fixed $\theta$, edge modes are therefore \emph{ideal} QRFs for boosts, because their orientations can be perfectly distinguished. The clock at a pode, in contrast, is not ideal. Its states $\rme^{-\rmi\hH_{\rm bulk}t}\ket{\Omega}$ with different readings $t$ are not orthogonal, because the energy is bounded and their overlaps $Z(\rmi(t'-t))$ are not delta functions \cite{Aguilar-Gutierrez:2025hty}.

In a complete slice, \eqref{eq:relative orientation} composes the orientations of the frames at the two podes relative to the edge frame. By \eqref{eq:edge chords}, their rapidities add up to $\lambda n$, with $n=m_1+m_2$. The sum over $m_1$ at fixed $n$ then removes the edge frame from the physical states. For a long slice, $U_LU_R^{-1}$ is the boost $\rme^{\pm\frac{\lambda n}{2}\sigma_3}$, where the two signs are gauge equivalent. The length of the slice in units of $4\pi G_N$ is thus the relative orientation of the frames at the podes. It is a relational observable, as in the pair of DSSYK models of \cite{Aguilar-Gutierrez:2025hty}, where one model is the clock of the other. Moreover, different orientations are orthogonal,
\begin{equation}\label{eq:orientations}
    \bra{n}\ket{n'}=\int_0^\pi\rmd\theta\,\mu(\theta)\,\bra{n}\ket{\theta}\bra{\theta}\ket{n'}=\delta_{nn'}~,
\end{equation}
by \eqref{eq:slice norm}. An ideal QRF for a compact group $G$, with orientations $g\in G$, has the same property. Its Hilbert space is
\begin{equation}\label{eq:group frame}
    L^2(G)=\bigoplus_RV_R\otimes V_R^*~,\qquad \bra{g}\ket{g'}=\sum_R\dim R\;\chi_R(g^{-1}g')=\delta(g,g')~,
\end{equation}
with $\chi_R$ the character of the representation $R$. The reorientations act on the space $V_R$ of this representation, and gauge transformations on its dual $V_R^*$. The edge modes in \eqref{eq:intro gauge} are the states of $V_R$, and their number $\dim R$ is the weight of $R$ for which different orientations are orthogonal. In \eqref{eq:orientations}, the density of edge modes $\mu(\theta)$ has this role. It is finite, although the representations of the corner symmetry have infinite dimension.

The trace of the DSSYK model has a similar interpretation. For a group, the trace on the observables relative to a QRF is constructed from the state whose orientation is the neutral element \cite{Klinger:2026tws}. In the same way, the trace \eqref{eq:algebra trace} is the expectation value in the state $\ket{\Omega}$ with $n=0$, in which the frames at the two podes are aligned.

However, the reorientations of the edge frame form the quantum algebra \eqref{eq:corner quantum group} instead of a group. In particular, the rapidity is discrete because of the relation $\hat K\,q^{\hat m}=q^{-1}\,q^{\hat m}\hat K$. The QRFs proposed in \cite{Amelino-Camelia:2022dsj,DEsposito:2024wru}, which are related by the quantum group SU$_q(2)$, also have a discrete angle because of a relation of this type.\footnote{See also \cite{Ballesteros:2025ypr}, where the transformations between QRFs form a quantum Galilei group.} Here, in contrast, the quantum algebra follows from the gravitational theory.

\paragraph{Average over the clock} With matter, the operators in $\mathcal{A}_L$ are relative to the clock at the left pode, whose reading is shifted by $\hH_L$. The operators that do not depend on this reading are the averages
\begin{equation}\label{eq:clock average}
\begin{aligned}
    \mathcal{T}[\hat w]&\equiv\lim_{T\to\infty}\frac{1}{2T}\int_{-T}^{T}\rmd t\;\rme^{\rmi\hH_Lt}\,\hat w\,\rme^{-\rmi\hH_Lt}~,\qquad \hat w\in\mathcal{A}_L~,\\
    \mathcal{T}[\hat w]\ket{\Omega}&=\lim_{T\to\infty}\frac{1}{2T}\int_{-T}^{T}\rmd t\;\rme^{\rmi(\hH_L-\hH_R)t}\,\hat w\ket{\Omega}=\mathbb{P}_0\,\hat w\ket{\Omega}~,
\end{aligned}
\end{equation}
where $\mathbb{P}_0$ is the projector on the states $\mathcal{H}_0$ without matter. The second line follows from $\hH_L\ket{\Omega}=\hH_R\ket{\Omega}$ and $[\hH_R,\hat w]=0$. Moreover, in the presence of matter $\hH_L$ and $\hH_R$ have a continuous joint spectrum, so only the states without matter, where $\hH_L=\hH_R$, contribute to the limit. Hence $\mathcal{T}[\hat w]$ is a function of $\hH_L$, the projection that we used in \eqref{eq:matter channel}. In the bulk, the average over the clock thus removes the particles and only leaves the length of the horizon.

\paragraph{Entropies relative to a QRF} The entropy of one side depends on the QRF relative to which its observables are defined. For the left side, the observables and their entropies are
\begin{equation}\label{eq:frames}
\begin{aligned}
    \text{common to all the frames:}&\qquad \qty{F(\hH_L)}~,&\qquad &S_{\theta_L}~,\\
    \text{relative to the right pode, without matter:}&\qquad \qty{\hH,\hn}~,&\qquad &0~,\\
    \text{relative to the clock at the left pode:}&\qquad \mathcal{A}_L~,&\qquad &S(\hrho_L)~.
\end{aligned}
\end{equation}
The first set of observables commutes with the reorientations of the QRFs, like the gauge-invariant observables that are supported in a region of a lattice gauge theory \cite{Araujo-Regado:2025ejs}. The entropy $S_{\theta_L}$ that it defines, \eqref{eq:cut entropies}, which reduces to \eqref{eq:bulk entropy} without matter, does not depend on the frame, as argued for horizons in \cite{DeVuyst:2024uvd}. In the second set, $\hH$ and the relative orientation $\hn$ generate all the operators on $\mathcal{H}_0$. The entropy defined with the trace on $\mathcal{H}_0$ therefore vanishes. Finally, the third entropy $S(\hrho_L)$ is defined with the operators in $\mathcal{A}_L$, which are dressed to the clock at the left pode. It is therefore an entropy relative to this clock, as in \cite{DeVuyst:2024pop,DeVuyst:2024uvd}, where different clocks lead to different algebras and entropies. For $\Tr\hrho_L=1$, the average $\mathcal{T}[\hrho_L]$ is the function $p_L(\theta)/\mu(\theta)$ of $\hH_L$, whose entropy is $S_{\theta_L}$, so that
\begin{equation}\label{eq:asymmetry}
    S_{\theta_L}-S(\hrho_L)=D_{\rm KL}\qty(\hrho_L\,\|\,\mathcal{T}[\hrho_L])\equiv\Tr\qty[\hrho_L\qty(\log\hrho_L-\log\mathcal{T}[\hrho_L])]\geq0~.
\end{equation}
This relation implies the bound \eqref{eq:cut bound}, and the difference between its two sides is the information about the state that is only accessible with matter operators. The same relation holds in a lattice gauge theory \cite{Araujo-Regado:2025ejs}. There, the average over the corner symmetry relates the entropy relative to a QRF to the entropy of the observables that are common to all the QRFs. The relative entropy in \eqref{eq:asymmetry} vanishes if the state does not depend on the reading of the clock. It therefore measures how well the state itself can serve as a reference for the time \cite{Vaccaro:2007drw,Gour:2009hng}. In the semiclassical limit \eqref{eq:heavy result} gives
\begin{equation}\label{eq:asymmetry wedge}
    D_{\rm KL}\qty(\hrho_L\,\|\,\mathcal{T}[\hrho_L])\simeq\max\qty{0\,,~S_{\theta_L}-S_{\theta_R}}~.
\end{equation}
The state of the left side can thus depend on the reading of the clock at leading order, but only if the particle is in the entanglement wedge of this side. As a result, the particle can serve as a time reference for at most one of the two sides at this order.

\section{Sine dilaton gravity and complex Liouville string perspectives}\label{sec:edge}
The density of edge modes of the cosmological horizon also appears in the two-dimensional theories that are dual to the DSSYK model. We first find the edge modes of sine dilaton gravity from its symplectic form, and compare their density with the area of its horizon (Sec.~\ref{ssec:symplectic}). We then relate this density to the modular S-matrix and the Dehn twists of complex Liouville string (Sec.~\ref{ssec:CLS}). The parameter $\lambda$ is that of the DSSYK model, and $\lambda=4\pi G_N$ relates the two-dimensional theories to dS$_3$ gravity.

\subsection{Sine dilaton gravity edge modes}\label{ssec:symplectic}
The path integral of sine dilaton gravity weighs the two-dimensional metric $g_{ab}$, with determinant $g$, and the dilaton $\Phi$ with \cite{Blommaert:2024ymv}
\begin{equation}\label{eq:sine dilaton}
    \exp\qty{\frac{1}{2\lambda}\qty[\int\rmd^2x\,\sqrt{g}\,\qty(\Phi R+2\sin\Phi)+2\oint\sqrt{h}\,\qty(\Phi K-\rmi\,\rme^{-\rmi\Phi/2})]}~.
\end{equation}
In this section, $g$ is thus not the edge field of Sec.~\ref{ssec:dS3}. Moreover, $R$ is the scalar curvature, and $h$ and $K$ are the induced metric and the extrinsic curvature of the asymptotic boundary. The last term is a counterterm that makes the action finite. The classical solutions are labeled by the value $\Phi_h=\theta$ of the dilaton at the horizon. This value determines the energy \eqref{eq:energy}. Consider now a slice between two points of the asymptotic boundary, which crosses the horizon. The value $\Phi_h$ is common to the two sides of the slice. The horizon is thus the natural entangling surface.

\paragraph{Symplectic form} Edge modes belong to the phase space of one part of the slice, which we now describe. In its first-order formulation, sine dilaton gravity is a Poisson sigma model, whose target coordinates are the dilaton and its two null derivatives $\nabla_\pm\Phi$ \cite{Blommaert:2023opb,Blommaert:2024ymv}. These coordinates are conjugate to the spin connection $\omega$ and to the null zweibein $e^\pm$, with $\rmd s^2=e^+e^-$ and $2\,\rmd\Phi=\nabla_+\Phi\,e^++\nabla_-\Phi\,e^-$. The complete slice is invariant under diffeomorphisms and local Lorentz transformations. However, one part of the slice is only invariant if the location of the entangling surface and a local Lorentz frame there are included as edge fields \cite{Donnelly:2016auv}. In the frame of the edge fields, the symplectic form of the part $\Sigma$ of the slice is
\begin{equation}\label{eq:sine dilaton symplectic}
    {~\begin{aligned}
    \boldsymbol{\Omega}_{\rm h}&=\frac1\lambda\int_\Sigma\qty[\delta\Phi\wedge\delta\omega+\tfrac12\,\delta(\nabla_-\Phi)\wedge\delta e^--\tfrac12\,\delta(\nabla_+\Phi)\wedge\delta e^+]\\
    &=\frac1\lambda\,\delta\Phi\wedge\delta\eta+\delta E(\Phi_h)\wedge\delta t~,\qquad \nabla_\pm\Phi=\rme^{\pm\eta}\sqrt{2\cos\Phi_h-2\cos\Phi}~.
    \end{aligned}~}
\end{equation}
The second line is the value of this symplectic form on the solutions. There, $\Phi$ is the dilaton at the entangling surface, and $\eta$ is the rapidity of the edge frame relative to the static one. Moreover, $t$ is the time between the boundary and the entangling surface, and $E(\Phi_h)=-\frac{2J}{\lambda}\cos\Phi_h$ is the energy \eqref{eq:energy} for small $\lambda$.

The first two variables in the second line of \eqref{eq:sine dilaton symplectic}, $\Phi$ and $\eta$, are the edge modes of sine dilaton gravity. The dilaton at the entangling surface has the role of the area, and it is conjugate to the boost angle of the frame. The same holds at the cosmological horizon, at a black hole horizon \cite{Carlip:1993sa,Varrin:2026yfb}, in JT gravity \cite{Chandrasekaran:2026gvk}, and at a general entangling surface \cite{Donnelly:2016auv,Speranza:2017gxd}. The contribution of these edge modes cancels when the two parts are glued. In contrast, the contribution of the other two variables, $E$ and $t$, remains and gives the symplectic form of the complete slice \cite{Blommaert:2024ymv}. At the horizon $\Phi=\Phi_h$, and the two contributions combine into
\begin{equation}\label{eq:sine dilaton horizon cut}
    \boldsymbol{\Omega}_{\rm h}=\frac1\lambda\,\delta\Phi_h\wedge\delta\qty(\eta+2Jt\sin\Phi_h)~.
\end{equation}
The time translations thus act at the horizon as boosts, with rapidity $2Jt\sin\Phi_h$. For $\Phi_h=\theta$ and $\lambda=4\pi G_N$ this is the symplectic form \eqref{eq:slice symplectic} of the cosmological horizon.

\paragraph{Corner symmetry} The transformations that only act on the edge fields form the corner symmetry. Its charges are the values of the target coordinates at the entangling surface. By \eqref{eq:sine dilaton symplectic} their brackets are those of the target space \cite{Fan:2021bwt},
\begin{equation}\label{eq:corner sine dilaton}
\begin{aligned}
    &\qty{\Phi,\nabla_\pm\Phi}=\mp\lambda\,\nabla_\pm\Phi~,\qquad \qty{\nabla_+\Phi,\nabla_-\Phi}=2\lambda\sin\Phi~,\\
    &\nabla_+\Phi\,\nabla_-\Phi+2\cos\Phi=2\cos\Phi_h~.
\end{aligned}
\end{equation}
The dilaton thus generates boosts, and $\nabla_\pm\Phi$ generate the displacements of the entangling surface in the two null directions. The function in the second line commutes with all these charges, and only depends on the dilaton at the horizon. For $\Phi\ll1$, \eqref{eq:corner sine dilaton} reduces to the algebra of SL$(2,\mathbb{R})$, the corner symmetry of JT gravity. For a dilaton potential $\sinh\Phi$, the quantization of the analogous brackets gives the quantum group of Liouville gravity \cite{Fan:2021bwt}. Similarly, the brackets \eqref{eq:corner sine dilaton} are the classical limit of the quantum algebra \eqref{eq:corner quantum group}, with $\hat K\to\rme^{\rmi\Phi}$ and $\hat L_\pm\to\nabla_\pm\Phi$. In this limit, the charge $s$ of edge modes is the value of the dilaton at the entangling surface. Accordingly, the rapidity $\eta$ is $\lambda\hat m$, up to the sign and the choice of the static frame. At the horizon, $\nabla_\pm\Phi=0$ and $s=\pm\Phi_h$, which is \eqref{eq:boost charge}. The dilaton at the entangling surface and its null derivatives thus have the role of the length of the entangling surface and its null derivatives in \eqref{eq:cut charges}.

\paragraph{Area of the horizon} We now compare the density of edge modes with the area. Suppose that the hole of Fig.~\ref{fig:factorization}(b) is closed by a disk. The disk contributes $4\pi$ to $\int\rmd^2x\sqrt gR+2\oint\sqrt hK$, whatever its size. By \eqref{eq:sine dilaton}, the disk thus weighs the path integral with
\begin{equation}\label{eq:gauss bonnet}
    \exp\qty{\frac{4\pi\Phi_h}{2\lambda}}=\rme^{S_{\rm BH}(\Phi_h)}~,\qquad S_{\rm BH}(\Phi_h)\equiv\frac{2\pi\Phi_h}{\lambda}~.
\end{equation}
Here $S_{\rm BH}$ is the Bekenstein-Hawking entropy of sine dilaton gravity. For $\lambda=4\pi G_N$ it is the GH entropy of a horizon of length $2\Phi_h$. By \eqref{eq:log mu dS} with $\theta=\Phi_h$, the density of edge modes contains this area term, as argued in general in \cite{Donnelly:2016auv}. However, it also contains the term $-2\Phi_h^2/\lambda$, which is of the same order. In sine dilaton gravity, this quadratic term reflects the gauging of the shift $\Phi\to\Phi+2\pi$ \cite{Blommaert:2024whf}. The shift is the counterpart of the first transformation in \eqref{eq:gauge images}, which adds $2\pi$ to $\theta$. The hole is therefore not closed by a disk in the DSSYK model, and \eqref{eq:gauss bonnet} is not a derivation of the density of edge modes. At low energies, in contrast, the quadratic term is negligible, and the density of edge modes becomes that of JT gravity, \eqref{eq:short horizons}.

\subsection{Complex Liouville string edge modes}\label{ssec:CLS}
\paragraph{Horizon value of the dilaton as a Liouville momentum} In conformal gauge, $g_{ab}=\rme^{2\rho}\delta_{ab}$, the bulk term of \eqref{eq:sine dilaton} separates into two Liouville fields \cite{Verlinde:2024zrh,Collier:2024kmo,Blommaert:2025eps},
\begin{equation}\label{eq:CLS action}
\begin{aligned}
    \frac{1}{2\lambda}\int\rmd^2x\sqrt g\,\qty(\Phi R+2\sin\Phi)&=\sum_{\pm}\frac{\pm\rmi}{2\lambda}\int\rmd^2x\,\qty[(\partial\varphi_\pm)^2+\rme^{2\varphi_\pm}]~,\\
    \varphi_\pm&\equiv\rho\mp\frac{\rmi}{2}\Phi~,
\end{aligned}
\end{equation}
up to boundary terms. Comparing with the exponent $-\frac{1}{4\pi b_\pm^2}\int\rmd^2x\,(\partial\varphi_\pm)^2$ of the Liouville path integral, their couplings and central charges are
\begin{equation}\label{eq:central charges}
\begin{aligned}
    b_\pm^2&=\pm\frac{\rmi\lambda}{2\pi}~,\\
    c_\pm&=1+6\qty(b_\pm+b_\pm^{-1})^2=13\pm6\rmi\qty(\frac{\lambda}{2\pi}-\frac{2\pi}{\lambda})~,\qquad c_++c_-=26~,
\end{aligned}
\end{equation}
as in complex Liouville string \cite{Collier:2024kmo}. For $\lambda=4\pi G_N$, the imaginary part of $c_\pm$ is $\mp\frac{3}{G_N}$ at leading order. This is twice the value for a single connection of dS$_3$ gravity \cite{Blommaert:2026oqd}, because $A$ and $\bar A$ contribute equally to zero modes. In \cite{Blommaert:2025eps} the field $\varphi_+$ reproduces the partition function of the DSSYK model, and $\varphi_-$ serves as a clock. A boundary with fixed cosmological constant for $\varphi_+$ is labeled by a momentum $P$, and the constant is proportional to $\cosh(2\pi bP)$ with $b\equiv b_+$. This constant matches the energy \eqref{eq:energy} for
\begin{equation}\label{eq:momentum}
    P=\frac{\rmi\theta}{2\pi b}~,\qquad E(\theta)=-\frac{2J}{\sqrt{\lambda(1-q)}}\,\cosh(2\pi bP)~,\qquad \rme^{2\pi\rmi b^2}=q~.
\end{equation}
The horizon value of the dilaton is thus a Liouville momentum. Accordingly, in complex Liouville string the corner symmetry is the quantum algebra of the field $\varphi_+$, whose deformation parameter is $q$.

\paragraph{Density of edge modes} In AdS$_3$ gravity, the shrinkable boundary condition fixes the density of edge modes of each chiral sector. This density is the modular S-matrix element $S_{\mathbb{1}P}$ between the vacuum and the momentum $P$, which is the Plancherel measure of the quantum group \cite{Mertens:2022ujr}. For the complex coupling \eqref{eq:central charges}, the S-matrix element is
\begin{equation}\label{eq:S CLS}
    S_{\mathbb{1}P}\propto\sinh(2\pi bP)\,\sinh(2\pi b^{-1}P)=\rmi\,\sin\theta\,\sinh\frac{2\pi\theta}{\lambda}~,
\end{equation}
the product that appears in each term of \eqref{eq:mu modular}. The remaining factors in \eqref{eq:mu modular} are Dehn twists. A twist multiplies the character of momentum $P$ by $\rme^{2\pi\rmi P^2}$, up to a phase that depends on the central charge only \cite{Collier:2023cyw}. Since $P^2=\rmi\theta^2/(2\pi\lambda)$ is imaginary, the twist acts on the density of edge modes as a Gaussian. With $P_j\equiv\rmi\theta_j/(2\pi b)$, and with the momentum $P_{\mathbb{1}}\equiv\frac{\rmi}{2}(b+b^{-1})$ of the vacuum, \eqref{eq:mu modular} is
\begin{equation}\label{eq:mu CLS}
    \mu(\theta)=\sqrt{\frac{8}{\pi\lambda}}\;\underbrace{\rme^{\rmi\pi P_{\mathbb{1}}^2}}_{\text{half twist}}\;\sum_{j\in\mathbb{Z}}\;\underbrace{\sinh(2\pi bP_j)\,\sinh(2\pi b^{-1}P_j)}_{\text{S-matrix element}}\;\underbrace{\rme^{4\pi\rmi P_j^2}}_{\text{double twist}}~.
\end{equation}
In complex Liouville string, the density of edge modes of the field $\varphi_+$ is thus that of one chiral sector of AdS$_3$ gravity, continued to complex central charge, with two modifications. The first one is a double Dehn twist, and the second one is a sum over the images $\theta_j$ that makes the density periodic in $\theta$. Moreover, with $S$ and $T$ the matrices of the modular transformations, \eqref{eq:mu CLS} contains the first factors of $T^{1/2}ST^2ST^{1/2}$, the matrix that defines crosscap states. At leading order, the logarithm of the S-matrix element is
\begin{equation}\label{eq:GH}
    \log\abs{S_{\mathbb{1}P}}\eqlambda\frac{2\pi\theta}{\lambda}=\frac{2\theta}{4G_N}~,
\end{equation}
the GH entropy. In AdS$_3$ gravity, the logarithm of the same element is a topological entanglement entropy, and reproduces the Bekenstein-Hawking entropy of the black hole \cite{McGough:2013gka,Balasubramanian:2026vlr}. In our case this is only a formal analogy, because the group is not compact and the central charge is complex.

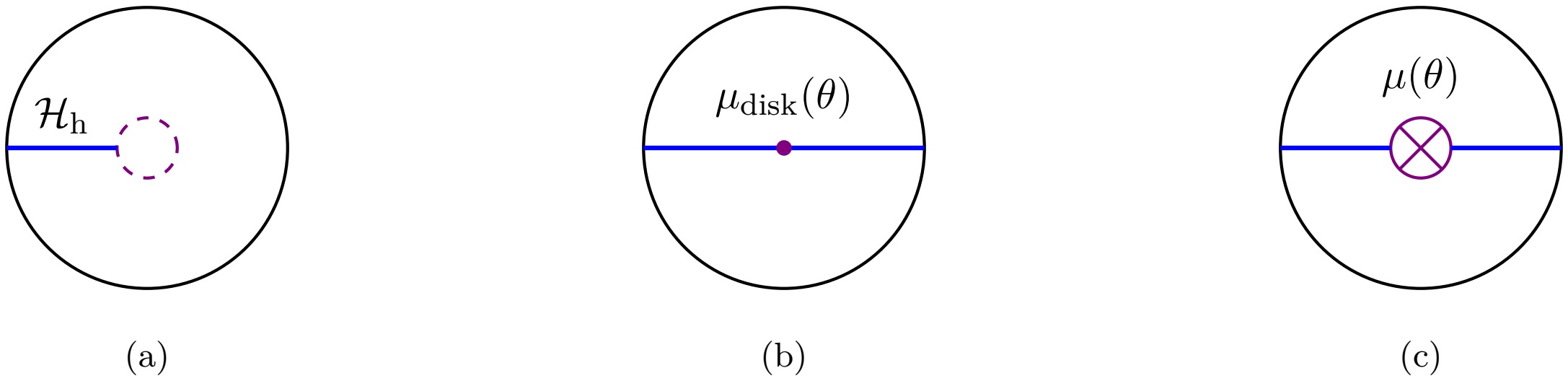
\begin{figure}[t]
    \centering
    \subfloat[]{\begin{tikzpicture}[scale=0.92]
    \useasboundingbox (-2.1,-1.7) rectangle (2.1,1.7);
    \draw[thick] (0,0) circle (1.4); \draw[violet,thick,dashed] (0,0) circle (0.3);
    \draw[blue,very thick] (-1.4,0)--(-0.3,0);
    \node[above] at (-0.85,0) {$\mathcal{H}_{\rm h}$};
    \end{tikzpicture}}\hfill
    \subfloat[]{\begin{tikzpicture}[scale=0.92]
    \useasboundingbox (-2.1,-1.7) rectangle (2.1,1.7);
    \draw[thick] (0,0) circle (1.4);
    \draw[blue,very thick] (-1.4,0)--(1.4,0); \fill[violet] (0,0) circle (2.2pt);
    \node at (0,0.5) {$\mu_{\rm disk}(\theta)$};
    \end{tikzpicture}}\hfill
    \subfloat[]{\begin{tikzpicture}[scale=0.92]
    \useasboundingbox (-2.1,-1.7) rectangle (2.1,1.7);
    \draw[thick] (0,0) circle (1.4); \draw[violet,thick] (0,0) circle (0.3);
    \draw[violet,thick] (-0.212,-0.212)--(0.212,0.212); \draw[violet,thick] (-0.212,0.212)--(0.212,-0.212);
    \draw[blue,very thick] (-1.4,0)--(-0.3,0); \draw[blue,very thick] (0.3,0)--(1.4,0);
    \node at (0,0.7) {$\mu(\theta)$};
    \end{tikzpicture}}
    \caption{(a) The trace over the Hilbert space $\mathcal{H}_{\rm h}$ of one part of the slice (blue) leaves a hole at the horizon (violet, dashed). (b) Closing the hole with a disk, whose center is the horizon (violet), gives the density $\mu_{\rm disk}(\theta)$ in \eqref{eq:closings}. (c) A crosscap (violet, crossed circle) for the field $\varphi_+$ gives the density $\mu(\theta)$ of the DSSYK model.}
    \label{fig:closing}
\end{figure}

\paragraph{Closing the hole} The modular S-matrix element and the Dehn twists determine the geometry that is implicit in \eqref{eq:shrinkable}. Let $\ket{\theta}_\varphi$ be the state of $\varphi_+$ with momentum $P(\theta)$. The density of edge modes is the overlap of $\ket{\theta}_\varphi$ with the state that a circle around the hole carries. If the hole is filled with a disk, this second state is the vacuum. If $\varphi_+$ instead obeys crosscap boundary conditions, it is the vacuum after a double twist \cite{Blommaert:2025eps} (Fig.~\ref{fig:closing}),
\begin{equation}\label{eq:closings}
\begin{aligned}
    \text{disk:}&\qquad\ket{\mathbb{1}}_\varphi~,&\qquad \mu_{\rm disk}(\theta)&\propto\sin\theta\,\sinh\frac{2\pi\theta}{\lambda}~,\\
    \text{crosscap:}&\qquad T^2\ket{\mathbb{1}}_\varphi~,&\qquad \mu(\theta)&\propto\sum_{j\in\mathbb{Z}}\sin\theta_j\,\sinh\frac{2\pi\theta_j}{\lambda}\,\rme^{-\frac{2\theta_j^2}{\lambda}}~.
\end{aligned}
\end{equation}
The disk gives the density of states of the matrix integral dual to complex Liouville string \cite{Collier:2024lys}, and the crosscap gives that of the DSSYK model \cite{Blommaert:2025eps}. The crosscap is not a property of the two-dimensional metric, because $\varphi_-$ obeys different boundary conditions \cite{Blommaert:2025eps}. In dS$_3$ gravity, the double twist is the effect of the minimal length of the slice on one of the two connections (App.~\ref{app:proposals}). By \eqref{eq:slice norm} and \eqref{eq:cyclic weight}, the edge wavefunctions and the matter operators of the DSSYK model select $\mu(\theta)$ and exclude $\mu_{\rm disk}(\theta)$. At leading order, the logarithm of $\mu_{\rm disk}(\theta)$ is the area term, which grows up to $\theta=\pi$. In contrast, the Dehn twists add the quadratic term, so that $\mu(\theta)$ is largest at $\theta=\frac\pi2$, the center of the spectrum.

\section{A microscopic perspective on gravitational edge modes}\label{ssec:EE Physical}
The DSSYK model describes averages over the couplings, and its trace only determines ratios between numbers of edge modes. Before the average, in contrast, two copies of the SYK model have an entanglement entropy, which counts energy eigenstates. In this section we show that this entanglement entropy agrees with the algebraic entropy of the DSSYK model in the double-scaling limit, up to a constant. This result also holds for states with matter. In the SYK models, a finite number of energy eigenstates thus takes the place of edge modes. We then use the spectrum of the SYK model to find a microscopic argument for the difference between the edge-mode entropy and the GH entropy (Sec.~\ref{ssec:comparison}).

\subsection{Choi states for a pair of SYK models}\label{ssec:choi}
Consider two decoupled copies of the SYK model with the same couplings. Their maximally entangled state is the thermofield double (TFD) state at infinite temperature,
\begin{equation}\label{eq:SYK D}
    |{\rm TFD}_\infty)\equiv 2^{-N/4}\sum_n\ket{E_n}\otimes\ket{E_n}~,\qquad \hH_{\rm SYK}\ket{E_n}=E_n\ket{E_n}~.
\end{equation}
It is normalized to $({\rm TFD}_\infty|{\rm TFD}_\infty)=\tr\mathbb{1}=1$. Let $f_{\rm SYK}$ be an operator of one copy, a function of $\hH_{\rm SYK}$ and $\hmO_{\rm SYK}$. With this operator, we define the \emph{Choi state}
\begin{equation}\label{eq:f def}
    |\psi_{\rm SYK})\equiv \left(f_{\rm SYK}\otimes\mathbb{1}\right)|{\rm TFD}_\infty)~.
\end{equation}
It is the image of the chord state $f\ket{\Omega}$ in the pair of SYK models. For example, for $f_{\rm SYK}=\rme^{-\beta_L\hH_{\rm SYK}/2}\,\hmO_{\rm SYK}\,\rme^{-\beta_R\hH_{\rm SYK}/2}$ it is a partially entangled thermal state (PETS) \cite{Goel:2018ubv}. The entanglement entropies of these states were obtained from expectation values in $\ket{\Omega}$ in \cite{Goel:2023svz,Dong:2026ewd}.\footnote{See \cite{Lin:2022rbf,Rajgadia:2026ask} for other relations between chord states and states of the SYK model, \cite{Xu:2024hoc} for the modular structure of the state $\ket{\Omega}$, and \cite{Okuyama:2023byh,Cao:2025pir,Rajgadia:2026ask,Aguilar-Gutierrez:2026nmd} for single-sided black holes in the DSSYK model.} The overlaps of Choi states and the reduced density matrix of the left copy are
\begin{equation}\label{eq:choi overlap}
\begin{aligned}
    (\psi_{g}|\psi_{f})&=\tr[g^\dagger_{\rm SYK} f_{\rm SYK}]~,\\
    \hat{\rho}^L_{\rm SYK}&=2^{-N/2}\,\hrho_{\rm SYK}~,\qquad \hrho_{\rm SYK}\equiv f_{\rm SYK}f_{\rm SYK}^\dagger~.
\end{aligned}
\end{equation}
The entanglement entropy between the copies, for fixed couplings, is therefore
\begin{equation}\label{eq:physical EE}
\begin{aligned}
    S^{\rm (ent)}_{\rm SYK}&=\frac{N}{2}\log2+S_{\rm SYK}~,\\
    S_{\rm SYK}&\equiv\log\qty(\tr\,\hrho_{\rm SYK})-\frac{\tr[\hrho_{\rm SYK}\log\hrho_{\rm SYK}]}{\tr[\hrho_{\rm SYK}]}~.
\end{aligned}
\end{equation}
Here the normalized trace measures the entanglement relative to the maximally entangled state, as the type II$_1$ trace does relative to $\ket{\Omega}$. After the average over the couplings, we consider the \emph{quenched} entropy $\overline{S_{\rm SYK}}$ and the \emph{annealed} one,
\begin{equation}\label{eq:annealed SYK entropy}
    S_{\rm annealed}\equiv\log\qty(\overline{\tr\,\hrho_{\rm SYK}})-\frac{\overline{\tr[\hrho_{\rm SYK}\log\hrho_{\rm SYK}]}}{\overline{\tr[\hrho_{\rm SYK}]}}~.
\end{equation}

\subsection{Double-scaling limit of the entanglement entropy}\label{ssec:DS entropy}
To take the double-scaling limit, we assume the chord rule \eqref{eq:relation physical chord}. We also assume that the normalized traces of words in $\hH_{\rm SYK}$ and $\hmO_{\rm SYK}$ are self-averaging, with variances suppressed by inverse powers of $\binom{N}{p}$ \cite{Berkooz:2020fvm,Dong:2026ewd}. Let first $f_{\rm SYK}$ be a polynomial in $\hH_{\rm SYK}$ and $\hmO_{\rm SYK}$, and $f$ the corresponding chord operator. The spectral distribution $\nu_N$ of the positive operator $\hrho_{\rm SYK}$ with respect to $\tr$ is a probability measure on $[0,\infty)$. Its moments converge in probability to \cite{Berkooz:2018jqr,Berkooz:2018qkz,Lin:2022rbf}
\begin{equation}\label{eq:relation density matrices}
    \lim_{\rm DS}\tr[\hrho_{\rm SYK}^{k}]=\bra{\Omega}\hrho^k\ket{\Omega}=\Tr[\hrho^k]~,\qquad \hrho=ff^\dagger\in\mathcal{A}_L~,
\end{equation}
the moments of the spectral distribution $\nu$ of $\hrho$ in the tracial state. Since $\hH_L$ and $\hmO^L_\Delta$ are bounded, $\nu$ has compact support and is determined by its moments, so $\nu_N\to\nu$ weakly. The expectation values of $x\log x$ and of $x^\alpha$ converge as well, because these functions grow more slowly than a sufficiently high power of $x$, whose expectation value stays bounded. Moreover, rare realizations do not contribute to the quenched average. The reason is that $S_{\rm SYK}$ lies between $-\frac N2\log2$ and zero, whereas the probability of a deviation from the limit decreases faster than any power of $N$. Therefore,
\begin{equation}\label{eq:main result entropy}
    {~\begin{aligned}
    &\lim_{\rm DS}S_{\rm annealed}=\lim_{\rm DS}\overline{S_{\rm SYK}}=S(\hrho)~,\\
    &S(\hrho)=\log\bra{\Omega}\hrho\ket{\Omega}-\frac{\bra{\Omega}\hrho\log\hrho\ket{\Omega}}{\bra{\Omega}\hrho\ket{\Omega}}~,\qquad \hrho=ff^\dagger\in\mathcal{A}_L~,
    \end{aligned}~}
\end{equation}
which is the algebraic entanglement entropy \eqref{eq:algebraic entropy} of $f\ket{\Omega}$. This result extends to exponentials $\rme^{-\tau\hH_{\rm SYK}}$ in $f_{\rm SYK}$. Since $\abs{\tr(\psi_{I_1}\cdots\psi_{I_m})}\leq1$, the averaged trace of a word with $2k$ Hamiltonians and $2m$ matter operators is at most $(2k-1)!!\,(2m-1)!!\,(J^2/\lambda)^k$. The power series of the exponentials can thus be truncated with an error that is uniform in $N$. Finally, the R\'enyi entropies with $\alpha>0$ converge in the same way,
\begin{equation}\label{eq:Renyi holo}
    \lim_{\rm DS}\,\frac{1}{1-\alpha}\log\frac{\overline{\tr[\hrho_{\rm SYK}^\alpha]}}{\qty(\overline{\tr[\hrho_{\rm SYK}]})^\alpha}=S_\alpha(\hrho)~.
\end{equation}
Quenched and annealed entropies thus agree at leading order, and the difference between the averaging prescriptions \cite{Antonini:2025rmr} is in the connected contributions. 

As an example, for $f_{\rm SYK}=\rme^{-\beta_L\hH_{\rm SYK}/2}\,\hmO_{\rm SYK}\,\rme^{-\beta_R\hH_{\rm SYK}/2}$, corresponding to PETS \cite{Goel:2018ubv}, we have that
\begin{equation}\label{eq:rho SYK PETS}
\begin{aligned}
    \hrho_{\rm SYK}&=\rme^{-\frac{\beta_L}{2}\hH_{\rm SYK}}\,\hmO_{\rm SYK}\,\rme^{-{\beta_R}\hH_{\rm SYK}}\,\hmO_{\rm SYK}\,\rme^{-\frac{\beta_L}{2}\hH_{\rm SYK}}~,\\
    \lim_{\rm DS}\overline{\tr\hrho_{\rm SYK}}&=Z_\Delta(\beta_L,\beta_R)~,
\end{aligned}
\end{equation}
and by \eqref{eq:main result entropy}, $S_{\rm SYK}$ converges to the algebraic entropy of the one-particle HH state \eqref{eq:one particle HH state}.\footnote{The moments of its density matrix \eqref{eq:one particle rho} are \cite{Goel:2023svz,Dong:2026ewd}
\begin{equation}\label{eq:new expression rho n}
    \Tr\hrho_L^\alpha=\bra{\Omega}\qty(\hmO_\Delta^L\,\rme^{-\beta_R\hH_L}\,\hmO^L_\Delta\,\rme^{-\beta_L\hH_L})^\alpha\ket{\Omega}~.
\end{equation}}

\subsection{Connection with the edge-mode entropy}\label{ssec:comparison}
For a state without matter, \eqref{eq:bulk choi} and the Choi state have the same form,
\begin{equation}\label{eq:comparison}
\begin{aligned}
    \text{SYK models:}&\qquad 2^{-N/4}\sum_nf_e(E_n)\ket{E_n}\otimes\ket{E_n}~,\\
    \text{bulk:}&\qquad \int_0^\pi\rmd\theta\int_{-\pi}^\pi\rmd s\,f_e(E(\theta))\ket{\theta,s}\otimes\ket{\theta,s}~,
\end{aligned}
\end{equation}
where $E_n$ and $E(\theta)$ are the eigenvalues of $\hH_{\rm SYK}$ and $\hH_{\rm bulk}$. The density matrices of one side are $f_e(\hH_{\rm SYK})^2$ and $f_e(\hH_{\rm bulk})^2$. The density of edge modes is therefore the fraction of energy eigenstates in the double-scaling limit,
\begin{equation}\label{eq:fraction}
    \#\qty{E_n~:~\theta<\theta(E_n)<\theta+\rmd\theta}=2^{N/2}\,\mu(\theta)\,\rmd\theta~.
\end{equation}
This statement concerns the SYK models, whose relation with dS$_3$ gravity only holds for quantities that are averaged over the couplings. The constant $\frac N2\log2$ in \eqref{eq:physical EE} is the logarithm of the total number of eigenstates. The regularized trace over edge modes does not contain this constant. In dS$_3$ gravity, it corresponds to the normalization of the trace, an additive constant in \eqref{eq:log mu dS}.

\paragraph{Comparison of the descriptions} Table~\ref{tab:dictionary} compares the edge modes of dS$_3$ gravity (Sec.~\ref{sec:edge dS}) with their counterparts in sine dilaton gravity and complex Liouville string (Sec.~\ref{sec:edge}), in the DSSYK model and in the pair of SYK models. The density $\mu(\theta)$ is the same function in all of them, but it has a different origin in each description.

\begin{table}[t]
    \centering
    \renewcommand{\arraystretch}{1.3}
    \footnotesize\begin{tabular}{L{1.5cm}L{2.75cm}L{2.55cm}L{2.45cm}L{2.0cm}L{1.55cm}}\toprule[1.5pt]
    &\textbf{dS$_3$ gravity}&\textbf{Sine dilaton gravity}&\textbf{Complex Liouville string}&\textbf{DSSYK model}&\textbf{Two SYK models}\\\midrule[1.5pt]
    \multicolumn{6}{l}{\emph{Complete slice}}\\\hline
    $\theta$&Half of the length of the horizon&Dilaton at the horizon, $\Phi_h=\theta$&Momentum $P$ \eqref{eq:momentum}&Energy $E(\theta)$ \eqref{eq:energy}&Energy $E_n$\\\hline
    $n$&Length of the slice, $4\pi G_N\,n$&Length of the slice&Zero mode conjugate to $P$&Number of chords&--\\\midrule[1.5pt]
    \multicolumn{6}{l}{\emph{One part of the slice}}\\\hline
    Edge modes&Location and local Lorentz frame of the horizon \eqref{eq:horizon location}&Location and local Lorentz frame of the entangling surface \eqref{eq:sine dilaton symplectic}&Zero mode of $\varphi_+$ on one side of the entangling surface&Number $n_1$ of chords in one of two groups&Energy eigenstates of one copy\\\hline
    Charge $s$&Boost charge $\frac{s}{4\pi G_N}$&Dilaton $\Phi$ at the entangling surface&Label of the states in the representation $P$&Conjugate to $n_1$&--\\\hline
    Corner symmetry&Algebra of the length of the entangling surface and its null derivatives \eqref{eq:cut charges}&Algebra of $\Phi$ and $\nabla_\pm\Phi$ at the entangling surface \eqref{eq:corner sine dilaton}&Quantum algebra of $\varphi_+$&Quantum algebra, with chord states as singlets&--\\\midrule[1.5pt]
    \multicolumn{6}{l}{\emph{Trace over one part of the slice}}\\\hline
    Definition&Cyclicity with a particle \eqref{eq:cyclic weight}&Path integral over a disk with a hole \eqref{eq:shrinkable}&Crosscap state \eqref{eq:closings}&Expectation value in $\ket{\Omega}$ \eqref{eq:algebra trace}&Normalized trace of one copy\\\hline
    Density $\mu(\theta)$&Area term and minimal length \eqref{eq:log mu dS}&Area term \eqref{eq:gauss bonnet} and gauging of $\Phi\to\Phi+2\pi$&Modular S-matrix element and double Dehn twist \eqref{eq:mu CLS}&Distribution of the energy in $\ket{\Omega}$ \eqref{eq:norm theta}&Fraction of energy eigenstates \eqref{eq:fraction}\\\bottomrule[1.5pt]
    \end{tabular}
    \caption{Edge modes of the cosmological horizon and their counterparts in the other descriptions. The rows describe the complete slice, one of its two parts, and the trace over one part. All the descriptions have the same parameter $q$, with $\lambda=4\pi G_N$. In the pair of SYK models, each energy eigenstate of one copy has a single partner in the other copy \eqref{eq:comparison}, so there is no charge $s$.}
    \label{tab:dictionary}
\end{table}

\paragraph{Equal energies} For a state without matter, $f_{\rm SYK}=f_e(\hH_{\rm SYK})$, so the two copies have the same energy in the Choi state,
\begin{equation}\label{eq:states constraint}
    \left(\hH_{\rm SYK}\otimes \mathbb{1}-\mathbb{1}\otimes\hH_{\rm SYK}\right)|\psi_{\rm SYK})=0~.
\end{equation}
Conversely, every solution of this constraint is a Choi state without matter, up to the generators of discrete symmetries that make the spectrum degenerate for some $N$ and $p$ \cite{Cotler:2016fpe}. In the bulk, the energy is a function of the length of the horizon, so the constraint states that the two sides of a slice share their horizon. The observables of one side alone therefore cannot distinguish a superposition of horizons with different lengths from a classical mixture of them. In the pair of SYK models, the relative phases of the superposition can only be observed with operators that act on both copies, because the density matrix of each copy does not depend on them.

The constraint \eqref{eq:states constraint} also defines the Narovlansky-Verlinde model \cite{Narovlansky:2023lfz}, but with a different meaning in dS$_3$ gravity. There, the two copies describe the connections $A$ and $\bar A$, and the constraint selects the horizons without rotation \cite{Blommaert:2025eps,Blommaert:2026oqd}. A pair of SYK models with equal energies can thus represent two different divisions of the bulk theory, into the two sides of a horizon or into the two connections. The entanglement entropy between the copies is the edge-mode entropy of the horizon only in the first case.

\paragraph{Microscopic meaning of the edge-mode entropy} The Hilbert space of two SYK models is a tensor product. The entanglement entropy between them is therefore defined without edge modes, and counts a finite number of energy eigenstates. In the bulk, in contrast, a slice can only be divided with edge modes, and there are infinitely many of them for each $\theta$. By \eqref{eq:physical EE} and \eqref{eq:main result entropy}, this entanglement entropy nevertheless agrees with the edge-mode entropy \eqref{eq:bulk entropy} in the double-scaling limit, up to the constant $\frac N2\log2$. Edge modes at a given $\theta$ are thus the bulk counterpart of the energy eigenstates of one SYK model with energies close to $E(\theta)$.

This gives a microscopic interpretation to the edge-mode entropy \eqref{eq:log mu dS}. Consider the TFD state at a finite temperature, $f_{\rm SYK}=\rme^{-\beta\hH_{\rm SYK}/2}$. For small $\lambda$, the corresponding slice has a horizon whose length $2\theta$ solves \eqref{eq:smoothness}, up to fluctuations of order $\sqrt\lambda$. The Shannon entropy in \eqref{eq:bulk entropy} is then negligible. By \eqref{eq:physical EE}, \eqref{eq:main result entropy} and \eqref{eq:log mu dS}, the entanglement entropy between the two SYK models, averaged over the couplings, becomes
\begin{equation}\label{eq:SYK horizon entropy}
\begin{aligned}
    \overline{S^{\rm (ent)}_{\rm SYK}}&\simeq\frac N2\log2+S_{\rm GH}(\theta)-\frac{\theta^2}{2\pi G_N}-\frac{\pi}{8G_N}\\
    &=\frac N2\log2-\frac{N}{4p^2}\,(\pi-2\theta)^2~.
\end{aligned}
\end{equation}
The second line follows from $4\pi G_N=2p^2/N$, and is the known thermal entropy of the SYK model for large $p$ \cite{Maldacena:2016hyu}. The GH entropy is thus only one of the terms in the logarithm of the number of eigenstates around $\theta$.

The SYK model also shows why this number is not the exponential of the GH entropy. The couplings $J_I$ and $-J_I$ in \eqref{eq:SYK Hamiltonian} have the same probability, so the averaged spectrum is symmetric under a change of sign of the energy. The average numbers of eigenstates around $\theta$ and around $\pi-\theta$ are therefore equal. For this reason, they cannot grow with the length of the horizon up to empty dS$_3$ space, unlike the exponential of the GH entropy. In the bulk, the counterpart of this symmetry is the reflection \eqref{eq:spectrum symmetry}. The length \eqref{eq:length} of the slice, which has a minimal value, is invariant under the reflection. In contrast, the length $\ell'$ in \eqref{eq:continuous}, which leads to the GH entropy, is not. Of the two quantizations in Sec.~\ref{ssec:framing}, only the one with a minimal length is thus compatible with the spectrum of the SYK model.

\section{Discussion}\label{sec:disc}
To summarize, we have found a correspondence between the trace over the edge modes on one side of a cosmological horizon in dS$_3$ gravity and the trace of the DSSYK model. The derivation starts from a slice between the podes of two static patches, with a point mass at each pode. It does not assume a relation between dS$_3$ gravity and the DSSYK model. Since the length of the slice is discrete, \eqref{eq:quantized length}, its quantum states correspond to the chord states of the DSSYK model, with $\lambda=4\pi G_N$. These states are gauge invariant and do not contain edge modes. Instead, edge modes appear when the slice is divided at the horizon. They are QRFs that encode the location of the entangling surface relative to the pode and a local Lorentz frame there. The complete slice, in contrast, only depends on the relative orientation of the frames at the two podes, which is given by the length of the slice. In the symplectic form of one part of the slice, \eqref{eq:horizon symplectic} or \eqref{eq:sine dilaton symplectic}, the location and the frame are canonically conjugate, like the area and the boost angle of a surface in higher dimensions \cite{Carlip:1993sa,Donnelly:2016auv}.

In dS$_3$ gravity, the edge field takes values in SL$(2,\mathbb{C})$ and has a current algebra as its corner symmetry. However, the trace of the DSSYK model only retains the zero modes of the edge field. Since the boosts that act on these zero modes have discrete rapidities, their charges do not form a Lie algebra but the quantum group U$_q(\mathfrak{sl}_2)$ with $q=\rme^{-4\pi G_N}$, \eqref{eq:corner quantum group}. The quantum algebra that was known from the DSSYK model thus corresponds to the corner symmetry of a cosmological horizon. The Hamiltonian of the DSSYK model corresponds to its Casimir, and chord states to its singlets. This is the reason why the trace of the DSSYK model counts degrees of freedom that are absent from the chord Hilbert space.

We then derived the edge-mode density $\mu(\theta)$ in \eqref{eq:cyclic weight}. Without matter, the trace over the edge modes of one side is only defined up to a weight that depends on $\theta$. With matter, in contrast, this trace is only cyclic if the weight is $\mu(\theta)$, up to its normalization. Moreover, every horizon of a slice with matter is a possible entangling surface. The edge-mode entropies associated with these bipartitions bound the algebraic entropy for any $G_N$, \eqref{eq:cut bound}. For one particle, the algebraic entropy is semiclassically the smaller of the two edge-mode entropies, \eqref{eq:heavy result}. It is thus a minimum over the horizons of a slice, as in the prescription of \cite{Ryu:2006bv,Engelhardt:2014gca}, with the edge-mode entropy in the place of the area. Unlike the derivation of \cite{Dong:2026ewd}, ours does not use the replica trick, and it includes the backreaction of the particle on both horizons. If particles instead cross a horizon, they displace it, and the commutator \eqref{eq:horizon commutator} of these displacements gives their scattering phase. The zero mode of the displacement, which is the one that the trace counts, is the origin of anti-scrambling at first order in $G_N$, \eqref{eq:anti scrambling}.

Finally, in the double-scaling limit, the entanglement entropy between two SYK models agrees with the algebraic entropy of the DSSYK model, if it is defined relative to their maximally entangled state, \eqref{eq:main result entropy}. In the SYK models, the energy eigenstates in a small window thus take the place of the edge modes at a given $\theta$. Their average number is the same for $\theta$ and $\pi-\theta$, because the couplings $J_I$ and $-J_I$ have the same probability. This is the microscopic reason why the edge-mode entropy is not the GH entropy, which grows with $\theta$.

\paragraph{Comparison with the GH entropy} In the GH calculation, the circle of Euclidean time contracts smoothly to a point at the horizon, and one obtains the area of the horizon. This area is a thermodynamic entropy only if the gravitational path integral without boundaries can be interpreted as a partition function, which is not known \cite{Banihashemi:2022jys,Banihashemi:2024weu,Maldacena:2024spf}. The edge-mode entropy does not rely on this interpretation, because it is defined by a division into subsystems. It departs from the area term at leading order, \eqref{eq:log mu dS}. As a consequence, the state of maximal entropy is a static patch with opening angle $\pi$ instead of empty dS$_3$ space. This agrees with the results of \cite{Blommaert:2025eps,Marini:2026zjk}, which were found from the DSSYK model and from boundary conditions at the future and past infinities, respectively (App.~\ref{app:proposals}).

We traced the difference between the edge-mode entropy and the GH entropy back to gauge invariance. Without matter, each slice has a single horizon, of length $2\theta$. In the Chern-Simons formulation, the values of $\theta$ in \eqref{eq:gauge images} are gauge equivalent. In particular, a value $\theta>\pi$ is equivalent to a value $\theta<\pi$, for which the masses at the podes are positive. The slice then has a minimal length, which removes the angle $4\theta$ from the Euclidean circle around the horizon. The same angle follows if a slice with discrete rapidities is divided into two subsystems, without using its length (Sec.~\ref{ssec:closing}). It is only negligible at low energies, where $\theta\to0$. Both entropies then reduce to that of a black hole in JT gravity \cite{Lin:2018xkj,Jafferis:2019wkd}, up to a constant. If equivalent values of $\theta$ are instead counted as different states, and the values $\theta>\pi$ are only removed after the quantization, one obtains the GH entropy for every $\theta$. For light masses, the exponential of the GH entropy is also the Boltzmann factor of matter particles in empty dS$_3$ space, \eqref{eq:light observers}. This factor is a probability, and not the number of edge modes.

The minimal length also gives a finite norm to matter operators, \eqref{eq:short distance}. For observers without backreaction, matter correlators are those of quantum field theory in dS$_3$ space. However, the horizon of these observers has a different weight in the trace over edge modes than in the trace of the algebra of a static patch, \eqref{eq:light observers}. The reason is that the minimal length moves the matter operators of each observer to the static patch of the other one, \eqref{eq:light weights}.

The main results of this work are summarized in Table~\ref{tab:summary entropy}.
\begin{table}[t]
    \centering
    \renewcommand{\arraystretch}{1.25}
    \footnotesize\begin{tabular}{C{0.8cm}L{7.9cm}L{5.3cm}}\toprule[1.5pt]
    \textbf{Sec.}&\textbf{Main finding}&\textbf{Relation}\\\midrule[1.5pt]
    \ref{ssec:splitting}&The corner symmetry of edge modes is a quantum algebra, with the DSSYK Hamiltonian as its Casimir.&U$_q(\mathfrak{sl}_2)~,\quad q=\rme^{-4\pi G_N}$\\\hline
    \ref{ssec:map}&The trace over edge modes on one side of the horizon has the same form as the trace of the DSSYK model.&$\Tr_{\mathcal{H}_{\rm h}}F(\hH_{\rm bulk})=\bra{\Omega}F(\hH)\ket{\Omega}$\\\hline
    \ref{ssec:framing}&The number of edge modes is not the exponential of the GH entropy.&$\log\mu\simeq S_{\rm GH}-\frac{\theta^2}{2\pi G_N}-\frac{\pi}{8G_N}$\\\hline
    \ref{ssec:closing}&A slice with a smooth horizon cannot be divided into two parts.&Angle around the horizon: $2\pi-4\theta$\\\hline
    \ref{ssec:matter cuts}&With a particle, the algebraic entropy is at most the smaller of the two edge-mode entropies.&$S(\hrho_L)\leq\min\qty{S_{\theta_L}\,,~S_{\theta_R}}$\\\hline
    \ref{ssec:semiclassical matter}&The bound \eqref{eq:heavy result} is saturated for small $G_N$.&$S(\hrho_L)\simeq\min\qty{S_{\theta_L}\,,~S_{\theta_R}}$\\\hline
    \ref{ssec:scattering}&The edge field determines the scattering phase of particles at the horizon.&$\qty[\hat x^-(\phi),\hat x^+(\phi')]\propto\cos\qty(\abs{\phi-\phi'}-\theta)$\\\hline
    \ref{ssec:anti scrambling}&Zero modes of the edge field produce anti-scrambling.&${\rm OTOC}/{\rm OTOC}_0-1\propto\pi\,\rme^t/S_{\rm GH}$\\\hline
    \ref{ssec:relational}&The edge-mode entropy is larger than the algebraic entropy if the state depends on the reading of a clock.&$S_{\theta_L}-S(\hrho_L)=D_{\rm KL}\qty(\hrho_L\,\|\,\mathcal{T}[\hrho_L])$\\\hline
    \ref{ssec:symplectic}&In sine dilaton gravity, edge modes are the dilaton and the boost angle at the entangling surface.&$\boldsymbol{\Omega}_{\rm h}=\frac1\lambda\,\delta\Phi\wedge\delta\eta+\dots$\\\hline
    \ref{ssec:CLS}&In complex Liouville string, their density is a modular S-matrix element with a double Dehn twist.&$\mu(\theta)\propto\sum_{j}S_{\mathbb{1}P_j}\,\rme^{4\pi\rmi P_j^2}$\\\hline
    \ref{ssec:DS entropy}&The algebraic entropy in DSSYK is the entanglement entropy between two SYK models, up to a constant.&$S(\hrho_L)=\lim_{\rm DS}\qty[S^{(\rm ent)}_{\rm SYK}-\frac N2\log2]$\\\hline
    \ref{ssec:comparison}&The density of edge modes is the fraction of energy eigenstates of the SYK model.&$\mu(\theta)\,\rmd\theta=\lim_{\rm DS}2^{-N/2}\,\#\qty{E_n}$\\\bottomrule[1.5pt]
    \end{tabular}
    \caption{Main finding of the relevant sections. The horizon has length $2\theta$, GH entropy $S_{\rm GH}=\frac{2\theta}{4G_N}$ and density of edge modes $\mu(\theta)$. The bulk Hamiltonian is $\hH_{\rm bulk}$, $F$ is an arbitrary function, and $\ket{\Omega}$ is the state without chords. With a particle, $\hrho_L$ is the density matrix of the left side, $S(\hrho_L)$ its algebraic entropy, and $S_{\theta_L}$ and $S_{\theta_R}$ are the edge-mode entropies of the horizons on the left and on the right of the particle. The displacements of the horizon in the two null directions are $x^\pm(\phi)$, $t$ is the time between two particles that cross it, and ${\rm OTOC}_0$ is the OTOC without their interaction. The relative entropy $D_{\rm KL}$ compares $\hrho_L$ with its average $\mathcal{T}[\hrho_L]$ over the readings of the clock at the left pode. In Sec.~\ref{ssec:symplectic}, $\Phi$ is the dilaton and $\eta$ the boost angle. In Sec.~\ref{ssec:CLS}, $S_{\mathbb{1}P_j}$ is the modular S-matrix element between the vacuum and the momentum $P_j=\rmi(\theta+2\pi j)/(2\pi b)$. In Sec.~\ref{ssec:EE Physical}, $S^{(\rm ent)}_{\rm SYK}$ is the entanglement entropy between two SYK models with $N$ fermions each, and $\#\qty{E_n}$ the number of energy eigenstates between $\theta$ and $\theta+\rmd\theta$.}
    \label{tab:summary entropy}
\end{table}

\subsection{Outlook}
\paragraph{Minimal length and the gravitational path integral} Without matter, the regularized length $\ell$ of a slice between the two podes, \eqref{eq:length}, has the minimal value $\ell=0$. The reason is that gauge-equivalent values of $\theta$ are identified in the phase space of the slice. In the quantum theory, the state $\ket{0}$ in \eqref{eq:quantized length} has this length. It is both the initial and the final state of the path integral \eqref{eq:path integral}. It would be interesting to obtain the minimal length from a Euclidean path integral over three-dimensional metrics, with the masses at the podes and an entangling surface. This would show how such a path integral implements the identification \eqref{eq:gauge images}. However, its saddle point cannot be a smooth metric, because the curves that can be contracted to a point are different for $A$ and $\bar A$ (App.~\ref{app:proposals}). In sine dilaton gravity, the analogous question is how to gauge the shift of the dilaton in the path integral \cite{Blommaert:2024whf}. A related open point is the order of the operators in \eqref{eq:quantum disc}, which we took from the Wilson lines. This order should also follow from the quantization of the phase space with particles, whose worldlines divide the slice. This would give a derivation of the density of edge modes from dS$_3$ gravity alone, beyond leading order in $G_N$.

\paragraph{Matter at the entangling surface} A slice with one matter particle can be divided at the horizon on the left or on the right of the particle. The edge-mode entropies \eqref{eq:cut entropies} of these bipartitions do not contain the entropy of matter itself. For a generic temperature, they are of order $1/G_N$, and the entropy of matter is only a subleading correction. At infinite temperature, in contrast, the edge-mode entropies vanish, and the algebraic entropy \eqref{eq:exact entropy matter} is entirely due to matter. It is of order one, and depends on the weight of the crossings between matter chords. To reproduce it in the bulk, one would need a factorization map that also acts on matter. No such map represents all the operators in the double-scaled algebras (Sec.~\ref{ssec:matter cuts}). However, one can consider states with a fixed number of particles. For these states, factorization maps are known in a model of AdS$_3$ gravity with a group instead of a quantum algebra \cite{Balasubramanian:2026vlr}. There is one map for each way in which the entangling surface can separate the particles. It would be interesting to find the analogous maps for the DSSYK model. There, the crossings are described by the $6j$-symbols of U$_q(\mathfrak{sl}_2)$ \cite{Berkooz:2018jqr}, the algebra of the corner charges. These symbols should thus relate the edge modes before and after the particle crosses the horizon. For small $G_N$ and high energies, the $6j$-symbols contain the scattering phase of Sec.~\ref{ssec:scattering} \cite{Marini:2026bzp}. Such a factorization map would determine the exact entropy of the states with matter in terms of edge modes and of the particle.

\paragraph{Changes of reference frame} We described each side of the slice relative to one QRF at a time. More generally, the description relative to a QRF can be transformed into the description relative to another one \cite{Giacomini:2017zju,Vanrietvelde:2018pgb,delaHamette:2021oex}. A property that is definite relative to the first QRF can then be uncertain relative to the second one. An example is the angular momentum of a particle that is scattered at the horizon, which cannot vanish both relative to the podes and relative to a frame at the horizon \cite{Marini:2026bzp}. Chord states with one particle contain its position relative to both podes. One could therefore change from the frame at one pode to the frame at the other, or to the edge frame at one of the two horizons. This would show if the particle belongs to the same side relative to each of these QRFs. However, when the reorientations form a quantum algebra, such transformations are only known in simpler cases \cite{Amelino-Camelia:2022dsj,DEsposito:2024wru,Ballesteros:2025ypr}. Another approach is the gravitational path integral, which can be formulated in terms of QRFs \cite{Aguilar-Gutierrez:2026svf}. In sine dilaton gravity, the edge frame would be a field at the boundary of the hole in Fig.~\ref{fig:factorization}(b). One could then ask if the measure over this frame gives the density of edge modes without matter as an input.

\paragraph{Fluctuations of the horizon} The symplectic form \eqref{eq:horizon symplectic} contains fluctuations along the horizon, which do not change the ratios between the numbers of edge modes. However, the trace of the DSSYK model does not contain these fluctuations. For compact gauge groups, they describe a Wess-Zumino-Witten model that is frozen at the horizon \cite{Blommaert:2018iqz}. In AdS$_3$ gravity, in turn, they are excluded by the shrinkable boundary condition \cite{Mertens:2022ujr}. In more than three dimensions, in contrast, the fluctuations cannot be absent, because they contribute to the GH entropy at one loop \cite{Anninos:2020hfj,Law:2025ktz,Law:2026tuk}. So does a zero mode that is conjugate to the area \cite{Bonifacio:2026jik}. In dS$_3$ space, the angle of the Euclidean time around the horizon has to be $2\pi-4\theta$ instead of $2\pi$, because the slice can be divided into two parts (Sec.~\ref{ssec:closing}). It would be interesting to know if a bipartition also restricts this angle in more than three dimensions, including fluctuations. Our result relies on the discrete length of the slice, which is due to the bounded masses at the podes. In more than three dimensions the mass is also bounded, by the mass of the Nariai black hole. A first step would be the near-horizon limit of this black hole, which is described by dS JT gravity \cite{Maldacena:2019cbz}, a limit of the DSSYK model \cite{Aguilar-Gutierrez:2025otq,Okuyama:2025hsd}. The edge modes of the graviton in the Nariai geometry are known \cite{Law:2026tuk}, and so are the phase space and the Hilbert space of dS JT gravity on a closed slice \cite{Alonso-Monsalve:2024oii,Held:2024rmg}. With these results, one could repeat the derivation of Sec.~\ref{sec:edge dS} for the horizons of the Nariai geometry.

\paragraph{Finite $N$ effects} Every representation of the corner symmetry has infinite dimension, so the trace over edge modes only defines entropies up to a constant. At finite $N$, in contrast, there are $2^{N/2}$ energy eigenstates, and the Hilbert space of the bulk factorizes, thanks to non-perturbative effects \cite{Boruch:2024kvv,Balasubramanian:2024yxk,Balasubramanian:2025hns}. The label $s$ of edge modes then has to disappear, because in the Choi state \eqref{eq:f def} each energy eigenstate has a single partner in the other copy. It would be interesting to understand which bulk effects reduce the continuum of edge modes at a given $\theta$ to a discrete set. These effects should also determine the connected contributions to the ensemble averages of the entanglement entropies, for which the prescriptions of \cite{Antonini:2025rmr} differ. These contributions could be studied with the matrix model of \cite{Jafferis:2022wez,Jafferis:2022uhu}, which is based on the eigenstate thermalization hypothesis.

\section*{Acknowledgments}
I thank Gon\c{c}alo Ara\'ujo-Regado, Micha Berkooz, Andreas Blommaert, Philipp H\"ohn, Francesco Sartini, Thomas Tappeiner, Bilyana Tomova and Jiuci Xu for insightful discussions. 
I acknowledge the Steklov Mathematical Institute ``Frontiers of Holographic Duality-6'' workshop, where part of this work was presented. SEAG is supported by the OIST. This project/publication was also made possible through the support of the ID\#62312 grant from the John Templeton Foundation, as part of the `The Quantum Information Structure of Spacetime' Project (QISS), as well as Grant ID\# 62423 from the John Templeton Foundation. The opinions expressed in this project/publication are those of the author(s) and do not necessarily reflect the views of the John Templeton Foundation. Anthropic’s Claude Opus 5.5 and 5.6 were used for assistance in some of the derivations, secondary numerical cross-checks, literature review, and manuscript editing. The author retains full responsibility for the manuscript.
\appendix

\section{Notation}\label{app:notation}
In this appendix we collect the main notation of the manuscript. 
{\small\setlength{\columnsep}{18pt}\begin{multicols}{2}\sloppy\raggedcolumns\interlinepenalty=10000
\begin{description}[font=\normalfont,leftmargin=2.0cm,labelwidth=1.85cm,labelsep=0.15cm,itemsep=1pt,parsep=0pt,topsep=0pt]
    \item[$N$, $p$] Numbers of fermions in the SYK model and in each interaction.
    \item[$\lambda$, $q$] Parameters of the double-scaling limit, with $q=\rme^{-\lambda}$, see \eqref{eq:double scale}. For the cosmological horizon $\lambda=4\pi G_N$, see \eqref{eq:slice symplectic}.
    \item[$\ket{\Omega}$] State without chords, which corresponds to the shortest bulk slice.
    \item[$\theta$, $E(\theta)$] Label of energy eigenstates and their energy, see \eqref{eq:energy}. The horizon has length $2\theta$.
    \item[$\mu(\theta)$] Spectral measure and density of edge modes, see \eqref{eq:norm theta}.
    \item[$m_{\rm o}$, $M_{\rm o}$] Rest mass at a pode, and mass that includes its gravitational energy, see \eqref{eq:deficit} and \eqref{eq:equilibrium}.
    \item[$\eta$, $\ell$] Rapidity between the two halves of the slice, and length of the slice, see \eqref{eq:rapidity} and \eqref{eq:length}.
    \item[$\hH_{\rm bulk}$] Hamiltonian of the slice in dS$_3$ gravity, for a choice of clock at the podes, see \eqref{eq:chord from gravity}.
    \item[$\ket{n}$, $\hn$] Chord number basis and operator, where $\lambda n$ is the length of the slice in the bulk.
    \item[$Y(\phi)$, $X(\phi)$] Edge field at the horizon, and location of the horizon in dS$_3$ space, see \eqref{eq:extended symplectic} and \eqref{eq:horizon location}.
    \item[$\ket{\theta,s}$, $\ket{\theta,m}$] Bases of the states of one part of a slice, see \eqref{eq:edge basis}.
    \item[$s$, $\varsigma$] Charge of edge modes, and boost charge $\varsigma=s/\lambda$.
    \item[$\hat K$, $\hat L_\pm$] Generators of the corner symmetry, see \eqref{eq:corner generators}.
    \item[$\mathcal{C}(\theta)$] Amplitude of the wavefunctions at large length, see \eqref{eq:amplitude C}.
    \item[$\mathcal{H}_{\rm h}$] Hilbert space of one part of a slice.
    \item[$S_{\rm GH}$] GH entropy of a horizon of length $2\theta$, see \eqref{eq:log mu dS}.
    \item[$\theta_{L/R}$, $S_{\theta_{L/R}}$] Values of $\theta$ on the two sides of a particle, and entropies of the bipartitions there, see \eqref{eq:cut entropies}.
    \item[$\Delta$, $K_\Delta(\theta,\theta')$] Weight of a matter operator, and kernel $\bra{\theta}q^{\Delta\hn}\ket{\theta'}$.
    \item[$\hrho$, $S(\hrho)$] Density matrix in a double-scaled algebra and its algebraic entanglement entropy, see \eqref{eq:algebraic entropy}.
    \item[$x^\pm(\phi)$] Null displacements of the horizon relative to the pode, see \eqref{eq:null displacement}.
    \item[$\lim_{\rm DS}$] Double-scaling limit.
    \item[$\hH_{\rm SYK}$, $\hmO_{\rm SYK}$] Hamiltonian and matter operator of the SYK model, see \eqref{eq:SYK Hamiltonian}.
    \item[$J$] Coupling of the SYK model.
    \item[$\tr$, $\overline{(\cdots)}$] Trace of one SYK model, with $\tr\mathbb{1}=1$, and ensemble average.
    \item[$\hH$, $\hH_L$, $\hH_R$] Chord Hamiltonian without matter, and left and right chord Hamiltonians, see \eqref{eq:H zero particle} and \eqref{eq:two_sided_DSSYK_H}.
    \item[$\hmO_\Delta^{L}$, $\hmO_\Delta^{R}$] Matter chord operators.
    \item[$\mathcal{H}_0$, $\mathcal{H}_{\rm chord}$] Chord Hilbert space without matter and with any number of particles.
    \item[$b_n$] Lanczos coefficients, see \eqref{eq:lanczos DSSYK}.
    \item[$(a;q)_n$] q-Pochhammer symbol.
    \item[$\beta$, $\tau$] Inverse temperature and $\tau=\frac\beta2+\rmi t$.
    \item[$Z(\beta)$, $Z_\Delta$] Partition function and norm of the one-particle HH state, see \eqref{eq:HH state} and \eqref{eq:one particle HH state}.
    \item[$\mathcal{A}_L$, $\mathcal{A}_R$] Double-scaled algebras, see \eqref{eq:double scaled algebra}.
    \item[$\Tr$] Type II$_1$ trace, see \eqref{eq:algebra trace}.
    \item[$f$] Operator that prepares a chord state $f\ket{\Omega}$.
    \item[$p(\theta)$] Distribution of $\theta$ in a state without matter, see \eqref{eq:entropy probability dist}.
    \item[$\boldsymbol{\Omega}$, $\boldsymbol{\Omega}_{\rm h}$] Symplectic forms of a slice and of one of its parts, see \eqref{eq:slice symplectic} and \eqref{eq:extended symplectic}.
    \item[$z$, $\hat z$] Complex coordinate of the phase space of a slice, and the corresponding operator, see \eqref{eq:disc} and \eqref{eq:quantized length}.
    \item[$A$, $\kappa$] SL$(2,\mathbb{C})$ connection of dS$_3$ gravity and its level, $\kappa=-\rmi/(4G_N)$.
    \item[$\mathsf{J}$, $\mathsf{P}_\pm$] Charges of the zero modes, the length of the entangling surface and its null derivatives, see \eqref{eq:cut charges}.
    \item[$u_\theta(n,s)$] Wavefunctions of the two parts of a slice, see \eqref{eq:edge modes}.
    \item[$\mathsf{W}_\theta(m)$] Amplitude of one part of a slice, with length $4\pi G_N\,m$, see \eqref{eq:edge chords}.
    \item[$w(\theta)$, $\gamma(\theta)$] Weight of the trace over one part of a slice, and coefficient of the gluing, see \eqref{eq:cyclic weight} and \eqref{eq:gluing weight}.
    \item[$\theta_j$] Images $\theta+2\pi j$ of $\theta$, see \eqref{eq:mu modular}.
    \item[$\xi$, $\mathcal{I}$] Phase of $z$, conjugate to $\ell$, and action of the path integral over slices, see \eqref{eq:path integral}.
    \item[$m_{L/R}$, $H_{l/r}$] Masses at the two podes, and energies of the fields in the static patches, see \eqref{eq:light constraint}.
    \item[$\mathsf{v}_m$, $\zeta$] Coefficients of the amplitudes of one part of a slice, and the parameter on which they depend, see \eqref{eq:part amplitude} and \eqref{eq:amplitude solution}.
    \item[$U_L$, $U_R$] Parallel transport of the local frame at a pode to the horizon, see \eqref{eq:relative orientation}.
    \item[$\mathcal{T}$, $D_{\rm KL}$] Average over the readings of the clock at the left pode, and relative entropy, see \eqref{eq:clock average} and \eqref{eq:asymmetry}.
    \item[$\Phi$, $\Phi_h$] Dilaton and its value at the horizon, see \eqref{eq:sine dilaton}.
    \item[$\varphi_\pm$, $b_\pm$, $P$] Fields, couplings and momentum of complex Liouville string, see \eqref{eq:CLS action} and \eqref{eq:momentum}.
    \item[$|{\rm TFD}_\infty)$] Maximally entangled state of two SYK models, see \eqref{eq:SYK D}.
    \item[$f_{\rm SYK}$, $S_{\rm SYK}$] Operator that prepares a state of the pair, and its entanglement entropy relative to $|{\rm TFD}_\infty)$, see \eqref{eq:physical EE}.
\end{description}
\end{multicols}}
{\small\begin{multicols}{2}[\noindent\textbf{Acronyms}]\raggedright
\begin{description}[font=\normalfont,leftmargin=1.6cm,labelwidth=1.45cm,labelsep=0.15cm,itemsep=1.5pt,parsep=0pt,topsep=0pt]
    \item[AdS] Anti-de Sitter.
    \item[dS] De Sitter.
    \item[DSSYK] Double-scaled Sachdev-Ye-Kitaev.
    \item[GH] Gibbons-Hawking.
    \item[HH] Hartle-Hawking.
    \item[JT] Jackiw-Teitelboim.
    \item[OTOC] Out-of-time-ordered correlator.
    \item[PETS] Partially entangled thermal states.
    \item[QRF] Quantum reference frame.
    \item[TFD] Thermofield double.
\end{description}
\end{multicols}}

\section{Chord diagrams}\label{app:chords}
\begin{figure}
    \centering
    {\includegraphics[height=0.35\textwidth]{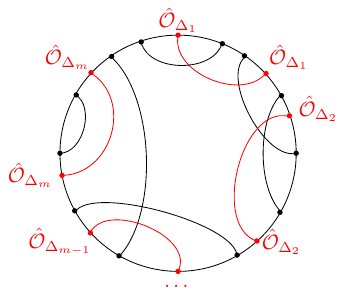}}
    \caption{A chord diagram with $2m$ matter insertions (red dots), one pair for each weight $\Delta_1,\dots,\Delta_m$. Matter chords (red) arise from Wick contractions of the couplings of the operators $\hmO_{\rm SYK}$, and Hamiltonian chords (black) from contractions of the couplings in $\hH_{\rm SYK}$. The figure is taken from \cite{Aguilar-Gutierrez:2025otq}.}
    \label{fig:many particle chord diagram}
\end{figure}

\suppressfloats[t]
Here we review the rules that lead to \eqref{eq:relation physical chord} based on \cite{Berkooz:2018jqr,Berkooz:2018qkz,Lin:2022rbf}; see \cite{Berkooz:2024lgq} for a pedagogical introduction. The couplings \eqref{eq:couplings} are Gaussian, so the ensemble average of a trace is a sum over the pairings of its operators. Each pairing is a chord diagram, representing Wick contractions between strings of Majorana fermions. Here, the trace is drawn as a circle, and every pair of operators with the same string of fermions is joined by a chord (Fig.~\ref{fig:many particle chord diagram}).

\paragraph{Weights} The strings of a pair are removed from the trace once they are next to each other, since $(\rmi^{p/2}\psi_I)^2=1$. To bring them together, one has to exchange the strings whose chords cross. For even $p$ and $p'$, this exchange gives
\begin{equation}\label{eq:string exchange}
    \psi_I\psi_{I'}=(-1)^{\abs{I\cap I'}}\,\psi_{I'}\psi_I~,
\end{equation}
where $\abs{I\cap I'}$ is the number of fermions that the two strings have in common. For random strings in the double-scaling limit this number is a Poisson variable with mean $pp'/N$, and the average of the sign is
\begin{equation}\label{eq:crossing weight}
    \sum_{k=0}^\infty\frac{(pp'/N)^k}{k!}\,\rme^{-pp'/N}\,(-1)^k=\rme^{-2pp'/N}=q^\Delta~.
\end{equation}
Two Hamiltonian chords thus cross with weight $q$, and a Hamiltonian and a matter chord with weight $q^\Delta$. Similarly, the chords of two matter operators with $\Delta_i$ and $\Delta_j$ cross with weight $q^{\Delta_i\Delta_j}$. Since $\overline{J_I^2}$ summed over $I$ is $J^2/\lambda$, a word $F$ with $2k$ Hamiltonians gives
\begin{equation}\label{eq:chord sum}
    \lim_{\rm DS}\overline{\tr[F]}=\qty(\frac{J^2}{\lambda})^k\sum_{\text{diagrams}}q^{\,\#(HH)+\sum_i\Delta_i\,\#(H\mathcal{O}_i)+\sum_{i<j}\Delta_i\Delta_j\,\#(\mathcal{O}_i\mathcal{O}_j)}~.
\end{equation}
Here $i$ and $j$ label the matter chords, and $\#$ counts the crossings between the chords in the bracket. For example,
\begin{equation}\label{eq:chord examples}
    \lim_{\rm DS}\overline{\tr\hH_{\rm SYK}^4}=\frac{J^4}{\lambda^2}\,(2+q)~,\qquad \lim_{\rm DS}\overline{\tr[\hH_{\rm SYK}\hmO_{\rm SYK}\hH_{\rm SYK}\hmO_{\rm SYK}]}=\frac{J^2}{\lambda}\,q^\Delta~.
\end{equation}

\paragraph{Chord Hilbert space} A slice of the diagram crosses a number $n$ of open Hamiltonian chords, which defines the state $\ket{n}$. The next Hamiltonian either opens a chord, or closes one of the $n$ chords. The $j$-th chord crosses the $j-1$ chords before it when it is closed, which gives the factor
\begin{equation}\label{eq:closing factor}
    \sum_{j=1}^nq^{j-1}=[n]_q~.
\end{equation}
After normalizing the chord states, this leads to the transfer matrix \eqref{eq:H zero particle}, up to the sign of $\hH$. The sign does not change the averages, because those with an odd number of Hamiltonians vanish. The slice can also cross matter chords. A Hamiltonian chord that closes from the left then crosses the matter chords on its left, which gives the additional factors $q^{\Delta_{j+1}}$ in \eqref{eq:two_sided_DSSYK_H}.

\section{Relation to previous works}\label{app:proposals}
In this appendix we compare the relation \eqref{eq:main trace} with the previous proposals for the gravitational dual of the DSSYK model, which are summarized in Table~\ref{tab:proposals}. They differ from each other in the value of $\lambda$, in the state of maximal entropy, and in the interpretation of the density $\mu(\theta)$. The last row of the table contains the derivation of this work. There, the value of $\lambda$ and the state of maximal entropy follow from the quantization of a slice between the podes, and $\mu(\theta)$ is the density of the edge modes of its horizon. At the end of the appendix, we discuss previous works on edge modes.

\begin{table}[H]
    \centering
    \renewcommand{\arraystretch}{1.3}
    \footnotesize\begin{tabular}{L{1.4cm}L{4.8cm}C{0.9cm}L{2.5cm}L{3.75cm}}\toprule[1.5pt]
    \textbf{Work}&\textbf{Starting point}&\textbf{$\lambda/G_N$}&\textbf{State of maximal entropy}&\textbf{Density $\mu(\theta)$}\\\midrule[1.5pt]
    \cite{Narovlansky:2023lfz}&Two-point functions of a pair of models with equal energies&$8\pi$&Empty dS$_3$ space&Density of energy eigenstates\\\hline
    \cite{Verlinde:2024znh}&Wilson lines of the connection $A$, with its holonomy along the horizon as the Hamiltonian&$8\pi$&Empty dS$_3$ space&Norm of the eigenstates of the Hamiltonian\\\hline
    \cite{Tietto:2025oxn}&Thermodynamics of a static patch with an observer&$8\pi$&Empty dS$_3$ space&Area term and entropy of the observer\\\hline
    \cite{Blommaert:2025eps}&Collective fields of the model, complex Liouville string and the connection $A$&$8\pi$&Horizon of length~$\pi$&Crosscap found from the model, a double Dehn twist\\\hline
    \cite{Marini:2026zjk}&Gravitational action with conformal boundary conditions at the future and past infinities&$4\pi$&Horizon of length~$\pi$&Contour integral at leading order\\\hline
    \cite{Blommaert:2026oqd}&Radial quantization with $A$ and $\bar A$, and a sum over smooth horizons&$8\pi$&Empty dS$_3$ space&Overlap of the states of the observer and of the horizon\\\hline
    This work&Slice between two podes with positive masses, divided at the horizon&$4\pi$&Horizon of length~$\pi$&Number of edge modes, from the cyclicity of the trace with matter\\\bottomrule[1.5pt]
    \end{tabular}
    \caption{Proposals for the relation between the DSSYK model and dS$_3$ gravity, and the derivation of this work. The third column is the coupling of one copy of the model in units of $G_N$, with the de Sitter radius equal to one.}
    \label{tab:proposals}
\end{table}

\paragraph{Double Dehn twist} In \cite{Blommaert:2025eps}, the collective fields of the DSSYK model are rewritten as complex Liouville string. One of its two fields is related to the Chern-Simons theory of the connection $A$ alone, with $\lambda=8\pi G_N$. To compare this description with ours, consider two closed curves in the Euclidean geometry. The \emph{time circle} goes once around the horizon, at fixed $r<1$ and $\phi$, in the direction of the Euclidean time. The other curve is the horizon itself, the circle $\phi\sim\phi+2\theta$ at $r=1$, whose length is $2\theta$. If the horizon is smooth, the time circle covers the angle $2\pi$, and can be contracted to a point. In \cite{Blommaert:2025eps}, in contrast, the curve that can be contracted to a point goes once along the time circle and then twice along the horizon. This is known as a double Dehn twist, and represents the crosscap in \eqref{eq:closings} on which the Liouville field ends. The crosscap is found from the solution of the DSSYK model, and a derivation of the twist from gravity was left open.

Our result reproduces this twist, as we now show. By Sec.~\ref{ssec:framing}, the time circle only covers the angle $2\pi-4\theta$, because the minimal length removes the angle $4\theta$. Moreover, a translation by a distance $\phi$ along the horizon multiplies $g$ in \eqref{eq:horizon symplectic} by $\rme^{\frac{\rmi\phi}{2}\sigma_3}$. For the connection $A$, the translation is thus equivalent to a boost with the imaginary rapidity $\rmi\phi$, that is, to a rotation by the angle $\phi$ around the horizon. The missing angle $4\theta$ is then equivalent to a translation by the distance $4\theta$ along the horizon. This distance is twice the length $2\theta$ of the horizon,
\begin{equation}\label{eq:double twist}
    2\pi=\underbrace{2\pi-4\theta}_{\text{once along the time circle}}+\underbrace{2\cdot2\theta}_{\text{twice along the horizon}}~.
\end{equation}
The holonomy of $A$ along the curve of \cite{Blommaert:2025eps} is therefore the one around a smooth horizon. For $\bar A$, in contrast, the translation is in the opposite direction. The twists of $A$ and $\bar A$ together are thus not a rotation of the horizon, which could be undone by a change of coordinates, but a translation of the Euclidean time. The double twist of \cite{Blommaert:2025eps} is therefore the effect of the minimal length on one of the two connections.

\paragraph{Differences} The derivation of Sec.~\ref{sec:edge dS} starts from dS$_3$ gravity with both connections, and its result is a trace over edge modes with the same form as the trace of the DSSYK model. In \cite{Blommaert:2025eps}, the trace of the DSSYK model is instead the starting point. Moreover, in our derivation the two static patches are different regions of the same geometry, whereas the geometry of \cite{Blommaert:2025eps} is the quotient of dS$_3$ space by the antipodal map, which exchanges them. In \cite{Verlinde:2024znh,Blommaert:2025eps,Blommaert:2026oqd}, the length of the slice is discrete because the variable conjugate to it only appears in holonomies. Values of this variable that differ by $2\pi$ are then identified, although they correspond to different metrics. We find the same length, \eqref{eq:quantized length}, from the positive masses at the podes. By \eqref{eq:gauge images} the two reasons are equivalent, once the reflection of the local frames is included. In our derivation, the angle $2\pi-4\theta$ around the horizon in \eqref{eq:first law dS} is also not a boundary condition, but a consequence of the minimal length. Since $A$ and $\bar A$ contribute equally, the density of edge modes \eqref{eq:log mu dS} contains the complete area term, instead of one half of it as for $A$ alone. For the same reason, $\lambda=4\pi G_N$ instead of $8\pi G_N$. Finally, this density counts the states of one part of the slice, and it is determined by the cyclicity \eqref{eq:cyclic weight} of the trace with matter. In \cite{Blommaert:2025eps,Blommaert:2026oqd}, in contrast, the density is the overlap of the states of the observer and of the horizon, and it depends on the state that one chooses for the horizon. In particular, the smooth horizons of \cite{Blommaert:2026oqd} have the GH entropy, and by Sec.~\ref{ssec:closing} they do not allow for a bipartition of the slice.

\paragraph{Quantization of the phase space} The phase space of the slice in \eqref{eq:slice symplectic} was quantized before in two ways. In \cite{Verlinde:2024znh}, the operators in \eqref{eq:quantized length} follow from the relations between the Wilson lines of $A$. The discrete time between the two static patches was related there to the bounded mass in dS$_3$ space, as for the point particles of \cite{tHooft:1996ziz}. The Hamiltonian was then identified with the holonomy along the horizon, and the partition function was defined as the expectation value of $\rme^{-\beta\hH_{\rm bulk}}$ in the state $\ket{0}$. In \cite{Marini:2026zjk}, the starting point is instead the gravitational action with conformal boundary conditions at the future and past infinities. This action was reduced to the action \eqref{eq:path integral} for the variables $\abs{z}$ and $\arg z$ of \eqref{eq:disc}, with $\lambda=4\pi G_N$ as here. The entropy of the horizon was then obtained at leading order from a contour integral, and it departs from the area term because $\ell\geq0$. The same mechanism had been found in sine dilaton gravity \cite{Blommaert:2024ymv,Blommaert:2024whf}, where the slices with negative length are null states. Equation \eqref{eq:log mu dS} agrees with these results. In contrast to these works, we find the variables $\abs{z}$ and $\arg z$ for a slice between two podes, without boundary conditions at infinity and without choosing a Hamiltonian.

\paragraph{Pairs of models} Pairs of DSSYK models were proposed as duals of dS$_3$ gravity with the same parameter $q$ \cite{Narovlansky:2023lfz,Narovlansky:2025tpb,Marini:2026bzp}, and with the parameters $q$ and $q^{-1}$ \cite{Blommaert:2026oqd}. These pairs describe horizons that can rotate. In \cite{Narovlansky:2023lfz}, a pair with equal energies and with $\lambda=8\pi G_N$ reproduces the two-point function of a massive field in dS$_3$ space. This pair is related to our result as follows. In \eqref{eq:zero mode action}, each connection contributes one half of the coefficient $\frac1\lambda=\frac{1}{4\pi G_N}$. If $A$ and $\bar A$ are quantized independently, each of them thus gives a copy of the model with $\lambda=8\pi G_N$. The absence of rotation is then imposed after the quantization, as a constraint of equal energies. In Sec.~\ref{sec:edge dS} it is instead imposed before the quantization, which gives one copy with $\lambda=4\pi G_N$. The two procedures agree at leading order in $G_N$. Indeed, by \eqref{eq:log mu dS} the logarithm of the density $\mu(\theta)$ is inversely proportional to $\lambda$, so the product of the densities of the two copies is the density of the single copy.

\paragraph{Empty dS$_3$ space} In \cite{Narovlansky:2023lfz,Verlinde:2024znh,Tietto:2025oxn}, the deficit angle of the static patch is $\pi-2\theta$, so that the state of maximal entropy is empty dS$_3$ space. The difference between the thermodynamic entropy of the DSSYK model and the GH entropy was then interpreted in \cite{Tietto:2025oxn} as the entropy of the observer. This difference is a term linear in the mass, as in \eqref{eq:equilibrium}, but with the inverse temperature $2\pi$. In our derivation, the relation between $\theta$ and the deficit angle is not a choice, because $\theta$ is defined by the metric \eqref{eq:dS3}. The state of maximal entropy therefore has a horizon of length $\pi$, as in \cite{Blommaert:2025eps,Marini:2026zjk}. This result is supported by the OTOCs of a pair of DSSYK models, which agree with the scattering phase of two particles at a horizon of length $2\theta$ in dS$_3$ space \cite{Marini:2026bzp}.

\paragraph{Edge modes of the DSSYK model} The edge states of the DSSYK model were found in \cite{Belaey:2025ijg} from its quantum algebra \cite{Berkooz:2018jqr,Berkooz:2022mfk,Blommaert:2023opb,Almheiri:2024xtw,vanderHeijden:2025zkr,Schouten:2025tvn}. A trace over them, with the spectral measure as its weight, and the entanglement entropy of the thermal state were also obtained there. Here, in contrast, we derive the quantum algebra from the corner charges of a cosmological horizon, and the weight of the trace from its cyclicity.

\paragraph{Edge modes in gravity} Edge modes at the horizon of a black hole were considered first in \cite{Carlip:1994gy,Balachandran:1994up}, and their one-loop contribution was found in \cite{Grewal:2022hlo} for static black holes in any dimension. The extended phase space of \cite{Donnelly:2016auv} was applied to JT gravity in \cite{Chandrasekaran:2026gvk} and to the Schwarzschild black hole in \cite{Varrin:2026yfb}. Moreover, the algebras of observables with edge modes at a horizon were constructed in \cite{Chandrasekaran:2026pnc,Klinger:2026tws}. Edge fields and current algebras in three-dimensional gravity were studied in \cite{Geiller:2017xad,Geiller:2017whh,Neri:2026vak}, and its quantum groups in \cite{Buffenoir:2002tx,Dupuis:2020ndx,Mertens:2025ydx}. In more than three dimensions, the effective theory of the graviton edge modes contains a field that is conjugate to the area density of the horizon \cite{Bonifacio:2026jik}. The zero modes that we find are its analogue in dS$_3$ gravity, where they determine the edge-mode entropy at leading order.

\bibliographystyle{JHEP}
\bibliography{references.bib}
\end{document}